\documentclass[journal]{IEEEtran}

\usepackage[T1]{fontenc}           
\usepackage[utf8]{inputenc}        

\usepackage[
    activate={true,nocompatibility},
    final,
    tracking=true,
    kerning=true,
    spacing=true,
    factor=1100,
    stretch=10,
    shrink=10,
    protrusion=true,
    expansion=true
]{microtype}  

\usepackage{amsmath}               
\usepackage{amsfonts}              
\usepackage{amssymb}               
\usepackage{amsthm}                

\usepackage{graphicx}              
\usepackage{subcaption}            
\usepackage{rotating}              

\usepackage{booktabs}              
\usepackage{multirow}              
\usepackage{makecell}              
\usepackage{array}                 
\usepackage{adjustbox}             

\newcolumntype{L}[1]{>{\raggedright\arraybackslash}p{#1}}
\newcolumntype{C}[1]{>{\centering\arraybackslash}p{#1}}
\newcolumntype{R}[1]{>{\raggedleft\arraybackslash}p{#1}}

\usepackage[table]{xcolor}         
\usepackage{colortbl}              

\definecolor{ieeeblue}{RGB}{0,102,204}
\definecolor{ieeelightblue}{RGB}{230,242,255}
\definecolor{ieeeorange}{RGB}{255,153,0}
\definecolor{ieeelightorange}{RGB}{255,245,230}
\definecolor{lightgray}{RGB}{245,245,245}
\definecolor{headerblue}{RGB}{0,84,166}
\definecolor{rowgray}{RGB}{240,240,240}
\definecolor{commblue}{RGB}{70,130,180}      
\definecolor{radargreen}{RGB}{34,139,34}       
\definecolor{isacred}{RGB}{178,34,34}        
\definecolor{bestgreen}{RGB}{198,239,206}    
\definecolor{lightbestgreen}{RGB}{220,245,225}  
\definecolor{medyellow}{RGB}{255,235,156}    
\definecolor{worstred}{RGB}{255,199,206}     

\definecolor{ieeelightteal}{RGB}{228,243,241}   
\newcommand{\NA}{\leavevmode{\color{black!50}\textemdash}}       
\newcommand{\Same}{\leavevmode{\color{black!55}\itshape as Rel-16}} 

\definecolor{monored}{RGB}{166,42,42}     
\definecolor{bistablue}{RGB}{21,101,168}  
\newcommand{\mono}[1]{\textcolor{monored}{#1}}
\newcommand{\bist}[1]{\textcolor{bistablue}{#1}}
\newcommand{\monodot}{\leavevmode{\color{monored}\tiny$\bullet$}\,}
\newcommand{\bistdot}{\leavevmode{\color{bistablue}\tiny$\bullet$}\,}

\newcommand{\EvN}{\textcolor{green!45!black}{\textbf{N}}}   
\newcommand{\EvT}{\textcolor{orange!75!black}{\textbf{T}}}  
\newcommand{\EvR}{\textcolor{black!55}{\textbf{R}}}  

\newcommand{\StN}{\textcolor{green!45!black}{\textbf{Normative}}}
\newcommand{\StI}{\textcolor{orange!75!black}{\textbf{Informative}}}
\newcommand{\StX}{\textcolor{black!55}{\textbf{Non-normative}}}
\newcommand{\Absent}[1]{\leavevmode{\color{black!50}\itshape #1}}

\newcommand{\US}[1]{\leavevmode{\color{black!55}[#1]}}  

\newcommand{\VOK}{\cellcolor{bestgreen!75}}   
\newcommand{\VMid}{\cellcolor{medyellow!75}}  
\newcommand{\VBad}{\cellcolor{worstred!75}}   

\definecolor{ieeeteal}{RGB}{14,138,126}   
\newcommand{\Lone}{\textcolor{black!55}{\textbf{L1}}}
\newcommand{\Ltwo}{\textcolor{orange!75!black}{\textbf{L2}}}
\newcommand{\Lthree}{\textcolor{ieeeteal}{\textbf{L3}}}
\newcommand{\Lfour}{\textcolor{green!45!black}{\textbf{L4}}}

\definecolor{ieeelightwine}{RGB}{247,233,238}   

\definecolor{ieeelightgreen}{RGB}{234,243,233}  
\definecolor{ieeepurple}{RGB}{91,74,158}        
\newcommand{\DSfull}{\leavevmode{\color{green!45!black}\CIRCLE}}   
\newcommand{\DSpart}{\leavevmode{\color{orange!75!black}\LEFTcircle}} 
\newcommand{\DSno}{\leavevmode{\color{black!35}\Circle}}           
\newcommand{\TReal}{\textcolor{ieeeteal}{\textbf{Real-world}}}
\newcommand{\TSyn}{\textcolor{orange!75!black}{\textbf{Synthetic}}}
\newcommand{\TTwin}{\textcolor{ieeepurple}{\textbf{Digital twin}}}
\usepackage{textcomp}              
\usepackage{pifont}                
\usepackage{wasysym}               

\renewcommand{\CIRCLE}{\ding{108}}          
\renewcommand{\LEFTcircle}{\ding{119}}      
\renewcommand{\Circle}{$\ocircle$}          

\usepackage{cite}                  

\usepackage{enumitem}              

\usepackage{caption}               

\usepackage{titlesec}

\titlespacing*{\section}
  {0pt}
  {5pt plus 1pt minus 1pt}
  {2pt plus 1pt minus 1pt}

\titlespacing*{\subsection}
  {0pt}
  {4pt plus 1pt minus 1pt}
  {2pt plus 0pt minus 1pt}

\titlespacing*{\subsubsection}
  {0pt}
  {3pt plus 1pt minus 1pt}
  {1pt plus 0pt minus 1pt}

\titlespacing*{\paragraph}
  {0pt}
  {2pt plus 1pt minus 0pt}
  {1em}

\setlist{
  nosep,
  leftmargin=*,
  topsep=1pt,
  partopsep=0pt,
  itemsep=0pt,
  parsep=0pt,
  before={\vspace{-1pt}},
  after={\vspace{-1pt}}
}

\AtBeginDocument{%
  \abovedisplayskip      = 3pt plus 1pt minus 1pt
  \belowdisplayskip      = 3pt plus 1pt minus 1pt
  \abovedisplayshortskip = 1pt plus 0pt minus 1pt
  \belowdisplayshortskip = 1pt plus 0pt minus 1pt
}

\AtBeginDocument{%
  \let\OLDthebibliography\thebibliography
  \renewcommand{\thebibliography}[1]{%
    \OLDthebibliography{#1}%
    \setlength{\itemsep}{0pt plus 0.3pt}%
    \setlength{\parsep}{0pt}%
  }%
}

\usepackage[acronym,nopostdot,nonumberlist,nogroupskip]{glossaries-extra}
\setabbreviationstyle[acronym]{long-short}

\newacronym{isac}{ISAC}{Integrated Sensing and Communication}
\newacronym{cav}{CAV}{Connected Autonomous Vehicle}
\newacronym{v2x}{V2X}{Vehicle-to-Everything}
\newacronym{cv2x}{C-V2X}{Cellular Vehicle-to-Everything}
\newacronym{v2v}{V2V}{Vehicle-to-Vehicle}
\newacronym{v2i}{V2I}{Vehicle-to-Infrastructure}
\newacronym{v2n}{V2N}{Vehicle-to-Network}
\newacronym{v2p}{V2P}{Vehicle-to-Pedestrian}
\newacronym{5gaa}{5GAA}{5G Automotive Association}
\newacronym{3gpp}{3GPP}{3rd Generation Partnership Project}
\newacronym{ieee}{IEEE}{Institute of Electrical and Electronics Engineers}
\newacronym{ml}{ML}{Machine Learning}
\newacronym{dl}{DL}{Deep Learning}
\newacronym{rl}{RL}{Reinforcement Learning}
\newacronym{drl}{DRL}{Deep Reinforcement Learning}
\newacronym{fl}{FL}{Federated Learning}
\newacronym{cnn}{CNN}{Convolutional Neural Network}
\newacronym{rnn}{RNN}{Recurrent Neural Network}
\newacronym{lstm}{LSTM}{Long Short-Term Memory}
\newacronym{gru}{GRU}{Gated Recurrent Unit}
\newacronym{gnn}{GNN}{Graph Neural Network}
\newacronym{los}{LoS}{Line-of-Sight}
\newacronym{nlos}{NLoS}{Non-Line-of-Sight}
\newacronym{mimo}{MIMO}{Multiple-Input Multiple-Output}
\newacronym{ofdm}{OFDM}{Orthogonal Frequency Division Multiplexing}
\newacronym{otfs}{OTFS}{Orthogonal Time Frequency Space}
\newacronym{fmcw}{FMCW}{Frequency-Modulated Continuous Wave}
\newacronym{rsu}{RSU}{Roadside Unit}
\newacronym{bs}{BS}{Base Station}
\newacronym{ue}{UE}{User Equipment}
\newacronym{csi}{CSI}{Channel State Information}
\newacronym{snr}{SNR}{Signal-to-Noise Ratio}
\newacronym{sinr}{SINR}{Signal-to-Interference-plus-Noise Ratio}
\newacronym{scnr}{SCNR}{Signal-to-Clutter-plus-Noise Ratio}
\newacronym{ris}{RIS}{Reconfigurable Intelligent Surface}
\newacronym{irs}{IRS}{Intelligent Reflecting Surface}
\newacronym{uav}{UAV}{Uncrewed Aerial Vehicle}
\newacronym{gnss}{GNSS}{Global Navigation Satellite System}
\newacronym{gps}{GPS}{Global Positioning System}
\newacronym{lidar}{LiDAR}{Light Detection and Ranging}
\newacronym{radar}{RADAR}{Radio Detection and Ranging}
\newacronym{crb}{CRB}{Cram\'er--Rao Bound}
\newacronym{mse}{MSE}{Mean Squared Error}
\newacronym{rmse}{RMSE}{Root Mean Squared Error}
\newacronym{doa}{DoA}{Direction of Arrival}
\newacronym{aoa}{AoA}{Angle of Arrival}
\newacronym{aod}{AoD}{Angle of Departure}
\newacronym{toa}{ToA}{Time of Arrival}
\newacronym{tdoa}{TDoA}{Time Difference of Arrival}
\newacronym{rcs}{RCS}{Radar Cross Section}
\newacronym{papr}{PAPR}{Peak-to-Average Power Ratio}
\newacronym{sic}{SIC}{Self-Interference Cancellation}
\newacronym{ici}{ICI}{Inter-Carrier Interference}
\newacronym{isi}{ISI}{Inter-Symbol Interference}
\newacronym{mmwave}{mmWave}{Millimeter Wave}
\newacronym{rf}{RF}{Radio Frequency}
\newacronym{kpi}{KPI}{Key Performance Indicator}
\newacronym{qos}{QoS}{Quality of Service}
\newacronym{urllc}{URLLC}{Ultra-Reliable Low-Latency Communication}
\newacronym{mec}{MEC}{Multi-Access Edge Computing}
\newacronym{ai}{AI}{Artificial Intelligence}
\newacronym{adas}{ADAS}{Advanced Driver Assistance System}
\newacronym{iot}{IoT}{Internet of Things}
\newacronym{ntn}{NTN}{Non-Terrestrial Network}
\newacronym{thz}{THz}{Terahertz}
\newacronym{qam}{QAM}{Quadrature Amplitude Modulation}
\newacronym{slam}{SLAM}{Simultaneous Localization and Mapping}
\newacronym{vae}{VAE}{Variational Autoencoder}
\newacronym{llm}{LLM}{Large Language Model}
\newacronym{capex}{CAPEX}{Capital Expenditure}
\newacronym{roi}{ROI}{Return on Investment}
\newacronym{qpsk}{QPSK}{Quadrature Phase-Shift Keying}
\newacronym{sto}{STO}{Symbol Timing Offset}
\newacronym{cfo}{CFO}{Carrier Frequency Offset}
\newacronym{ula}{ULA}{Uniform Linear Array}
\newacronym{dft}{DFT}{Discrete Fourier Transform}
\newacronym{phy}{PHY}{Physical Layer}
\newacronym{efim}{EFIM}{Equivalent Fisher Information Matrix}
\newacronym{peb}{PEB}{Position Error Bound}
\newacronym{mmse}{MMSE}{Minimum Mean Squared Error}
\newacronym{iov}{IoV}{Internet of Vehicles}
\newacronym{cam}{CAM}{Cooperative Awareness Message}
\newacronym{cfar}{CFAR}{Constant False Alarm Rate}
\newacronym{siso}{SISO}{Single-Input Single-Output}
\newacronym{cpi}{CPI}{Coherent Processing Interval}
\newacronym{dmc}{DMC}{Diffuse Multipath Component}
\newacronym{imm}{IMM}{Interacting Multiple Model}
\newacronym{dsrc}{DSRC}{Dedicated Short-Range Communications}
\newacronym{ca}{CA}{Carrier Aggregation}
\newacronym{ima}{IMA}{Intersection Movement Assist}
\newacronym{vru}{VRU}{Vulnerable Road User}
\newacronym{avp}{AVP}{Automated Valet Parking}
\newacronym{stap}{STAP}{Space-Time Adaptive Processing}
\newacronym{afdm}{AFDM}{Affine Frequency Division Multiplexing}
\newacronym{cnr}{CNR}{Clutter-to-Noise Ratio}
\newacronym{adc}{ADC}{Analog-to-Digital Converter}
\newacronym{fov}{FoV}{Field of View}
\newacronym{fpga}{FPGA}{Field-Programmable Gate Array}
\newacronym{gpu}{GPU}{Graphics Processing Unit}
\newacronym{trp}{TRP}{Transmission and Reception Point}
\newacronym{gnb}{gNB}{Next-Generation NodeB}
\newacronym{vue}{VUE}{Vehicular User Equipment}
\newacronym{knn}{KNN}{$k$-Nearest Neighbors}
\newacronym{mlp}{MLP}{Multi-Layer Perceptron}
\newacronym{yolo}{YOLO}{You Only Look Once}
\newacronym{ekf}{EKF}{Extended Kalman Filter}
\newacronym{ho}{HO}{Handover}
\newacronym{hetnet}{HetNet}{Heterogeneous Network}
\newacronym{fsk}{FSK}{Frequency-Shift Keying}
\newacronym{dfrc}{DFRC}{Dual-Function Radar-Communication}
\newacronym{dqn}{DQN}{Deep Q-Network}
\newacronym{mdp}{MDP}{Markov Decision Process}
\newacronym{ddpg}{DDPG}{Deep Deterministic Policy Gradient}
\newacronym{qtn}{QTN}{Quantum-Transformer Network}
\newacronym{ann}{ANN}{Artificial Neural Network}
\newacronym{dnn}{DNN}{Deep Neural Network}
\newacronym{rssi}{RSSI}{Received Signal Strength Indicator}
\newacronym{vaa}{VAA}{Virtual Antenna Array}
\newacronym{spwvd}{SPWVD}{Smoothed Pseudo Wigner--Ville Distribution}
\newacronym{bpsk}{BPSK}{Binary Phase-Shift Keying}
\newacronym{lfm}{LFM}{Linear Frequency Modulation}
\newacronym{dsb}{DSB}{Double Sideband}
\newacronym{am}{AM}{Amplitude Modulation}
\newacronym{vgg}{VGG}{Visual Geometry Group}
\newacronym{esprit}{ESPRIT}{Estimation of Signal Parameters via Rotational Invariance Techniques}
\newacronym{music}{MUSIC}{Multiple Signal Classification}
\newacronym{som}{SoM}{Synesthesia of Machines}
\newacronym{ota}{OTA}{Over-the-Air}
\newacronym{ar}{AR}{Augmented Reality}
\newacronym{vr}{VR}{Virtual Reality}
\newacronym{redcap}{RedCap}{Reduced Capability}
\newacronym{tdm}{TDM}{Time-Division Multiplexing}
\newacronym{snsju}{SNS JU}{Smart Networks and Services Joint Undertaking}
\newacronym{imu}{IMU}{Inertial Measurement Unit}
\newacronym{pll}{PLL}{Phase-Locked Loop}
\newacronym{pa}{PA}{Power Amplifier}
\newacronym{em}{EM}{Electromagnetic}
\newacronym{lte}{LTE}{Long Term Evolution}
\newacronym{acc}{ACC}{Adaptive Cruise Control}
\newacronym{aeb}{AEB}{Autonomous Emergency Braking}
\newacronym{srr}{SRR}{Short-Range Radar}
\newacronym{mrr}{MRR}{Medium-Range Radar}
\newacronym{lrr}{LRR}{Long-Range Radar}
\newacronym{eirp}{EIRP}{Equivalent Isotropically Radiated Power}
\newacronym{pim}{PIM}{Pulse Interval Modulation}
\newacronym{psk}{PSK}{Phase-Shift Keying}
\newacronym{mac}{MAC}{Medium Access Control}
\newacronym{sc}{SC}{Single-Carrier}
\newacronym{scfdma}{SC-FDMA}{Single-Carrier Frequency Division Multiple Access}
\newacronym{ocdm}{OCDM}{Orthogonal Chirp Division Multiplexing}
\newacronym{cp}{CP}{Cyclic Prefix}
\newacronym{dac}{DAC}{Digital-to-Analog Converter}
\newacronym{fft}{FFT}{Fast Fourier Transform}
\newacronym{bc}{BC}{Broadcast Channel}
\newacronym{nlms}{NLMS}{Normalized Least Mean Squares}
\newacronym{inr}{INR}{Interference-to-Noise Ratio}
\newacronym{ber}{BER}{Bit Error Rate}
\newacronym{awgn}{AWGN}{Additive White Gaussian Noise}
\newacronym{e2e-pb}{E2E-PB}{End-to-End Predictive Beamforming}
\newacronym{mmff-net}{MMFF-Net}{Multi-Modal Feature Fusion Network}
\newacronym{etsi}{ETSI}{European Telecommunications Standards Institute}
\newacronym{svd}{SVD}{Singular Value Decomposition}
\newacronym{ls}{LS}{Least Squares}
\newacronym{ccdf}{CCDF}{Complementary Cumulative Distribution Function}
\newacronym{cdf}{CDF}{Cumulative Distribution Function}
\newacronym{ddos}{DDoS}{Distributed Denial of Service}
\newacronym{rdm}{RDM}{Range-Division Multiplexing}
\newacronym{ddm}{DDM}{Doppler-Division Multiplexing}
\newacronym{upa}{UPA}{Uniform Planar Array}
\newacronym{sp}{SP}{Scattering Point}
\newacronym{nr}{NR}{New Radio}
\newacronym{simo}{SIMO}{Single-Input Multiple-Output}
\newacronym{lmmse}{LMMSE}{Linear Minimum Mean Squared Error}
\newacronym{st}{ST}{Subspace Trade-Off}
\newacronym{drt}{DRT}{Deterministic--Random Trade-Off}
\newacronym{fim}{FIM}{Fisher Information Matrix}
\newacronym{re}{RE}{Resource Element}
\newacronym{si}{SI}{Self-Interference}
\newacronym{crlb}{CRLB}{Cram\'er--Rao Lower Bound}
\newacronym{gospa}{GOSPA}{Generalized Optimal Sub-Pattern Assignment}
\newacronym{harq}{HARQ}{Hybrid Automatic Repeat Request}
\newacronym{ldpc}{LDPC}{Low-Density Parity-Check}
\newacronym{os}{OS}{Order Statistics}
\newacronym{esi}{ESI}{Equidistant Subcarrier Interleaving}
\newacronym{nmse}{NMSE}{Normalized Mean Squared Error}
\newacronym{omp}{OMP}{Orthogonal Matching Pursuit}
\newacronym{dmrs}{DMRS}{Demodulation Reference Signal}

\usepackage{comment}               
\usepackage{xspace}                

\usepackage{url}

\usepackage[
    hidelinks,              
    breaklinks=true,        
    hypertexnames=false,    
    plainpages=false,       
    pdfpagelabels=true,     
    bookmarksnumbered=true, 
    unicode=true,           
    pdftex                  
]{hyperref}

\hypersetup{
    colorlinks=true,
    linkcolor=blue,
    citecolor=blue,
    urlcolor=blue,
    pdfauthor={Mohamed Ababsa, Soheyb Ribouh, Yassin El Hillali, Atika RIVENQ},
    pdftitle={Integrated Sensing and Communication for Connected and Autonomous Vehicles: From Theory to Practice},
    pdfsubject={ISAC for CAVs Survey},
    pdfkeywords={Integrated sensing and communication, connected autonomous vehicles, V2X, 6G, machine learning, radar, wireless communication, cooperative perception},
    pdfstartview=FitH,
    pdfcreator={LaTeX with IEEEtran class},
    pdfproducer={pdfLaTeX}
}

\makeatletter
\let\Hy@backout\@gobble
\makeatother

\usepackage[capitalise,noabbrev]{cleveref}

\crefname{section}{Section}{Sections}
\crefname{subsection}{Subsection}{Subsections}
\crefname{subsubsection}{Subsection}{Subsections}
\crefname{equation}{Eq.}{Eqs.}
\crefname{figure}{Fig.}{Figs.}
\crefname{table}{Table}{Tables}

\newcommand{\eg}{\textit{e.g.},\xspace}
\newcommand{\ie}{\textit{i.e.},\xspace}

\newcommand{\etal}{\textit{et~al.}}

\newcommand{\vect}[1]{\boldsymbol{#1}}
\newcommand{\mat}[1]{\mathbf{#1}}

\ifCLASSINFOpdf
\else
\fi

\begin{document}

\title{Integrated Sensing and Communication for Connected Autonomous Vehicles: From Theory to Practice}

\author{Mohamed~Ababsa,
        Soheyb~Ribouh,
        Yassin~El~Hillali,
        and~Atika~Rivenq

\thanks{M.~Ababsa, Y.~El~Hillali, and A.~Rivenq are with the Institut d'Électronique, de Microélectronique et de Nanotechnologie (IEMN), CNRS UMR~8520, Université Polytechnique Hauts-de-France, F-59313 Valenciennes, France 
(e-mail: \{mohamed.ababsa, yassin.elhillali, atika.menhaj\}@uphf.fr).}

\thanks{S.~Ribouh is with Normandie Univ, Univ Rouen Normandie, INSA Rouen Normandie, Université Le Havre Normandie, LITIS UR~4108, F-76000 Rouen, France 
(e-mail: soheyb.ribouh@univ-rouen.fr).}

\thanks{A.~Rivenq is also with TICLab, Université Internationale de Rabat (UIR), Technopolis Rabat-Shore, Sala Al Jadida, 11100 Salé, Morocco 
(e-mail: atika.menhaj@uir.ac.ma).}
}

\markboth{}%
{Ababsa \MakeLowercase{\textit{et al.}}: ISAC for Connected Autonomous Vehicles}

\maketitle

\begin{abstract}
Building fully autonomous vehicles requires integrating two main systems that have traditionally been designed separately, namely wireless communication and sensing. The \gls{isac} paradigm addresses this challenge by enabling both functions to share the spectrum, the waveform, and the hardware of a single system, thereby converting their mutual interference into a cooperative advantage. For \glspl{cav}, \gls{isac} thus reduces the redundancy of onboard radio hardware, allocates the spectrum dynamically, and lets each function assist the other, since sensing anticipates beams and blockages while communication signals locate and track road users. Practical deployment, however, remains challenging, as high vehicle mobility induces strong Doppler shifts, monostatic transceivers suffer from \gls{si}, and bistatic and networked sensing require nanosecond-level synchronization. Dense urban scenes further cause frequent blockage, clutter, and ambiguous echo-to-user association, while standardization is still at an early stage, since the Release~20 study is limited to aerial targets. To address these issues, this survey provides an end-to-end treatment of \gls{isac} for \glspl{cav} built around a unified communication-centric \gls{mimo}-\gls{ofdm} framework that covers the six sensing modes of 3GPP. On this basis, it translates the vehicular requirements of 3GPP, 5GAA, and ETSI into system parameters, compares learning-based methods for sensing-aided communication and communication-aided sensing by readiness level, and organizes datasets, simulators, testbeds, and field trials into a validation hierarchy, before framing each open challenge with a measurable criterion for success. Whereas existing surveys address \gls{isac} from isolated perspectives, this work therefore provides a unified framework that bridges the gap between laboratory research and real-world \gls{cav} deployment.
\end{abstract}

\begin{IEEEkeywords}
Integrated sensing and communication, connected autonomous vehicles, 6G wireless networks, vehicle-to-everything, radar sensing, vehicular channel modeling, waveform design, machine learning.
\end{IEEEkeywords}


\section{Introduction}
\label{sec:introduction}
\IEEEPARstart{A}{utonomous} vehicles are changing how we approach road safety, traffic management, and urban transportation. At the heart of this evolution are \glspl{cav}, which combine onboard sensors such as radar, \gls{lidar}, cameras, \gls{gnss}, and inertial measurement units with wireless connectivity, so that vehicles can share information and coordinate their decisions~\cite{noor20226g}. Through cooperative perception and collaborative communication, \glspl{cav} thus overcome the limited awareness of standalone vehicles, which perceive only what their own sensors can reach. This connectivity is provided by \gls{cv2x}, which \gls{3gpp} has standardized from LTE-V2X to 5G NR-V2X and continues to evolve toward 5G-Advanced and 6G. Its specifications set normative requirements for safety-critical services such as cooperative collision avoidance, sensor sharing, platooning, and remote driving~\cite{3gpp_ts22186_2026}.

Among these onboard sensors, automotive radar has become essential because it measures the range and velocity of surrounding objects as well as their direction, even in adverse weather and darkness where cameras and \gls{lidar} degrade~\cite{engels2021automotive}. Moreover, radar and cellular communication have converged technologically, since automotive radars operate at 76--81~GHz while 5G \gls{nr} uses \gls{mmwave} bands up to 71~GHz. Both systems thus radiate wideband signals through antenna arrays, and their echoes or channels reveal the delay, Doppler, and angle of the propagation paths. In principle, one transceiver could therefore serve both functions, which motivates their integration. Keeping them separate, in contrast, imposes four constraints on future \gls{cav} deployments:

\begin{itemize}
\item \emph{Hardware Redundancy and Cost:}
A vehicle already carries several radars, \gls{lidar} units, and cameras alongside separate cellular modems and antennas. Since each subsystem has its own \gls{rf} chain, cost, power, and installation space grow as \gls{mmwave} arrays are added for 5G and 6G, whereas reusing antennas and \gls{rf} components between both functions reduces them~\cite{5gaa2025isac}.

\item \emph{Spectrum Fragmentation:}
Radar reserves up to 5~GHz at 76--81~GHz for sensing alone, while a 5G \gls{nr} carrier below 52.6~GHz spans at most 400~MHz. Meanwhile, sensor sharing between vehicles may require up to 1000~Mbps per link~\cite{3gpp_ts22186_2026}, a varying demand that a static partition between the two functions cannot follow~\cite{liu2022integrated}.

\item \emph{Conflicting Physical-Layer Requirements:}
Radar favors deterministic, constant-envelope waveforms such as chirps, whereas communication favors random, high-order modulated \gls{ofdm} symbols with a high \gls{papr}~\cite{liu2026sensing}. When the two systems share a band without coordination, these mismatched waveforms interfere and degrade both functions~\cite{niu2024interference}.

\item \emph{Untapped Cross-Domain Information:}
Since separate systems do not exchange their observations, onboard radar ignores the multipath of the received \gls{csi}, which encodes scatterer geometry, blockage likelihood, and user kinematics~\cite{ge2025sensing}. Likewise, beam management reacts to link degradation instead of pre-aligning beams on tracked trajectories~\cite{liu2020radar,charan2021vision}. This isolation duplicates inference and limits the situational awareness that cooperative driving demands.
\end{itemize}

\begin{figure*}[t]
\centering
\includegraphics[width=0.80\textwidth,height=1.0\textheight,keepaspectratio]{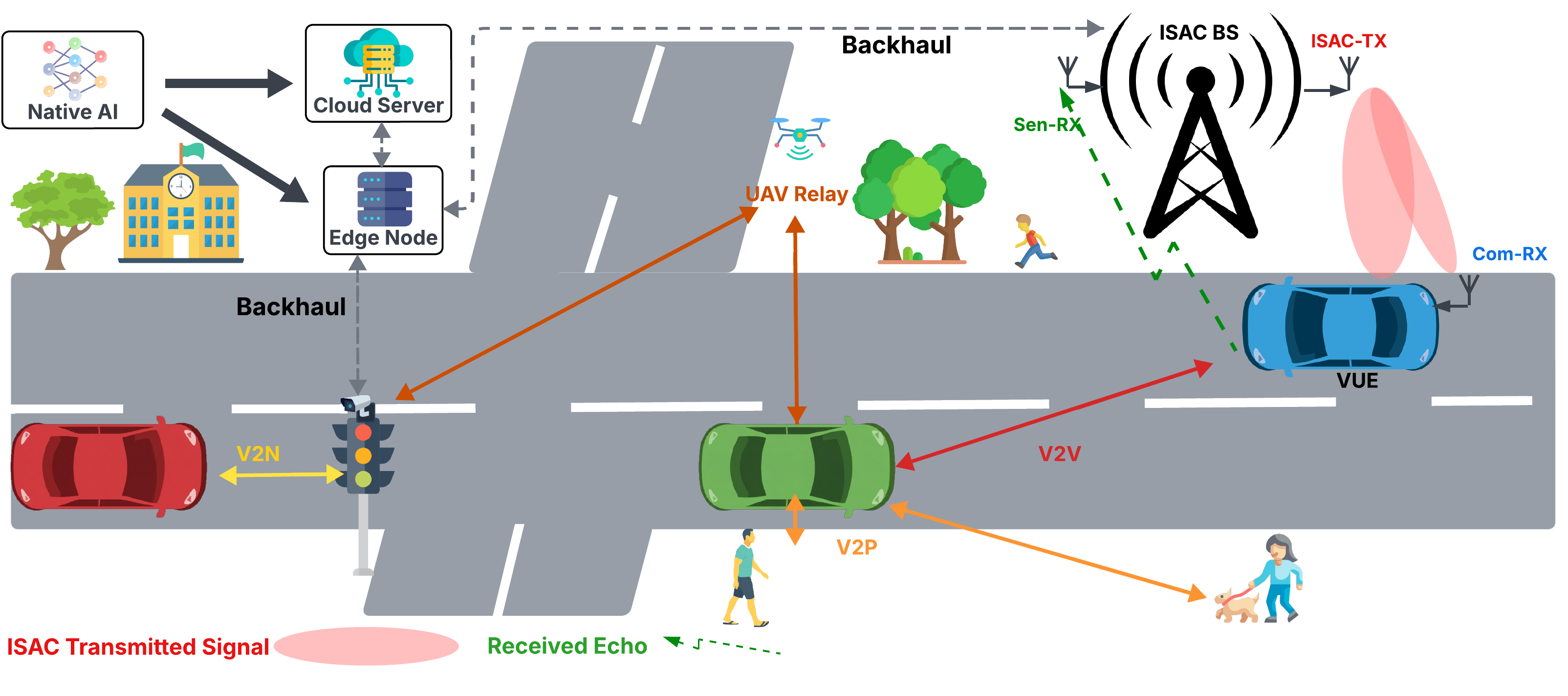}
\caption{Illustrative urban \gls{cv2x} scenario highlighting 
four enabling technologies: (1)~\gls{isac}, (2)~\gls{mec} 
nodes, (3)~Native \gls{ai}, and (4)~a \gls{uav} relay for 
non-terrestrial connectivity. Standard Vehicle-to-Vehicle 
(V2V), Vehicle-to-Infrastructure (V2I), Vehicle-to-Pedestrian 
(V2P), and Vehicle-to-Network (V2N) links are depicted. 
The broadcast channel topology uses a monostatic \gls{bs}, 
where an ISAC-TX emits a waveform for simultaneous 
communication and radar sensing; the VUE decodes the 
communication component while the co-located Sen-RX estimates 
target parameters.}
\label{fig:demonstrative_isac_scenario}
\end{figure*}

Overcoming these constraints requires more than improving each subsystem separately. Among the enablers envisioned for 6G vehicular networks, such as \gls{mec}, native \gls{ai}, \gls{ntn}, and \gls{thz} communications~\cite{noor20226g}, \gls{isac} addresses them most directly, since it lets sensing and communication share the spectrum, the waveform, and the hardware of a single system~\cite{liu2022integrated}. The ITU-R has accordingly listed \gls{isac} among the six usage scenarios of IMT-2030~\cite{itur_m2160_2023}, and its research has since broadened from single-cell to networked and multimodal designs~\cite{zhang2026integrated}. The urban \gls{v2x} scenario in \cref{fig:demonstrative_isac_scenario} illustrates how \gls{isac} interacts with the other enablers in a realistic deployment, where it brings four practical gains for \glspl{cav}:

\begin{itemize}
\item \emph{Hardware Consolidation:}
Reusing the antennas, \gls{rf} chains, and baseband of a cellular transceiver for sensing reduces cost and installation space, while complementing rather than replacing onboard sensors~\cite{5gaa2025isac}. A 400~MHz carrier at 28~GHz, for instance, already yields a monostatic range resolution of 0.375~m, which meets the 1~m required by most vehicular use cases but not the centimeter level of short-range radar.

\item \emph{Dynamic Spectrum Sharing:}
Instead of a fixed partition, \gls{isac} shares the time--frequency resources between both functions according to the driving context~\cite{hieu2022transferable}. The reference signals that 5G \gls{nr} already transmits can moreover detect passing vehicles~\cite{nataraja2025integrated}, so that dedicated sensing resources are added only when the scene requires them.

\item \emph{Bidirectional Synergy:}
Radar echoes enable predictive beam alignment, reaching 93.5\% top-5 accuracy against 63\% for angle search on real 60~GHz data~\cite{demirhan2022radarbeam}. Conversely, communication channels act as sensing observations, as the \gls{csi} of a single \gls{bs} locates vehicles with a 0.67~m median error in ray-traced streets~\cite{pan2026large} and vehicle-mounted channel measurements reconstruct the street as a point cloud~\cite{song2025deep}.

\item \emph{Cooperative Network Sensing:}
Distributing \gls{isac} over several \glspl{bs} and \glspl{rsu} adds a geometric diversity that no single sensor offers, and a 13-site field trial at 4.9~GHz has already tracked \glspl{uav} with 14~m accuracy and 3\% false alarms~\cite{liu2026cooperative}. Combined with \gls{mec}, such a network can warn vehicles of hazards that lie beyond the reach of their own sensors~\cite{5gaa2025isac}.
\end{itemize}

Nonetheless, realizing these gains in vehicular networks remains challenging. At the physical layer, the high Doppler shifts of fast vehicles erode the orthogonality between \gls{ofdm} subcarriers, while a monostatic transceiver must protect its receiver from its own transmission. Bistatic and networked sensing avoid this leakage but require nanosecond-level synchronization between nodes instead, since an inter-node timing offset of only 65~ns already biases the measured bistatic range by about 20~m~\cite{liu2026cooperative}. Urban scenes add frequent blockage and dense clutter, and their closely spaced vehicles make it difficult to associate each echo with its user. Although the Release~19 channel model now captures these propagation effects through separate target, background, and blockage components~\cite{3gpp_tr38901_v19}, standardization remains at an early stage. Release~19 also specified the service requirements of sensing~\cite{3gpp_ts22137_2026}, but the Release~20 study is limited to \glspl{uav} sensed by a single \gls{bs}~\cite{3gpp_tr38765_2026}, so that vehicular targets are mostly addressed in pre-standard reports~\cite{5gaa2025isac,etsi_gr_isc001_2025}. Existing surveys, in turn, treat \gls{isac} from specific perspectives such as waveform design, channel modeling, or \gls{ml}, and those focused on vehicles mainly address sensing-aided communication, whereas requirements, datasets, and validation tools are rarely examined together. Against this backdrop, four questions shape the scope of this survey:

\begin{enumerate}
    \item \emph{How can a single communication-centric \gls{mimo}-\gls{ofdm} model describe all sensing modes, from the transmitter through the vehicular channel to the communication and sensing receivers, and which trade-off between rate and estimation accuracy does it imply?}

    \item \emph{Which sensing requirements do standardization bodies set for vehicular use cases, and which bandwidth, observation time, and array aperture must a 5G \gls{nr} system provide to meet them?}

    \item \emph{What do learning-based methods gain over model-based baselines in sensing-aided communication and in communication-aided sensing, and under which data, complexity, and readiness level are these gains established?}

    \item \emph{To what extent do current datasets, simulators, testbeds, and field trials support credible validation of vehicular \gls{isac}, and which assumptions lead to optimistic conclusions?}

    \item \emph{Which limitations remain when moving from idealized models to deployment, and what would constitute progress toward resolving them?}
\end{enumerate}

\subsection{Literature Review and Research Gap Analysis}

The related works were identified through a structured search of IEEE Xplore and Scopus covering 2021 to 2026, the period in which \gls{isac} emerged as a key 6G technology and entered standardization, whereas earlier radar--communication surveys are discussed in \cref{sec:background}. The search string combined the names of the field, namely \emph{integrated sensing and communication}, \emph{joint communication and radar sensing}, \emph{joint radar-communication}, and \emph{dual-function radar-communication}, with \emph{survey}, \emph{tutorial}, or \emph{review}, with and without vehicular terms such as \gls{v2x}. We retained peer-reviewed journal and magazine articles centered on \gls{isac} whose content applies to vehicular networks, either because they target vehicles or because they establish the models and methods on which vehicular \gls{isac} builds. Conference papers and preprints were excluded, as were surveys that devote a single section to \gls{isac}, focus on one enabling technology such as reconfigurable intelligent surfaces, or target non-vehicular applications. Screening the titles and abstracts and then the full texts, complemented by backward and forward snowballing, yielded 19 surveys that review \gls{isac} from fundamental limits to vehicular applications and learning-based methods. We classify them into five themes and compare their coverage in \cref{tab:isac_surveys}:

\begin{table*}[!t]
\centering
\caption{Coverage of related \gls{isac} surveys and this work. CAV focus: vehicles as the primary application. C1: signal model from the transmitter to both receivers. C2: sensing modes and their geometry. C3: vehicular impairments (Doppler, blockage, extended targets, synchronization). C4: performance metrics and communication--sensing trade-off. C5: standardization status. C6: translation of \gls{cav} requirements into system parameters. C7: sensing-aided communication. C8: communication-aided sensing. C9: per-work comparison stating evaluation maturity. C10: datasets and simulators. C11: prototypes, testbeds, and trials. C12: lessons or design guidelines. C13: alternative waveforms. C14: information-theoretic limits. C15: hardware design. \DSfull~dedicated subsection, equations, or comparison table, \DSpart~paragraph-level treatment, \DSno~absent or only mentioned.}
\label{tab:isac_surveys}
\fontsize{6pt}{7.2pt}\selectfont
\setlength{\tabcolsep}{1.6pt}
\renewcommand{\arraystretch}{1.02}
\newcolumntype{Y}{>{\centering\arraybackslash}p{0.87cm}}
\newcolumntype{R}{>{\centering\arraybackslash}p{0.93cm}}
\begin{tabular}{@{} >{\raggedright\arraybackslash}p{2.35cm} *{16}{Y} @{}}
\toprule
\multicolumn{1}{@{}l}{} &
\multicolumn{1}{c}{\cellcolor{ieeelightteal}\textbf{\textsc{Scope}}} &
\multicolumn{4}{c}{\cellcolor{ieeelightorange}\textbf{\textsc{Modeling}}} &
\multicolumn{2}{c}{\cellcolor{ieeelightblue}\textbf{\textsc{Requirements}}} &
\multicolumn{3}{c}{\cellcolor{ieeelightwine}\textbf{\textsc{Algorithms}}} &
\multicolumn{3}{c}{\cellcolor{ieeelightgreen}\textbf{\textsc{Validation}}} &
\multicolumn{3}{c@{}}{\cellcolor{headerblue!10}\textbf{\textsc{Complementary}}} \\
\arrayrulecolor{white}\specialrule{1.2pt}{0pt}{0pt}\arrayrulecolor{black}
\cellcolor{headerblue}\textcolor{white}{\textbf{Ref.\ (year)}} &
\cellcolor{headerblue}\textcolor{white}{\textbf{\makecell{CAV\\focus}}} &
\cellcolor{headerblue}\textcolor{white}{\textbf{C1}} &
\cellcolor{headerblue}\textcolor{white}{\textbf{C2}} &
\cellcolor{headerblue}\textcolor{white}{\textbf{C3}} &
\cellcolor{headerblue}\textcolor{white}{\textbf{C4}} &
\cellcolor{headerblue}\textcolor{white}{\textbf{C5}} &
\cellcolor{headerblue}\textcolor{white}{\textbf{C6}} &
\cellcolor{headerblue}\textcolor{white}{\textbf{C7}} &
\cellcolor{headerblue}\textcolor{white}{\textbf{C8}} &
\cellcolor{headerblue}\textcolor{white}{\textbf{C9}} &
\cellcolor{headerblue}\textcolor{white}{\textbf{C10}} &
\cellcolor{headerblue}\textcolor{white}{\textbf{C11}} &
\cellcolor{headerblue}\textcolor{white}{\textbf{C12}} &
\cellcolor{headerblue}\textcolor{white}{\textbf{C13}} &
\cellcolor{headerblue}\textcolor{white}{\textbf{C14}} &
\cellcolor{headerblue}\textcolor{white}{\textbf{C15}} \\
\midrule
\multicolumn{17}{@{}l@{}}{\cellcolor{headerblue!10}\textbf{\textsc{Fundamentals and Performance Limits}}} \\
\cite{liu2022integrated} (2022)
& \DSpart
& \DSpart & \DSpart & \DSpart & \DSfull
& \DSpart & \DSpart
& \DSfull & \DSfull & \DSpart
& \DSno & \DSpart & \DSfull
& \DSfull & \DSfull & \DSno \\
\rowcolor{gray!6}
\cite{zhang2021enabling} (2022)
& \DSno
& \DSpart & \DSfull & \DSpart & \DSpart
& \DSpart & \DSno
& \DSpart & \DSfull & \DSpart
& \DSno & \DSno & \DSfull
& \DSfull & \DSpart & \DSpart \\
\cite{liu2022survey} (2022)
& \DSno
& \DSpart & \DSpart & \DSno & \DSfull
& \DSno & \DSno
& \DSno & \DSpart & \DSpart
& \DSno & \DSno & \DSfull
& \DSpart & \DSfull & \DSno \\
\rowcolor{gray!6}
\cite{lu2024integrated} (2024)
& \DSno
& \DSno & \DSpart & \DSpart & \DSfull
& \DSno & \DSno
& \DSpart & \DSpart & \DSpart
& \DSno & \DSno & \DSfull
& \DSpart & \DSfull & \DSno \\
\cite{zhang2026integrated} (2026)
& \DSno
& \DSno & \DSfull & \DSpart & \DSpart
& \DSfull & \DSpart
& \DSpart & \DSpart & \DSpart
& \DSfull & \DSpart & \DSfull
& \DSfull & \DSpart & \DSpart \\
\rowcolor{gray!6}
\cite{dai2025tutorial} (2026)
& \DSno
& \DSfull & \DSfull & \DSpart & \DSpart
& \DSpart & \DSpart
& \DSpart & \DSfull & \DSpart
& \DSno & \DSpart & \DSfull
& \DSpart & \DSno & \DSfull \\
\multicolumn{17}{@{}l@{}}{\cellcolor{headerblue!10}\textbf{\textsc{Waveforms, Interference, and Channel Modeling}}} \\
\cite{wei2023integrated} (2023)
& \DSno
& \DSpart & \DSno & \DSpart & \DSpart
& \DSpart & \DSno
& \DSno & \DSfull & \DSpart
& \DSno & \DSno & \DSno
& \DSfull & \DSno & \DSno \\
\rowcolor{gray!6}
\cite{niu2024interference} (2025)
& \DSno
& \DSpart & \DSpart & \DSpart & \DSpart
& \DSno & \DSno
& \DSno & \DSpart & \DSpart
& \DSno & \DSno & \DSno
& \DSno & \DSno & \DSno \\
\cite{gutierrez2025channel} (2025)
& \DSfull
& \DSpart & \DSfull & \DSfull & \DSno
& \DSno & \DSno
& \DSno & \DSno & \DSno
& \DSpart & \DSno & \DSpart
& \DSno & \DSno & \DSno \\
\multicolumn{17}{@{}l@{}}{\cellcolor{headerblue!10}\textbf{\textsc{Learning-Driven and Multimodal \gls{isac}}}} \\
\cite{demirhan2023integrated} (2023)
& \DSpart
& \DSno & \DSno & \DSno & \DSno
& \DSno & \DSno
& \DSfull & \DSpart & \DSno
& \DSpart & \DSno & \DSno
& \DSpart & \DSno & \DSno \\
\rowcolor{gray!6}
\cite{cheng2024intelligent} (2024)
& \DSpart
& \DSpart & \DSno & \DSpart & \DSno
& \DSno & \DSno
& \DSfull & \DSfull & \DSpart
& \DSfull & \DSpart & \DSfull
& \DSpart & \DSno & \DSno \\
\cite{luong2026advanced} (2026)
& \DSpart
& \DSno & \DSno & \DSno & \DSpart
& \DSno & \DSno
& \DSfull & \DSfull & \DSpart
& \DSno & \DSno & \DSpart
& \DSpart & \DSno & \DSno \\
\multicolumn{17}{@{}l@{}}{\cellcolor{headerblue!10}\textbf{\textsc{Vehicular \gls{isac}}}} \\
\cite{zhong2022empowering} (2022)
& \DSfull
& \DSno & \DSno & \DSpart & \DSno
& \DSpart & \DSpart
& \DSpart & \DSno & \DSno
& \DSno & \DSno & \DSno
& \DSfull & \DSno & \DSno \\
\rowcolor{gray!6}
\cite{cheng2022integrated} (2022)
& \DSfull
& \DSno & \DSno & \DSpart & \DSpart
& \DSno & \DSno
& \DSfull & \DSpart & \DSno
& \DSno & \DSno & \DSno
& \DSfull & \DSno & \DSno \\
\cite{du2025toward} (2025)
& \DSfull
& \DSpart & \DSpart & \DSpart & \DSpart
& \DSpart & \DSno
& \DSfull & \DSpart & \DSno
& \DSno & \DSno & \DSno
& \DSpart & \DSno & \DSno \\
\rowcolor{gray!6}
\cite{tan2025multi} (2025)
& \DSfull
& \DSno & \DSno & \DSpart & \DSno
& \DSpart & \DSpart
& \DSfull & \DSno & \DSpart
& \DSfull & \DSpart & \DSfull
& \DSno & \DSno & \DSno \\
\multicolumn{17}{@{}l@{}}{\cellcolor{headerblue!10}\textbf{\textsc{Network Architectures, Standards, and Prototypes}}} \\
\cite{wang2022integrated} (2022)
& \DSno
& \DSpart & \DSno & \DSno & \DSpart
& \DSfull & \DSno
& \DSpart & \DSfull & \DSno
& \DSfull & \DSpart & \DSno
& \DSpart & \DSno & \DSpart \\
\rowcolor{gray!6}
\cite{gonzalez2024integrated} (2024)
& \DSpart
& \DSpart & \DSfull & \DSpart & \DSpart
& \DSpart & \DSpart
& \DSfull & \DSfull & \DSno
& \DSpart & \DSpart & \DSno
& \DSpart & \DSno & \DSpart \\
\cite{luo2026isac} (2026)
& \DSno
& \DSpart & \DSfull & \DSpart & \DSpart
& \DSfull & \DSpart
& \DSpart & \DSpart & \DSpart
& \DSno & \DSfull & \DSfull
& \DSfull & \DSpart & \DSfull \\
\midrule
\rowcolor{ieeelightteal}
\textbf{This work}
& \DSfull
& \DSfull & \DSfull & \DSfull & \DSfull
& \DSfull & \DSfull
& \DSfull & \DSfull & \DSfull
& \DSfull & \DSfull & \DSfull
& \DSpart & \DSpart & \DSpart \\
\bottomrule
\end{tabular}
\end{table*}

\begin{enumerate}
   \item \emph{Fundamentals and Performance Limits:} Early surveys established the foundations of \gls{isac}, Liu~\etal~\cite{liu2022integrated} laid out the performance trade-offs, waveform design, and receive processing of dual-functional networks, and covered both directions of assistance, illustrating sensing-aided communication mainly through \gls{v2i} beam tracking. Zhang~\etal~\cite{zhang2021enabling} then classified the sensing operations and 5G \gls{nr} signals of perceptive mobile networks, whereas Liu~\etal~\cite{liu2022survey} derived the fundamental limits of sensing together with the capacity--distortion trade-off. Subsequent surveys broadened this foundation, as Lu~\etal~\cite{lu2024integrated} structured the field around ten open questions and Zhang~\etal~\cite{zhang2026integrated} traced its evolution toward networked and multimodal \gls{isac} up to \gls{3gpp} Release~19. In parallel, Dai~\etal~\cite{dai2025tutorial} unified \gls{mimo}-\gls{ofdm} sensing across the six modes considered by \gls{3gpp} and extended it from the far field to the near field. Their model, however, neglects the \gls{ici} by assuming Doppler shifts much smaller than the subcarrier spacing, and their far-field analysis applies the same transmit beamformer to all \glspl{re}, so that angles are resolved by the receive array alone. The framework of this survey instead assigns part of the subcarriers to individual transmit antennas, which forms a virtual array and exposes the trade-off between rate and estimation accuracy, while it retains the \gls{ici} caused by fast vehicles. Despite their rigor, all these surveys treat vehicles as one application among many, so that vehicular impairments, \gls{cav} requirements, and vehicular validation remain outside their scope.

    \item \emph{Waveforms, Interference, and Channel Modeling:} At the physical layer, Wei~\etal~\cite{wei2023integrated} reviewed the design, processing, and optimization of \gls{isac} waveforms, from \gls{ofdm} combined with chirps, phase codes, or spread spectrum to \gls{otfs}, together with super-resolution estimators. Niu~\etal~\cite{niu2024interference} complemented this view by classifying how self-interference, mutual interference, clutter, and cross-link interference are suppressed, avoided, or exploited, from a single \gls{bs} to coordinated multipoint systems. Turning to vehicles, Gutiérrez~\etal~\cite{gutierrez2025channel} decomposed the vehicular \gls{isac} channel into communication and sensing components across three sensing modes and identified the measurements still needed to model target kinematics and clutter Doppler. These studies thus examine the waveform and the channel in depth, but they leave aside the requirements, learning methods, and validation of \glspl{cav}.

    \item \emph{Learning-Driven and Multimodal \gls{isac}:} Learning has been surveyed as a means of exploiting the coupling between both functions. Demirhan and Alkhateeb~\cite{demirhan2023integrated} identified ten roles of machine learning in \gls{isac}, from waveform design to sensing-aided beam and blockage prediction, and demonstrated several of them on real vehicular data. Cheng~\etal~\cite{cheng2024intelligent} extended this idea to multimodal sensing, reviewing the datasets, channel models, and algorithms through which cameras, \gls{lidar}, and radar enhance vehicular and aerial links and through which communication supports cooperative perception. More recently, Luong~\etal~\cite{luong2026advanced} surveyed learning algorithms for beamforming, waveform design, angle estimation, resource allocation, and localization. While these surveys establish the potential of learning in both directions, they mostly review methods individually, without comparing their data, complexity, and maturity or relating them to a system model.

    \item \emph{Vehicular \gls{isac}:} Surveys dedicated to vehicles appeared in parallel. Zhong~\etal~\cite{zhong2022empowering} related the \gls{v2x} use cases of \gls{3gpp} to coexistence, cooperation, and co-design principles, while Cheng~\etal~\cite{cheng2022integrated} distinguished functional integration, in which sensing assists vehicular links, from signaling integration through shared waveforms. Du~\etal~\cite{du2025toward} later focused on sensing-assisted beam tracking in \gls{v2i} networks with a case study based on 5G \gls{nr} frames, and Tan and Zhu~\cite{tan2025multi} reviewed multimodal sensing for channel estimation, beam management, and blockage prediction, comparing studies by input data, learning technique, and overhead. These works therefore concentrate on sensing-aided communication, the opposite direction being covered mainly by surveys of vehicular positioning~\cite{saleh2026vehicular}, and none of them provides a signal-level model, quantitative \gls{cav} requirements, or validation beyond datasets.

    \item \emph{Network Architectures, Standards, and Prototypes:} Finally, broader surveys adopt a network-level view. Wang~\etal~\cite{wang2022integrated} combined enabling techniques and \gls{rf} sensing with simulation tools, measured channel data, and the IEEE~802.11bf framework, whereas González-Prelcic~\etal~\cite{gonzalez2024integrated} described the 6G \gls{isac} network, from monostatic, bistatic, and multistatic sensing to radio \gls{slam} and extremely large arrays, supported by experimental positioning and mapping results. Luo~\etal~\cite{luo2026isac} then organized \gls{isac} into a layered architecture and reviewed its enabling technologies, the work items of \gls{3gpp}, ETSI, and IEEE, and the reported prototypes and testbeds. Although these surveys offer the widest coverage of systems and standards, their requirements remain generic, their prototypes are rarely vehicular, and none relates the reported results to the maturity of their evaluation.
\end{enumerate}

\subsection{Motivation, Contributions, and Survey Organization}

\Cref{tab:isac_surveys} shows that existing surveys cover most aspects of \gls{isac} individually, yet none combines them for \glspl{cav}. The surveys that model the system rigorously treat vehicles as one application among many, whereas those dedicated to vehicles focus on sensing-aided communication without a signal-level model. Moreover, no survey translates the requirements of \gls{3gpp}, \gls{5gaa}, and ETSI into the bandwidth, observation time, and aperture that a vehicular system must provide. Likewise, none compares learning-based methods according to the maturity of their evaluation, although the reported gains range from analytical results to field trials, so that the distance between simulated performance and deployment readiness remains implicit. This survey closes these gaps by following a single \gls{mimo}-\gls{ofdm} framework from the signal model to vehicular requirements, learning methods, and validation tools, and makes the following contributions:

\begin{figure*}[!t]
\centering
\includegraphics[width=\textwidth]{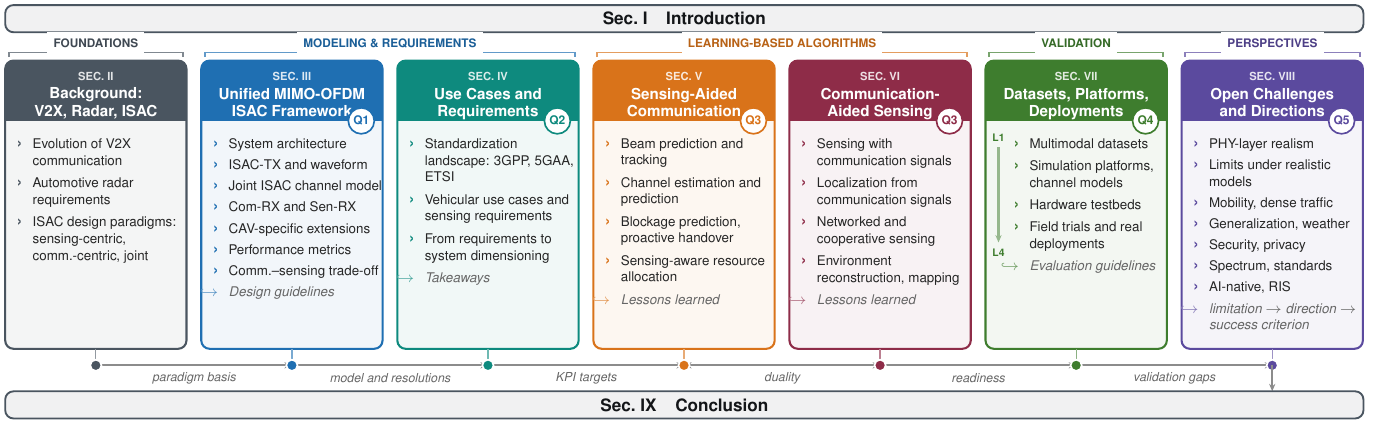}
\caption{Structure of the survey.}
\label{fig:review_organization}
\end{figure*}

\begin{enumerate}
    \item We develop a communication-centric \gls{mimo}-\gls{ofdm} model that follows the signal from the transmitter through the vehicular channel to both receivers and covers the six \gls{3gpp} sensing modes in a single formulation. The model captures Doppler-induced inter-carrier interference, blockage, extended targets, near-field propagation, and synchronization offsets, and states where its ideal assumptions break down. From it, we derive the communication and sensing metrics and characterize the trade-off between rate and estimation accuracy.

    \item We compile the vehicular sensing requirements of \gls{3gpp}, \gls{5gaa}, and ETSI, separating normative specifications from non-binding targets, and translate them into the bandwidth, observation time, aperture, and numerology a 5G \gls{nr} system must provide. This reveals which use cases a single carrier can support.

    \item We compare learning-based methods for sensing-aided communication and communication-aided sensing by side information, data, performance, complexity, and readiness level, which separates simulated gains from those obtained on real data or prototypes and identifies synchronization, calibration, and validation as the main obstacles to deployment.

    \item We organize datasets, simulators, testbeds, and field trials into a hierarchy of increasing maturity, distinguishing peer-reviewed evidence from vendor-reported figures, and indicate which questions each level can answer credibly.

    \item We frame each open challenge as a chain from its current limitation to an open question, a promising direction, and a practical criterion for success.
\end{enumerate}

The remainder of this survey, outlined in \cref{fig:review_organization}, is organized as follows. \Cref{sec:background} reviews the evolution of \gls{v2x} and automotive radar together with the main \gls{isac} design paradigms, on which \cref{sec:framework} builds the unified \gls{mimo}-\gls{ofdm} framework, its vehicular extensions, and the resulting performance metrics and trade-off. \Cref{ISACforCAVs} then maps standardized vehicular use cases and requirements to system dimensioning, before \cref{Sensing-aidedComm,Comm-aidedSensing} review learning-based methods for sensing-aided communication and communication-aided sensing, respectively. Finally, \cref{DatasetsSimulators} organizes the available validation resources from datasets to field trials, \cref{ChallengesFutureTrends} discusses open challenges and future directions, and \cref{Conclusion} concludes the survey.

\section{Background: V2X, Automotive Radar, and ISAC Design Paradigms}
\label{sec:background}
This section reviews the technologies on which \gls{isac} for \glspl{cav} builds. It traces the evolution of \gls{v2x} communication and of automotive radar, whose requirements set the targets of vehicular sensing, and then classifies \gls{isac} designs into \emph{sensing-centric}, \emph{communication-centric}, and \emph{joint paradigms}.

\subsection{Evolution of \gls{v2x} Communication}
\label{subsec:v2x_evolution}
 
\Gls{v2x} communication lets vehicles exchange information with other vehicles, the infrastructure, pedestrians, and the network, \ie \gls{v2v}, \gls{v2i}, \gls{v2p}, and \gls{v2n}, and supports services ranging from basic safety messages to cooperative perception and remote driving~\cite{noor20226g}. Early deployments relied on \gls{dsrc}, standardized as IEEE~802.11p and adopted in Europe as ETSI ITS-G5, which offers short access delays for broadcast safety messages in the 5.9~GHz ITS band but a limited spectral efficiency and throughput due to its contention-based access. IEEE~802.11bd was developed as its backward-compatible successor. In parallel, \gls{3gpp} introduced \gls{cv2x} in Release~14 with an \gls{lte} sidelink over the PC5 interface, which Release~15 enhanced in reliability and resource management~\cite{noor20226g}.
 
Release~16 introduced NR-\gls{v2x}, whose sidelink supports unicast, groupcast, and broadcast with feedback, and targets advanced use cases such as platooning, extended sensors, and remote driving~\cite{noor20226g}. Release~18 further enhanced the 5G system architecture for \gls{v2x} services~\cite{3gpp2024v2x5gs}. In Release~19, \gls{3gpp} specified the service requirements of \gls{isac}~\cite{3gpp_ts22137_2026} and extended its channel model to sensing~\cite{3gpp_tr38901_v19}, while Release~20 studies \gls{isac} for \gls{nr} as a step toward 6G~\cite{3gpp_tr38765_2026}. \Cref{tab:v2x_technologies} summarizes these technologies.

\begin{table*}[t]
\centering
\caption{Evolution of IEEE and \gls{3gpp} \gls{v2x} technologies~\cite{noor20226g,3gpp_tr37985}.}
\label{tab:v2x_technologies}
\fontsize{6pt}{7pt}\selectfont
\setlength{\tabcolsep}{1.6pt}
\renewcommand{\arraystretch}{1.12}
\setlength{\extrarowheight}{0pt}
\begin{tabular}{@{} >{\raggedright\arraybackslash}p{1.9cm} >{\raggedright\arraybackslash}p{0.95cm} >{\raggedright\arraybackslash}p{2.67cm} >{\raggedright\arraybackslash}p{2.75cm} >{\raggedright\arraybackslash}p{1.75cm} >{\raggedright\arraybackslash}p{2.0cm} >{\raggedright\arraybackslash}p{5.29cm} @{}}
\toprule
\rowcolor{headerblue}
\textcolor{white}{\textbf{Technology}} & \textcolor{white}{\textbf{Release}} & \textcolor{white}{\textbf{Band}} & \textcolor{white}{\textbf{Waveform}} & \textcolor{white}{\textbf{Modulation}} & \textcolor{white}{\textbf{Cast type}} & \textcolor{white}{\textbf{Key features}} \\
\midrule
\multicolumn{7}{@{}l}{\cellcolor{ieeelightorange}\textbf{\textsc{IEEE standards}}} \\
ITS-G5/\gls{dsrc} (802.11p) & 2010 & 5.9~GHz, 10~MHz & \gls{ofdm}, 52 subcarriers, 156.25~kHz spacing & BPSK to 64-QAM & Broadcast & Convolutional coding, 3--27~Mbps, derived from 802.11a \\
\rowcolor{lightgray}
NGV (802.11bd) & 2022 & 5.9~GHz, 10/20~MHz, optional 60~GHz & \gls{ofdm}, 802.11ac-based numerology & Up to 256-QAM & Broadcast & LDPC coding, midambles for Doppler tracking, two spatial streams, backward compatible with 802.11p \\
\midrule
\multicolumn{7}{@{}l}{\cellcolor{ieeelightblue}\textbf{\textsc{\gls{3gpp} \gls{lte} \gls{v2x}}}} \\
\gls{lte}-\gls{v2x} & Rel-14 & 5.9~GHz, 10/20~MHz & SC-FDMA, 15~kHz & QPSK, 16-QAM & Broadcast & PC5 sidelink, modes~3 and 4 with sensing-based semi-persistent scheduling \\
\rowcolor{lightgray}
\gls{lte}-eV2X & Rel-15 & 5.9~GHz & SC-FDMA, 15~kHz & Up to 64-QAM & Broadcast & Sidelink carrier aggregation over up to 8 carriers \\
\midrule
\multicolumn{7}{@{}l}{\cellcolor{ieeelightblue}\textbf{\textsc{\gls{3gpp} \gls{nr} \gls{v2x}}}} \\
\gls{nr}-\gls{v2x} & Rel-16 & FR1 (n38, n47, n79), FR2 & CP-OFDM, 15--60~kHz (FR1), 60--120~kHz (FR2) & QPSK to 256-QAM & Broadcast, groupcast, unicast & HARQ feedback, modes~1 and 2, advanced use cases (platooning, extended sensors, remote driving) \\
\rowcolor{lightgray}
\gls{nr} sidelink enh. & Rel-17 & \Same & \Same & \Same & \Same & Power saving (partial sensing, sidelink DRX), inter-UE coordination, UE-to-network relay \\
\gls{nr} sidelink evol. & Rel-18 & Adds unlicensed bands & \Same & \Same & \Same & Sidelink carrier aggregation, unlicensed operation, sidelink positioning \\
\midrule
\multicolumn{7}{@{}l}{\cellcolor{ieeelightteal}\textbf{\textsc{\gls{3gpp} \gls{isac} --- toward joint communication and sensing}}} \\
\gls{isac} requirements and channel model & Rel-19 & 0.5--52.6~GHz & \gls{ofdm} & \NA & \NA & Normative Stage-1 service requirements in TS~22.137~\cite{3gpp_ts22137_2026}, sensing channel model in TR~38.901~\cite{3gpp_tr38901_v19} \\
\rowcolor{lightgray}
\gls{nr} \gls{isac} study & Rel-20 & \NA & \gls{ofdm} & \NA & \NA & Study item on network-based sensing, limited to drones, in TR~38.765~\cite{3gpp_tr38765_2026} \\
\bottomrule
\end{tabular}
\end{table*}

\subsection{Automotive Radar Requirements}
\label{subsec:radar_requirements}
 
Radar has become a core automotive sensor, first for \gls{acc} and \gls{aeb} and now for automated driving. It measures the range, the radial velocity, and the direction of the surrounding objects and, unlike cameras and \gls{lidar}, remains reliable in rain, snow, fog, and darkness~\cite{engels2021automotive}. Short-, medium-, and long-range radars serve parking and urban maneuvers, cut-in detection and lane changes, and highway driving, respectively, with the typical specifications of \cref{tab:radar_specifications}. They operate in the 76--77~GHz band, which permits a higher \gls{eirp} for long range, and in the 77--81~GHz band, whose 4~GHz sweep bandwidth yields range resolutions below 0.2~m. Imaging radars add elevation measurement and denser point clouds through larger virtual arrays~\cite{engels2021automotive}.
 
These specifications characterize dedicated radars and do not transfer directly to communication-centric \gls{isac}. In \gls{nr} frequency range~2, \eg at 28~GHz, the sensing bandwidth is a few hundred MHz rather than 4~GHz, so the range resolution is about an order of magnitude coarser, and the propagation, \gls{rcs}, blockage, and regulatory power limits differ. The radar specifications are therefore targets for vehicular \gls{isac}, not values that it achieves by default.
 
\begin{table}[t]
\centering
\caption{Characteristics of dedicated automotive radars~\cite{itu_m2057}.}
\label{tab:radar_specifications}
\fontsize{6pt}{7pt}\selectfont
\setlength{\tabcolsep}{1.6pt}
\renewcommand{\arraystretch}{1.12}
\setlength{\extrarowheight}{0pt}
\begin{tabular}{@{} >{\raggedright\arraybackslash}p{2.05cm} >{\centering\arraybackslash}p{1.75cm} >{\centering\arraybackslash}p{2.25cm} >{\centering\arraybackslash}p{2.2cm} @{}}
\toprule
\rowcolor{headerblue}
\textcolor{white}{\textbf{Specification}} & \multicolumn{1}{c}{\textcolor{white}{\textbf{LRR}}} & \multicolumn{1}{c}{\textcolor{white}{\textbf{MRR}}} & \multicolumn{1}{c@{}}{\textcolor{white}{\textbf{SRR}}} \\
\midrule
Typical function & \gls{acc}, collision avoidance & Front and corner sensing & Parking, low-speed \gls{aeb} \\
\rowcolor{lightgray}
Sub-band & 76--77~GHz & 77--81~GHz & 77--81~GHz \\
Maximum range & 250~m & 100~m & 50~m \\
\rowcolor{lightgray}
Chirp bandwidth & 1~GHz & 2--4~GHz & 2~GHz \\
Range resolution & 15~cm & 7.5~cm & 7.5~cm \\
\rowcolor{lightgray}
Maximum \gls{eirp} & 55~dBm & 33--45~dBm & 33~dBm \\
Azimuth 3-dB beamwidth & $\pm$5$^\circ$ & $\pm$12.5$^\circ$ to $\pm$16$^\circ$ & $\pm$27$^\circ$ \\
\rowcolor{lightgray}
Elevation 3-dB beamwidth & $\pm$3$^\circ$ & $\pm$5.5$^\circ$ & $\pm$5.5$^\circ$ \\
\bottomrule
\end{tabular}
\end{table}

\subsection{\gls{isac} Design Paradigms}
\label{subsec:design_paradigms}
 
\gls{isac} designs fall into three paradigms according to the function they prioritize. \emph{Sensing-centric} and \emph{communication-centric} designs keep one function primary and embed the other with minimal impact, whereas \emph{joint designs} treat both functions symmetrically. The paradigms differ in the signals they start from:

\subsubsection{Radar and communication signals}
radars typically use pulsed or continuous-wave signals, and vehicles most commonly rely on \gls{fmcw}, whose beat frequency maps directly to range. For this reason, radar waveforms favor a constant envelope, which preserves amplifier efficiency, as well as ambiguity functions shaped for fine delay-Doppler resolution~\cite{hassanien2019}. Communication signals, by contrast, carry random data with multi-domain modulation and fragmented time-frequency allocation, which in turn raises the \gls{papr}~\cite{wei2023integrated}. Nevertheless, their known pilots and decodable data still encode the delay, Doppler shift, and angle of every echo, and \gls{isac} exploits precisely this knowledge, unlike passive radars that rely on unknown illuminators~\cite{zhang2021enabling}. \Gls{ofdm} radar therefore lies at the meeting point of the two families, since it reuses IEEE~802.11, \gls{lte}, and \gls{v2x} waveforms for range-velocity estimation~\cite{kumari2017ieee,aydogan2022pilot}. Its \gls{papr} and \gls{adc} requirements, however, remain implementation challenges in vehicles~\cite{aydogan2024low}. Beyond \gls{ofdm}, delay-Doppler modulations such as \gls{otfs} and \gls{afdm} improve the robustness to high mobility, although at a higher computational cost~\cite{gaudio2020effectiveness,bemani2024integrated}.
 
\subsubsection{Sensing-centric design}
radar remains the primary function, whereas communication is embedded without altering the structure of the radar waveform, \ie its ambiguity function, constant envelope, and timing. As a consequence, the achievable rates remain modest, although the low latency, robustness, and long range of radar make such designs well suited to safety-critical and defense applications~\cite{ma2020joint}. To embed the data, a common approach multiplies the radar pulses or subpulses by \gls{psk} symbols, which keeps the constant envelope but alters the ambiguity function and may lower the detection probability~\cite{hassanien2019}, whereas index modulation, which selects codes, carrier frequencies, or antenna--waveform pairings, can leave the radar unaffected, as when the carriers and antennas of a frequency-agile radar are chosen with equiprobable codewords~\cite{hassanien2019,huang2020majorcom}. Beyond the waveform, however, the medium-access protocols and physical-layer frame structures on which communication systems rely are difficult to fit into radar signals, and the receiver processing that extracts the embedded data has received little study~\cite{zhang2021enabling}.
 
\subsubsection{Communication-centric design}
a network designed for data transmission obtains sensing from its own signals. This paradigm naturally suits vehicular networks, where the infrastructure and the vehicles already transmit wideband signals. For instance, IEEE~802.11ad preambles support automotive range and velocity estimation~\cite{kumari2017ieee}. Similarly, 5G \gls{nr} \gls{ofdm} offers a thumbtack ambiguity function and a high spectral efficiency, albeit at the cost of a high \gls{papr} and of Doppler sensitivity, whereas \gls{dft}-spread \gls{ofdm} reduces the \gls{papr}~\cite{wei2023integrated}. The sensing geometry, in turn, imposes its own hardware requirements, since monostatic operation needs full-duplex \gls{si} cancellation~\cite{barneto2019full}, while bistatic operation needs synchronization between the nodes~\cite{wu2024sensing}. Consequently, the central challenge is to extract sensing information without degrading communication, which raises open problems in waveform and resource design, interference management, and protocol integration~\cite{liu2022integrated,lu2024integrated}.
 
\subsubsection{Joint design}
both functions are treated as equally important, so that the waveform, architecture, and resource allocation are designed from the ground up. \Gls{mmwave} and sub-terahertz systems typically exemplify this paradigm, since their large bandwidths and short wavelengths support both high data rates and fine resolution. Within such systems, multibeam and adaptive beamforming serve the communication and sensing directions concurrently~\cite{zhang2018multibeam,kumari2019adaptive}, while learning-based methods further adapt the design online to the changing environment~\cite{luong2026advanced}. At the network level, distributed \gls{isac} goes one step further, as several \glspl{bs} or devices sense cooperatively through coherent processing and data fusion, thereby extending the coverage to occluded areas~\cite{gonzalez2024integrated}.

\section{A Unified MIMO-OFDM ISAC Framework for CAVs}
\label{sec:framework}
For \glspl{cav}, communication-centric \gls{mimo}-\gls{ofdm} offers the most direct path to deployment, since it reuses the 5G \gls{nr} waveform, spectrum, and infrastructure. This section therefore develops a unified framework for this approach, in which a single waveform serves both functions. Unlike designs that superpose a dedicated radar waveform on the data, the subcarriers are partitioned between a precoded communication subset and a sensing subset radiated by separate elements. The framework follows the signal from the transmitter through the joint channel to the two receivers, then extends it to vehicular scenes, and finally characterizes the resulting performance and tradeoff.

\Gls{ofdm} lends itself to sensing for three reasons~\cite{dai2025tutorial}. First, once the data symbols are removed, the delay of an echo appears as a linear phase across subcarriers and its Doppler shift as a linear phase across symbols, so that both are estimated by a two-dimensional \gls{fft}. Second, the range and velocity resolutions follow directly from the occupied bandwidth and the observation time, without any waveform parameter dedicated to sensing. Third, although random data make the ambiguity function random, its expectation is thumbtack-shaped, and \gls{ofdm} even attains the lowest expected ranging sidelobe among cyclic-prefixed waveforms under \gls{qam} and phase-shift-keying constellations~\cite{liu2025cpofdm}.

\begin{figure}[t]
\centering
\begin{subfigure}{\columnwidth}
    \centering
    \includegraphics[width=\linewidth]{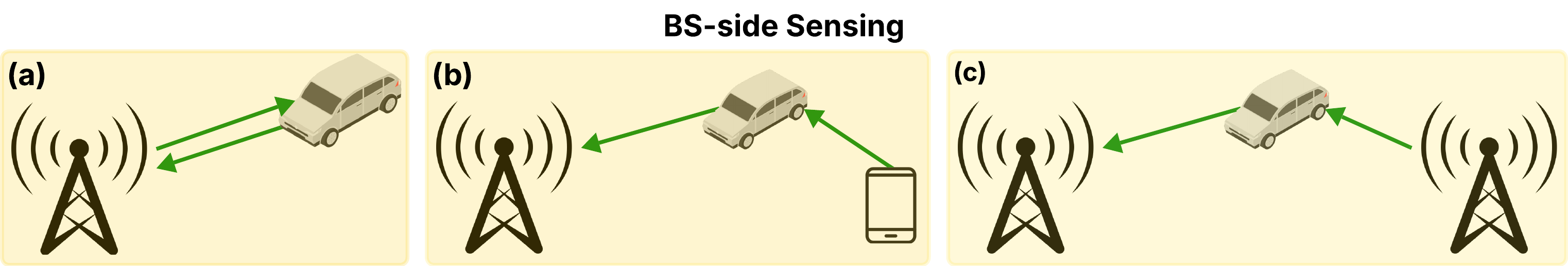}
    \caption{\Gls{bs} sensing configurations: (a)~monostatic operation at \gls{bs}, (b)~bistatic with \gls{ue} transmitting, (c)~bistatic between \glspl{bs}.}
    \label{fig:BS_side_sensing}
\end{subfigure}
\vspace{1mm}
\begin{subfigure}{\columnwidth}
    \centering
    \includegraphics[width=\linewidth]{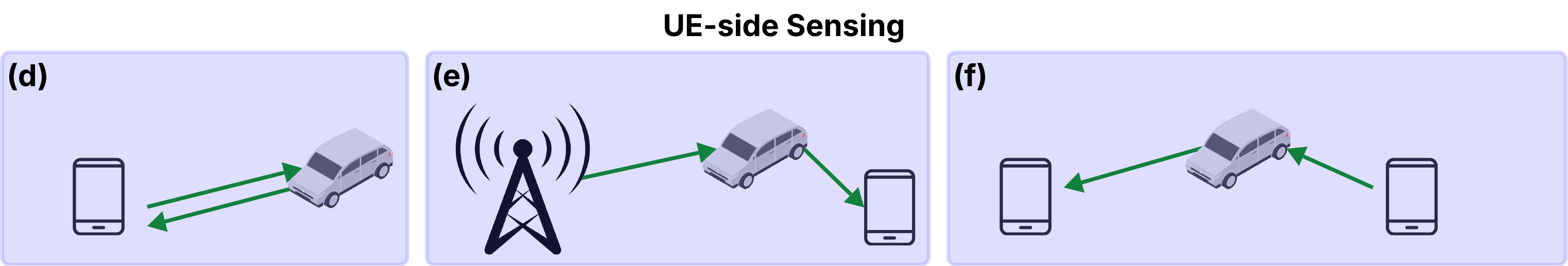}
    \caption{\Gls{ue} sensing configurations: (d)~monostatic operation at \gls{ue}, (e)~bistatic with \gls{bs} transmitting, (f)~bistatic between user devices.}
    \label{fig:UE_side_sensing}
\end{subfigure}
\vspace{1mm}
\caption{The six \gls{isac} sensing modes of \gls{3gpp} Release~19, categorized by whether the echoes are received at the \gls{bs} or at the \gls{ue}.}
\label{fig:isac_modes}
\end{figure}

Beyond the waveform, the framework covers the six sensing modes distinguished by the \gls{3gpp} Release~19 channel model~\cite{3gpp_tr38901_v19}, which \cref{fig:isac_modes} groups by the node that receives the echoes. On the \gls{bs} side, these are (a)~\gls{bs} monostatic, (b)~\gls{ue}-to-\gls{bs} bistatic, and (c)~\gls{bs}-to-\gls{bs} bistatic sensing. On the \gls{ue} side, they are (d)~\gls{ue} monostatic sensing, (e)~\gls{bs}-to-\gls{ue} bistatic sensing, in which a vehicle exploits the infrastructure transmission, and (f)~\gls{ue}-to-\gls{ue} bistatic sensing, which supports cooperative perception.

\subsection{System Architecture}
\label{subsec:signal_model}

The architecture comprises three functional entities. The \gls{isac} transmitter (\gls{isac}-TX), with $M_t$ antennas, transmits frames of \gls{ofdm} symbols carrying data and pilots, the communication receiver (Com-RX), with $M_c$ antennas, demodulates these frames, and the sensing receiver (Sen-RX), with $M_r$ antennas, processes their echoes to detect the targets and estimate their range, velocity, and angle. Since each entity is a role rather than a device, a \gls{bs} or a \gls{ue} may play one or two roles, and the topology is monostatic when the \gls{isac}-TX and the Sen-RX share a node and bistatic otherwise.

The environment contains static objects, such as buildings and parked vehicles, as well as moving objects, such as vehicles and pedestrians, among which the sensing targets form a set $\mathcal{X}$, each target $\mathsf{x} \in \mathcal{X}$ having a position $\vect{l}_{\mathsf{x}} \in \mathbb{R}^3$ and a velocity $\vect{v}_{\mathsf{x}} \in \mathbb{R}^3$. Following Release~19, every object is represented by one or several scattering points, up to five for a vehicle, each with its own \gls{rcs}~\cite{3gpp_tr38901_v19}. The moving objects that are not targets are modeled in the same way and act as interferers for sensing, while each echo corresponds to a propagation path indexed by $i$.

Although the six modes share this architecture, they differ in four properties of the sensing link, summarized in \cref{tab:mode_properties}:
\begin{itemize}
    \item \emph{Clock sharing:} in monostatic modes, a single oscillator drives transmission and reception, so the echoes carry no timing or frequency offset. In bistatic modes, by contrast, the \gls{sto} and \gls{cfo} between the nodes drift from frame to frame and must be estimated before any delay or Doppler measurement~\cite{wu2024sensing}.
    \item \emph{Dominant leakage:} in monostatic modes, full-duplex operation creates \gls{si}, which calls for analog and digital suppression on the order of 100~dB and dictates the dynamic range required before the \gls{adc}~\cite{barneto2019full}. In bistatic modes, the direct path, the earliest and strongest arrival, plays this role while also serving as the synchronization reference.
    \item \emph{Symbol availability:} to remove the transmitted symbols from the echoes, the Sen-RX must know them. A monostatic node knows the whole frame, whereas a bistatic Sen-RX obtains the symbols by decoding, through the backhaul, or only on the pilots.
    \item \emph{Node mobility:} the echoes of static objects lie at zero Doppler only when both nodes are static and synchronized, as in modes (a) and (c). Otherwise, they spread over the Doppler axis, and their suppression requires an estimate of the node motion.
\end{itemize}

\begin{table}[t]
\centering
\caption{Properties of the sensing link in the six \gls{3gpp} sensing modes. Monostatic-specific aspects appear in \textcolor{monored}{red}, bistatic-specific aspects in \textcolor{bistablue}{blue}.}
\label{tab:mode_properties}
\fontsize{6pt}{7pt}\selectfont
\setlength{\tabcolsep}{0.75pt}
\renewcommand{\arraystretch}{1.12}
\setlength{\extrarowheight}{0pt}
\begin{tabular}{@{} >{\raggedright\arraybackslash}p{2.31cm} >{\centering\arraybackslash}p{0.91cm} >{\centering\arraybackslash}p{1.33cm} >{\centering\arraybackslash}p{2.01cm} >{\centering\arraybackslash}p{2.02cm} @{}}
\toprule
\rowcolor{headerblue}
\textcolor{white}{\textbf{Mode}} & \textcolor{white}{\textbf{Shared}\newline\textbf{clock}} & \textcolor{white}{\textbf{Dominant}\newline\textbf{leakage}} & \textcolor{white}{\textbf{Symbols known}\newline\textbf{at Sen-RX}} & \textcolor{white}{\textbf{Static echoes}\newline\textbf{at zero Doppler}} \\
\midrule
\monodot(a) \gls{bs} monostatic & Yes & \mono{\gls{si}} & Whole frame & Yes \\
\rowcolor{lightgray}
\bistdot(b) \gls{ue}-to-\gls{bs} & \bist{No} & \bist{Direct path} & \bist{After decoding} & No \\
\bistdot(c) \gls{bs}-to-\gls{bs} & \bist{No} & \bist{Direct path} & \bist{Via backhaul} & Yes \\
\rowcolor{lightgray}
\monodot(d) \gls{ue} monostatic & Yes & \mono{\gls{si}} & Whole frame & No \\
\bistdot(e) \gls{bs}-to-\gls{ue} & \bist{No} & \bist{Direct path} & \bist{Pilots, own data} & No \\
\rowcolor{lightgray}
\bistdot(f) \gls{ue}-to-\gls{ue} & \bist{No} & \bist{Direct path} & \bist{After decoding} & No \\
\bottomrule
\end{tabular}
\end{table}

Because one waveform serves both functions, no power is spent on a signal without data, and neither function radiates interference into the other. The two functions compete instead for three transmit resources, namely the power shared by all \glspl{re} of a frame, the time-frequency resources, whose extent sets the sensing resolution and whose pilot and \gls{cp} share sets the communication overhead, and the spatial degrees of freedom, which are specific to \gls{mimo}-\gls{ofdm}. Indeed, with one data stream per \gls{re}, the array either precodes the stream toward the Com-RX, which yields the full array gain but no transmit aperture, or radiates it from separate elements that the Sen-RX can distinguish, which forms a virtual aperture without array gain. The \gls{isac}-TX resolves this competition with a single split parameter, introduced next.

\subsection{\gls{isac}-TX Architecture and Waveform Design}
\label{subsec:tx_waveform}

\subsubsection{Frame Structure}
The \gls{isac}-TX transmits \gls{ofdm} frames over $N$ active subcarriers, indexed by $k = 0,\dots,N-1$, with spacing $\Delta f$ and occupied bandwidth $B = N\Delta f$. A frame, which also forms the sensing \gls{cpi}, contains $P$ symbols indexed by $p = 0,\dots,P-1$. Each symbol lasts $T = 1/\Delta f$ and is preceded by a \gls{cp} of duration $T_{\rm cp}$, so that the symbol period is $T_s = T + T_{\rm cp}$. For the echoes to be free of \gls{isi} as well, the \gls{cp} must satisfy
\begin{equation}
T_{\rm cp} \geq \max\{\tau_{\rm com},\, \tau_{\rm sen}\},
\label{eq:cp_requirement}
\end{equation}
where $\tau_{\rm com}$ is the excess delay of the communication channel and $\tau_{\rm sen}$ the delay of the farthest echo to be received free of \gls{isi}. The second term arises because the Com-RX synchronizes on the first path, whereas a monostatic Sen-RX observes from the instant of transmission~\cite{dai2025tutorial}. In monostatic operation, \cref{eq:cp_requirement} therefore defines the \gls{isi}-free range
\begin{equation}
R_{\rm ISI\text{-}free} = \frac{c\,T_{\rm cp}}{2},
\label{eq:isi_free_range}
\end{equation}
where $c$ is the speed of light, whereas in bistatic operation it bounds the excess delay over the direct path, which defines an ellipsoidal region with the two nodes as foci. This range, however, is not a detection limit, since echoes from farther scatterers remain detectable but break the circular convolution and spread \gls{isi} and \gls{ici} over the delay-Doppler map, which raises its floor~\cite{bomfin2024performance}.

Within each frame, the data bits are mapped by a digital modulation of unit average power, \eg Gray-coded \gls{qam}, onto symbols that fill the resource grid $\mat{S} = [s_{k,p}] \in \mathbb{C}^{N \times P}$ together with pilots placed every $D_t$ symbols and every $D_f$ subcarriers,
\begin{equation}
s_{k,p} = \begin{cases}
s^{\rm pil}_{k,p}, & p \bmod D_t = 0 \text{ and } k \bmod D_f = 0, \\
s^{\rm dat}_{k,p}, & \text{otherwise},
\end{cases}
\label{eq:pilot_pattern}
\end{equation}
where $s^{\rm pil}_{k,p}$ and $s^{\rm dat}_{k,p}$ denote the unit-modulus pilot and the data symbols. Since the Sen-RX removes every known symbol of $\mathcal{K}_s$, pilots and data alike serve sensing~\cite{dai2025tutorial}. Each \gls{re} $(k,p)$ is then weighted by a transmit beamformer $\vect{w}_{k,p} \in \mathbb{C}^{M_t\times 1}$, which gives the frequency-domain vector $\vect{x}[k,p] = \vect{w}_{k,p}\,s_{k,p}$, and the $M_t$ antennas radiate the baseband signal~\cite{dai2025tutorial}
\begin{equation}
\begin{split}
\vect{x}(t) &= \sum_{p=0}^{P-1}\sum_{k=0}^{N-1} \vect{w}_{k,p}\, s_{k,p}\, \phi_{k,p}(t),\\
\phi_{k,p}(t) &= e^{j2\pi k\Delta f (t - pT_s - T_{\rm cp})}\,\mathrm{rect}\Bigl(\frac{t-pT_s}{T_s}\Bigr),
\end{split}
\label{eq:tx_signal}
\end{equation}
where $\mathrm{rect}(t)$ equals one for $t\in[0,1)$ and zero otherwise, so that the first $T_{\rm cp}$ of every symbol repeats its end and forms the \gls{cp}. Generated by an $N_{\rm FFT}$-point inverse \gls{fft}, with $N_{\rm FFT} \geq N$, this single signal serves both functions, and the beamformers $\vect{w}_{k,p}$ alone decide how each \gls{re} is radiated.

\subsubsection{Transmit Multiplexing and Virtual Array}
Angle estimation relies on a virtual array, which exists only if the Sen-RX can separate the signals of the transmit elements. When the same beamformer $\vect{w}_{k,p} = \vect{w}$ is used on all \glspl{re}, as for a single served user~\cite{dai2025tutorial}, the transmit array acts as a phased array, and the angular resolution is set by the $M_r$ receive antennas alone. Among the schemes that perform this separation, \gls{esi} assigns disjoint subcarrier combs to the elements~\cite{hakobyan2020ofdm}, while \gls{rdm} applies a phase ramp across subcarriers~\cite{lang2023rdm}, so that both divide the unambiguous range. \Gls{ddm}, in contrast, applies a phase ramp across symbols and divides the unambiguous velocity, but varies the effective channel of the Com-RX from symbol to symbol and thus degrades data detection~\cite{lang2024ddm}.

The framework therefore adopts \gls{esi}, which separates the elements exactly and keeps the element assigned to each sensing subcarrier fixed over the frame, so that, unlike \gls{ddm}, it adds no variation to the effective channel of the Com-RX beyond that caused by the motion of the vehicles. A subset of $M_{\rm e} \leq M_t$ antennas, the sensing elements $\mathfrak{t}_1,\dots,\mathfrak{t}_{M_{\rm e}}$, shares the sensing subcarriers, and the map
\begin{equation}
\iota(k) = \bigl((k - k_0) \bmod M_{\rm e}\bigr) + 1
\label{eq:esi_map}
\end{equation}
assigns each sensing subcarrier $k$ to element $\mathfrak{t}_{\iota(k)}$, where $k_0$ is the first sensing subcarrier. Each element thus transmits on a comb, \ie a set of subcarriers equally spaced by $\Delta f_{\rm e} = M_{\rm e}\Delta f$, which sets the monostatic unambiguous range
\begin{equation}
R_{\rm ua} = \frac{c}{2\,\Delta f_{\rm e}} = \frac{c}{2 M_{\rm e}\Delta f}.
\label{eq:unambiguous_range}
\end{equation}
The sensing subcarriers form a contiguous block rather than being interleaved over the band, which would widen the comb spacing, further reduce \cref{eq:unambiguous_range}, and raise the delay sidelobes~\cite{hakobyan2020ofdm}. In return, the sensing bandwidth, hence the range resolution, scales with the split between the two functions.

For \glspl{ula} along a common axis, let $d_r$ and $d_m$ be the positions, in half-wavelengths, of receive antenna $r \in \{1,\dots,M_r\}$ and of sensing element $\mathfrak{t}_m$, with $m \in \{1,\dots,M_{\rm e}\}$, and let $u = \sin\varphi$ be the direction cosine of a target at angle $\varphi$ from broadside. For a monostatic path, the steering entry of the pair $(r,m)$ is $e^{j\pi(d_r + d_m)u}$, so that the pair acts as a virtual element at position $d_r + d_m$. The $M_{\rm e}M_r$ pairs thus provide $M_{\rm v} \leq M_{\rm e}M_r$ distinct virtual positions. When these positions form a filled array with half-wavelength spacing, the angular resolution becomes
\begin{equation}
\Delta\varphi \approx \frac{2}{M_{\rm v}\cos\varphi}\;\text{[rad]},
\label{eq:virtual_steering}
\end{equation}
and the maximum $M_{\rm v} = M_{\rm e}M_r$ is reached with receive antennas at half-wavelength spacing and sensing elements spaced by $M_r$ half-wavelengths, which a transmit \gls{ula} with half-wavelength spacing provides only if $M_t \geq (M_{\rm e}-1)M_r + 1$. For a \gls{upa}, \cref{eq:virtual_steering} applies along each axis, with the number of virtual positions on that axis.

\subsubsection{Resource Partitioning}
The subcarriers are partitioned into two disjoint subsets, $\mathcal{K}_c$ for communication and $\mathcal{K}_s$ for sensing, which both carry data and differ only in their beamformers,
\begin{equation}
\vect{w}_{k,p} = \begin{cases}
\sqrt{\bar p}\, \vect{w}_c, & k \in \mathcal{K}_c, \\[2pt]
\sqrt{\bar p}\, \vect{e}_{\mathfrak{t}_{\iota(k)}}, & k \in \mathcal{K}_s,
\end{cases}
\label{eq:tx_config}
\end{equation}
where $\vect{w}_c \in \mathbb{C}^{M_t\times 1}$, with $\|\vect{w}_c\|_2 = 1$, is the communication precoder computed from the available \gls{csi}, \eg by \gls{svd}, $\vect{e}_{\mathfrak{t}}$ is the $\mathfrak{t}$-th column of the identity matrix $\mat{I}_{M_t}$, and $\bar p = P_{\rm TX}/N$ is the power per subcarrier for a transmit power $P_{\rm TX}$. Substituting \cref{eq:tx_config} into \cref{eq:tx_signal} splits the transmitted signal into a beamformed component and one comb per sensing element,
\begin{equation}
\vect{x}(t) = \vect{w}_c\, x_c(t) + \sum_{m=1}^{M_{\rm e}} \vect{e}_{\mathfrak{t}_m}\, x_{s,m}(t),
\label{eq:tx_decomposition}
\end{equation}
where the scalar \gls{ofdm} signals of the communication subset and of the comb $\mathcal{K}_{s,m} = \{k \in \mathcal{K}_s : \iota(k) = m\}$ of element $\mathfrak{t}_m$ are
\begin{equation}
\begin{split}
x_c(t) &= \sqrt{\bar p}\sum_{p=0}^{P-1}\sum_{k\in\mathcal{K}_c} s_{k,p}\,\phi_{k,p}(t),\\
x_{s,m}(t) &= \sqrt{\bar p}\sum_{p=0}^{P-1}\sum_{k\in\mathcal{K}_{s,m}} s_{k,p}\,\phi_{k,p}(t).
\end{split}
\label{eq:tx_components}
\end{equation}
On $\mathcal{K}_s$, the pilot pattern of \cref{eq:pilot_pattern} is applied per comb, with the comb index $\kappa = \lfloor (k-k_0)/M_{\rm e}\rfloor$ in place of $k$ and a spacing $D_f^{\rm s}$ in place of $D_f$, so that every sensing element sounds its own comb. The sensing subset is a block of consecutive subcarriers starting at $k_0$, whose size is set by a nominal split $\varpi \in [0,1]$. Since this size is rounded to the nearest subcarrier and only complete comb cycles enter the sensing processing, the block size, the number of subcarriers per comb, and the sensing bandwidth are
\begin{equation}
\begin{split}
|\mathcal{K}_s| &= \bigl\lfloor \varpi N + \tfrac12 \bigr\rfloor,
\qquad
N_{\rm c} = \bigl\lfloor |\mathcal{K}_s|/M_{\rm e} \bigr\rfloor,\\
B_{\rm s} &= N_{\rm c}\,\Delta f_{\rm e}.
\end{split}
\label{eq:realised_band}
\end{equation}
The realized fraction $\tilde\varpi = |\mathcal{K}_s|/N \approx \varpi$ is also the share of $P_{\rm TX}$ given to sensing. Moreover, since the components of \cref{eq:tx_decomposition} occupy disjoint subcarriers, which are orthogonal over the useful part of each symbol, their powers add without any cross term, and the average transmit power equals $P_{\rm TX}$. When $M_{\rm e}$ divides $|\mathcal{K}_s|$, the transmit covariance summed over the subcarriers, $\mat{R}_x = \sum_k \mathbb{E}\bigl[\vect{x}[k,p]\vect{x}^H[k,p]\bigr]$, becomes
\begin{equation}
\mat{R}_x = (1-\tilde\varpi)\,P_{\rm TX}\,\vect{w}_c\vect{w}_c^H
+ \frac{\tilde\varpi\,P_{\rm TX}}{M_{\rm e}}\,\mat{D}_{\rm e},
\label{eq:tx_covariance}
\end{equation}
where the diagonal binary matrix $\mat{D}_{\rm e}$ selects the sensing elements. At $\tilde\varpi = 0$, $\mat{R}_x$ has rank one, with all power focused on the Com-RX and no transmit aperture. As $\tilde\varpi$ grows, power moves to the $M_{\rm e}$ sensing elements, which form the virtual aperture of \cref{eq:virtual_steering}, whereas the Com-RX loses the array gain on $\mathcal{K}_s$. Since \cref{eq:tx_config} meets the power constraint by construction, $\varpi$ can also be adapted from frame to frame.

\subsection{Joint \gls{isac} Channel Model}
\label{subsec:channel_model}
 
The transmitted signal $\vect{x}(t)$ of \cref{eq:tx_signal} reaches the Com-RX and the scene through two distinct channels. Following \gls{3gpp} Release~19~\cite{3gpp_tr38901_v19}, the sensing channel $\mat{H}_{\rm ISAC}(t,\tau) \in \mathbb{C}^{M_r\times M_t}$, with $t$ the observation time and $\tau$ the delay, decomposes as $\mat{H}_{\rm ISAC} = \mat{H}_{\rm target} + \mat{H}_{\rm bg}$, where $\mat{H}_{\rm target}$ collects the paths that interact with at least one target and the background $\mat{H}_{\rm bg}$ collects all the others, \ie the clutter of~\cite{dai2025tutorial}, including the direct path in bistatic operation. For the Sen-RX, however, the relevant distinction lies along the Doppler axis, between the set $\mathcal{S}$ of paths whose phase is constant over a frame and the set $\mathcal{M}$ of the others. When both nodes are static, $\mathcal{S}$ contains the echoes of static objects and the direct path, whereas $\mathcal{M}$ contains the target paths and all paths involving a moving object. As soon as either node moves, as in modes (b), (d), (e), and (f), the static echoes also enter $\mathcal{M}$.
 
\subsubsection{Communication Channel}
The Com-RX receives $\vect{y}_c(t) = \mat{H}_c(t,\tau) * \vect{x}(t) + \vect{n}_c(t)$, where $*$ denotes the time-varying convolution $(\mat{H}_c * \vect{x})(t) = \int \mat{H}_c(t,\tau)\,\vect{x}(t-\tau)\,d\tau$, $\mat{H}_c(t,\tau) \in \mathbb{C}^{M_c\times M_t}$ is the channel impulse response, and $\vect{n}_c(t)$ is the thermal noise~\cite{dai2025tutorial}. Since the \gls{cp} covers the excess delay $\tau_{\rm com}$, \gls{cp} removal and \gls{fft} yield on each \gls{re}
\begin{equation}
\vect{y}_c[k,p] = \mat{H}_c[k,p]\,\vect{x}[k,p] + \vect{\eta}_c[k,p] + \vect{n}_c[k,p],
\label{eq:comm_channel_freq}
\end{equation}
where $\mat{H}_c[k,p]$ is the frequency response of $\mat{H}_c(t,\tau)$ on \gls{re} $(k,p)$, $\vect{n}_c \sim \mathcal{CN}(\vect{0},\sigma_n^2\mat{I}_{M_c})$, and $\vect{\eta}_c$ is the residual \gls{ici} caused by the Doppler spread within a symbol. This \gls{ici} grows with the ratio of the Doppler shift to $\Delta f$, about $2.6\%$ for a one-way link at 28~GHz, 120~km/h, and $\Delta f = 120$~kHz, and twice that for a monostatic echo. Because the same orthogonality supports both data detection and delay-Doppler estimation, the vehicular numerology is thus constrained by the highest relative velocity, and not only by the delay spread~\cite{keskin2021ici}.
 
\subsubsection{Sensing Paths}
Following~\cite{dai2025tutorial}, the frequency response of $\mat{H}_{\rm ISAC}(t,\tau)$ on \gls{re} $(k,p)$ is a sum of propagation paths,
\begin{equation}
\begin{split}
\mat{H}_{\rm ISAC}[k,p] &= \sum_{i\in\mathcal{S}} \mat{A}_i[k] + \sum_{i\in\mathcal{M}} \mat{A}_i[k]\, e^{j\psi_i(p)},\\
\mat{A}_i[k] &= \gamma_i\, \vect{a}_R(\vect{q}^{\rm r}_i)\, \vect{a}_T^{\mathrm T}(\vect{q}^{\rm t}_i)\, e^{-j2\pi k\Delta f\,\tau_i},\\
\psi_i(p) &= 2\pi\bigl(\upsilon_i\, pT_s + \tfrac12\,\dot\upsilon_i\,(pT_s)^2\bigr),
\end{split}
\label{eq:channel_paths}
\end{equation}
where $\gamma_i$ and $\tau_i$ are the complex gain and the delay of path $i$, both constant over a frame, $\vect{q}^{\rm t}_i$ and $\vect{q}^{\rm r}_i$ are its departure and arrival directions, and $\psi_i(p)$ is the slow-time phase of a moving path with Doppler shift $\upsilon_i$ and Doppler rate $\dot\upsilon_i$. The array manifolds $\vect{a}_T \in \mathbb{C}^{M_t\times 1}$ and $\vect{a}_R \in \mathbb{C}^{M_r\times 1}$ have entries $e^{j\pi d u}$ for an element at position $d$, in half-wavelengths, where $u$ is the direction cosine of the path seen from the array. Each path thus imposes nearly linear phases across subcarriers, symbols, and antennas, a separable structure that the Sen-RX exploits.
 
\subsubsection{Path Delay and Doppler}
With $R_{{\rm TX},i}$ and $R_{{\rm RX},i}$ the distances from the \gls{isac}-TX to the scatterer and from the scatterer to the Sen-RX, the Sen-RX measures the total path length $c\tau_i = R_{{\rm TX},i} + R_{{\rm RX},i}$, which places the scatterer on an ellipsoid with the two nodes as foci. For static nodes and a scatterer with velocity $\vect{v}_i$, the delay resolution $\Delta\tau = 1/B_{\rm s}$ and the Doppler shift then become
\begin{align}
\Delta r_i &= \frac{c\,\Delta\tau}{2\cos(\beta^{\rm b}_i/2)},\label{eq:bistatic_range_res}\\
\upsilon_i &= \frac{f_c}{c}\,\vect{v}_i^{\mathrm T}\bigl(\hat{\vect{u}}_{{\rm TX},i} + \hat{\vect{u}}_{{\rm RX},i}\bigr)\nonumber\\
&= \frac{2 f_c}{c}\cos\bigl(\beta^{\rm b}_i/2\bigr)\, v^{\parallel}_i,\label{eq:doppler_kappa}
\end{align}
where $\Delta r_i$ is the spatial resolution along the bisector, $\beta^{\rm b}_i$ the bistatic angle at the scatterer, $f_c$ the carrier frequency, $\hat{\vect{u}}_{{\rm TX},i}$ and $\hat{\vect{u}}_{{\rm RX},i}$ the unit vectors from the scatterer toward the two nodes, and $v^{\parallel}_i$ the component of $\vect{v}_i$ along the bisector. Both quantities thus depend on the geometry through the factor $2\cos(\beta^{\rm b}_i/2)$, which equals $2$ in monostatic operation, where $\Delta r_i = c\Delta\tau/2$, and lies in $[0,2]$ in bistatic operation, where the resolution degrades toward the baseline and only one velocity component is measured. The value $1$, often assigned to bistatic sensing in general, holds only at $\beta^{\rm b}_i = 120^\circ$, so that bistatic resolutions are meaningful only for a stated geometry.
 
\subsubsection{Path Gain and Visibility}
Release~19 builds each target path as the concatenation of the \gls{isac}-TX-to-target and target-to-Sen-RX links~\cite{3gpp_tr38901_v19}, so that its power $|\gamma_i|^2$ follows the bistatic radar equation, with the path loss
\begin{equation}
{\rm PL}_{{\rm dB},i} = {\rm PL}_{\rm dB}(R_{{\rm TX},i}) + {\rm PL}_{\rm dB}(R_{{\rm RX},i}) + 10\log_{10}\frac{\lambda^2}{4\pi\sigma_{{\rm RCS},i}},
\label{eq:target_pathloss}
\end{equation}
where ${\rm PL}_{\rm dB}(\cdot)$ is the one-way path loss, $\lambda = c/f_c$ the wavelength, and $\sigma_{{\rm RCS},i} = \sigma_{\rm M}\,\sigma_{\rm D}(\vect{q}^{\rm t}_i,\vect{q}^{\rm r}_i)\,\sigma_{\rm S}$ the \gls{rcs} of the scattering point, with a deterministic mean $\sigma_{\rm M}$, a directional term $\sigma_{\rm D}$, and a log-normal fluctuation $\sigma_{\rm S}$. In bistatic operation, $\sigma_{\rm D}$ is evaluated along the bisector and decreases as $\beta^{\rm b}_i$ grows, so reusing the monostatic \gls{rcs} overestimates the echo power. Moreover, the \gls{los} condition is drawn for each link separately, so the probability that both links are in \gls{los} falls quickly as the nodes move apart.
 
\subsubsection{Sensing Observation}
Similarly to the Com-RX, and with the \gls{sto} $\tau_\Delta$ and \gls{cfo} $f_\Delta$ between the two nodes~\cite{dai2025tutorial}, the Sen-RX observes on each \gls{re}
\begin{equation}
\begin{split}
\vect{y}_s[k,p] ={}& e^{j2\pi(f_\Delta pT_s - k\Delta f\,\tau_\Delta)}\,\mat{H}_{\rm ISAC}[k,p]\,\vect{x}[k,p]\\
&+ \mat{L}[k]\,\vect{x}[k,p] + \vect{\eta}_s[k,p] + \vect{n}_s[k,p],
\end{split}
\label{eq:sensing_channel_freq}
\end{equation}
where $\mat{L}[k] \in \mathbb{C}^{M_r\times M_t}$ is the frequency response of the \gls{si} channel, $\vect{\eta}_s$ is the residual \gls{ici}, and $\vect{n}_s \sim \mathcal{CN}(\vect{0},\sigma_n^2\mat{I}_{M_r})$. In monostatic operation, $\tau_\Delta = f_\Delta = 0$ and $\mat{L}[k] \neq \mat{0}$, whereas in bistatic operation $\mat{L}[k] = \mat{0}$ and the offsets drift from frame to frame, so any bistatic result obtained without their estimation describes an ideally synchronized link~\cite{wu2024sensing}.
 
Besides the target echoes, three components of \cref{eq:sensing_channel_freq} limit sensing. The strong echoes of buildings, road infrastructure, and parked vehicles are harmless when they belong to $\mathcal{S}$, since their constant phase lets the Sen-RX remove them along the Doppler axis whatever their power. The echoes of moving non-target objects, in contrast, have their own delays and Doppler shifts and cause most false detections. Finally, the dominant leakage and the echoes beyond the \gls{isi}-free range of \cref{eq:isi_free_range} depend on the topology, so a comparison between topologies that omits the \gls{si} of monostatic operation or the offsets of bistatic operation does not compare equivalent systems.

\subsection{Com-RX Architecture}
\label{subsec:comm_rx}

Since a single waveform is radiated, the Com-RX is a standard \gls{ofdm} receiver with one sampling rate and one resource grid. Because the two subsets of \cref{eq:tx_config} present different effective channels, it must nevertheless know the partition, which is signaled as part of the frame configuration.

\subsubsection{Demodulation}
After down-conversion, sampling, \gls{cp} removal, and an $N_{\rm FFT}$-point \gls{fft} at each of its $M_c$ antennas, the Com-RX obtains $\vect{y}_c[k,p]$ of \cref{eq:comm_channel_freq}. Substituting \cref{eq:tx_config}, each \gls{re} then carries a single stream,
\begin{equation}
\begin{split}
&\vect{y}_c[k,p] = \sqrt{\bar p}\,\vect{h}[k,p]\,s_{k,p} + \vect{\eta}_c[k,p] + \vect{n}_c[k,p],\\
&\vect{h}[k,p] = \begin{cases}
\mat{H}_c[k,p]\,\vect{w}_c, & k\in\mathcal{K}_c, \\[2pt]
\bigl[\mat{H}_c[k,p]\bigr]_{:,\,\mathfrak{t}_{\iota(k)}}, & k\in\mathcal{K}_s,
\end{cases}
\end{split}
\label{eq:effective_channel}
\end{equation}
where $\vect{h}[k,p] \in \mathbb{C}^{M_c\times 1}$ is the effective channel and $[\cdot]_{:,\mathfrak{t}}$ denotes the $\mathfrak{t}$-th column. On $\mathcal{K}_c$, the $M_t$ elements combine coherently, so that $\vect{h}$ carries the transmit array gain, whereas on $\mathcal{K}_s$ a single element radiates and $\vect{h}$ reduces to one column of $\mat{H}_c$, without transmit array gain. In both cases, the receive array provides $M_c$-fold combining.

\subsubsection{Channel Estimation}
Since each \gls{re} carries a single stream, the \gls{ls} estimate at a pilot position $(k,p)$ of \cref{eq:pilot_pattern} requires neither matrix inversion nor orthogonal pilot sequences across the transmit antennas,
\begin{equation}
\hat{\vect{h}}_{\rm LS}[k,p] = \frac{\vect{y}_c[k,p]\,\bigl(s^{\rm pil}_{k,p}\bigr)^*}{\sqrt{\bar p}\,\bigl|s^{\rm pil}_{k,p}\bigr|^2}.
\label{eq:rx_channel_est}
\end{equation}
These estimates are then interpolated over the grid, which is valid if the pilot spacings sample the delay-Doppler spread of the effective channel,
\begin{equation}
D_f \leq \frac{1}{\tau_{\rm com}\,\Delta f},
\qquad
D_t \leq \frac{1}{2\,\upsilon_{\max}\,T_s},
\label{eq:pilot_spacing}
\end{equation}
where $\upsilon_{\max}$ is the largest Doppler shift of the communication link. The time condition tightens with speed and thus binds in high-mobility deployments, since its violation aliases the channel variation into the estimate.

The two subsets, however, require different pilot layouts. On $\mathcal{K}_c$, the effective channel $\mat{H}_c\vect{w}_c$ varies smoothly across subcarriers, so that \cref{eq:pilot_spacing} applies as stated. On $\mathcal{K}_s$, in contrast, consecutive subcarriers belong to different sensing elements, so the effective channel switches columns from one subcarrier to the next and must be interpolated along each comb, with its own pilots and with $D_f^{\rm s}$ and $\Delta f_{\rm e}$ in place of $D_f$ and $\Delta f$ in \cref{eq:pilot_spacing}. This denser pattern is nevertheless rewarded, since the pilots of $\mathcal{K}_s$ sound the $M_{\rm e}$ columns of $\mat{H}_c$ that belong to the sensing elements, whereas those of $\mathcal{K}_c$ only observe $\mat{H}_c\vect{w}_c$. When $M_{\rm e} = M_t$, the sensing subset thus provides the full-matrix \gls{csi} required to design $\vect{w}_c$, without dedicated reference signals.

\subsubsection{Equalization and Symbol Recovery}
The data \glspl{re} are then equalized by a single-stream \gls{mmse} combiner. With $\hat{\vect{h}} = \hat{\vect{h}}[k,p]$, the combiner, the symbol estimate, and the post-combining \gls{sinr} read
\begin{equation}
\begin{split}
\vect{g}[k,p] &= \frac{\sqrt{\bar p}\;\hat{\vect{h}}}{\bar p\,\|\hat{\vect{h}}\|_2^2 + \sigma_{\rm c}^2},
\quad
\hat{s}_{k,p} = \vect{g}^H[k,p]\,\vect{y}_c[k,p],\\
\zeta[k,p] &= \frac{\bar p\,\|\vect{h}[k,p]\|_2^2}{\sigma_{\rm c}^2},
\end{split}
\label{eq:rx_mmse}
\end{equation}
where $\sigma_{\rm c}^2 = \sigma_\eta^2 + \sigma_n^2$ is the per-antenna power of the \gls{ici} $\vect{\eta}_c$ plus noise. Since the combiner already compensates for $\bar p$, no separate power recovery is needed, although amplitude-bearing constellations require the slicer to account for the \gls{mmse} scaling $\zeta/(1+\zeta)$, and the combiner reduces to maximum ratio combining at high \gls{snr} and to a one-tap equalizer when $M_c = 1$. Treating the \gls{ici} as white noise remains accurate while $\upsilon_{\max} \ll \Delta f$, whereas higher Doppler spreads call for \gls{ici}-aware equalization. A hard decision on the constellation, \eg Gray-labeled \gls{qam}, finally recovers the bits. Unlike in superposed architectures, $\sigma_{\rm c}^2$ thus depends on the velocity but not on the split $\varpi$, which affects communication only through the array gain lost on $\mathcal{K}_s$ in \cref{eq:effective_channel} and the denser pilots of $\mathcal{K}_s$.

\subsection{Sen-RX Architecture}
\label{subsec:sen_rx}

The Sen-RX extracts the delay, Doppler shift, and angle of the moving scatterers from the echoes of the waveform that also carries the data. It processes the observation of \cref{eq:sensing_channel_freq} on $\mathcal{K}_s$, where the comb of element $\mathfrak{t}_m$ contains the subcarriers $k_{m,\kappa} = k_0 + m - 1 + M_{\rm e}\kappa$, with $\kappa = 0,\dots,N_{\rm c}-1$. Since each of them is radiated by a single element, the observation at receive antenna $r$ is a scalar, which follows from \cref{eq:tx_config,eq:channel_paths} as~\cite{dai2025tutorial}
\begin{equation}
\begin{split}
y_{s,r}[k_{m,\kappa},p] ={}& \sqrt{\bar p}\,s_{k_{m,\kappa},p}\sum_{i}\gamma_i\,\bigl[\vect{a}_R(\vect{q}^{\rm r}_i)\bigr]_r\bigl[\vect{a}_T(\vect{q}^{\rm t}_i)\bigr]_{\mathfrak{t}_m}\\
&\times e^{-j2\pi k_{m,\kappa}\Delta f\,\tau_i}\,e^{j\psi_i(p)} + \epsilon_r[k_{m,\kappa},p],
\end{split}
\label{eq:sen_scalar_obs}
\end{equation}
where $\psi_i(p) = 0$ for $i \in \mathcal{S}$, and $\epsilon_r$ collects the residual leakage, the \gls{ici}, and the noise, of per-antenna power $\sigma^2$ once the offsets and the \gls{si} have been handled as described next. The pairs $q = (r,m)$ thus form $Q = M_rM_{\rm e}$ separate channels.

\subsubsection{Leakage Cancellation and Synchronization}
In monostatic operation, the \gls{si} is cancelled first in the analog domain and then in the digital domain, where its response is fitted on a basis of short delays and subtracted after multiplication by the known symbols~\cite{barneto2019full}. In bistatic operation, the \gls{sto} and \gls{cfo} are instead estimated, typically on the direct path, and compensated~\cite{wu2024sensing}.

\subsubsection{Symbol Removal}
Since the data symbols multiply every echo in \cref{eq:sen_scalar_obs} without carrying information on the scene, they are removed by a per-\gls{re} filter~\cite{dai2025tutorial},
\begin{equation}
\begin{split}
z_r[k,p] &= \chi_{k,p}\, y_{s,r}[k,p],\\
\chi_{k,p} &= \begin{cases}
\bigl(\sqrt{\bar p}\,s_{k,p}\bigr)^{-1}, & \text{reciprocal}, \\[2pt]
s^*_{k,p}\big/\sqrt{\bar p}, & \text{matched},
\end{cases}
\end{split}
\label{eq:symbol_removal}
\end{equation}
where $y_{s,r}[k,p]$ is entry $r$ of $\vect{y}_s[k,p]$. For constant-modulus symbols, both filters coincide and remove the symbols exactly, leaving white noise of variance $\sigma^2/\bar p$. For higher-order \gls{qam}, in contrast, the reciprocal filter amplifies the noise by $\mathbb{E}[|s_{k,p}|^{-2}]$, whereas the matched filter leaves a data-dependent modulation that raises the delay sidelobes~\cite{liu2025cpofdm}. Unlike a monostatic node, a bistatic Sen-RX may know only part of the symbols.

\subsubsection{Static-Echo Suppression}
The slow-time mean of each sequence $z_r[k,\cdot] \in \mathbb{C}^{1\times P}$ is then removed by the orthogonal projector
\begin{equation}
\tilde z_r[k,\cdot] = z_r[k,\cdot]\,\mat{\Pi},
\qquad
\mat{\Pi} = \mat{I}_P - \tfrac{1}{P}\,\vect{1}_P\vect{1}_P^{\mathrm T},
\label{eq:zero_doppler}
\end{equation}
where $\vect{1}_P$ is the all-ones vector. When both nodes are static and synchronized, the paths of $\mathcal{S}$ and the residual \gls{si} are constant over the frame after symbol removal, so that $\mat{\Pi}$ removes them exactly, whatever their power, and the digital \gls{si} canceller, whose subtracted response is also constant, has no further effect. A moving echo, in contrast, loses less than $0.21$~dB of energy when its Doppler shift lies at least one Doppler bin away from zero, so the projection is nearly free for the targets. Exact removal fails, however, when phase noise and amplifier nonlinearity make the \gls{si} vary within the frame and spread its residual over the Doppler axis~\cite{barneto2019full}, and when a node moves, since the static echoes then acquire direction-dependent Doppler shifts. Their suppression thus requires the node velocity, estimated by fitting the Doppler shifts of the strongest echoes against their directions, so that any estimation error biases the velocity of every detection.

\subsubsection{Delay-Doppler Map}
For each channel $q = (r,m)$, the sequence is weighted by a range taper $w^{\rm r}_\kappa$ and a Doppler taper $w^{\rm d}_p$, and a two-dimensional \gls{fft}, zero-padded to $K_{\rm r}\times K_{\rm d}$ points, evaluates the delay-Doppler map~\cite{dai2025tutorial}
\begin{equation}
\begin{split}
Z_q(\tau,\upsilon) = \sum_{\kappa=0}^{N_{\rm c}-1}\sum_{p=0}^{P-1} &w^{\rm r}_\kappa\, w^{\rm d}_p\, \tilde z_r[k_{m,\kappa},p]\\
&\times e^{j2\pi\kappa\Delta f_{\rm e}\tau}\, e^{-j2\pi pT_s\upsilon}
\end{split}
\label{eq:sen_periodogram}
\end{equation}
on the grid $\tau_n = n/(K_{\rm r}\Delta f_{\rm e})$ and $\upsilon_\ell = \ell/(K_{\rm d}T_s)$ of range bins $n$ and Doppler bins $\ell$. Since the map is matched to linear phases, the Doppler rate of \cref{eq:channel_paths} is negligible when $|\dot\upsilon_i|(PT_s)^2 \ll 1$ and otherwise smears the Doppler peak, which bounds the frame length. Its resolutions and unambiguous intervals then follow as
\begin{equation}
\Delta\tau = \frac{1}{B_{\rm s}},
\quad
\tau_{\rm ua} = \frac{1}{\Delta f_{\rm e}},
\quad
\Delta\upsilon = \frac{1}{PT_s},
\quad
\upsilon_{\rm ua} = \pm\frac{1}{2T_s}.
\label{eq:sen_resolution}
\end{equation}

\subsubsection{Detection}
The maps of the $Q$ channels are then integrated non-coherently into $\Lambda(\tau,\upsilon) = \sum_{q=1}^{Q}|Z_q(\tau,\upsilon)|^2$, which a two-dimensional \gls{os}-\gls{cfar} detector tests cell by cell. The $N_{\rm ref}$ training cells of the reference window, \ie a rectangle centered on the cell under test minus a guard block, are sorted, and a detection is declared when
\begin{equation}
\Lambda(\tau_n,\upsilon_\ell) > 10^{\alpha/10}\,\vartheta_{\rm os}\, \Lambda_{(k_{\rm os})},
\label{eq:oscfar}
\end{equation}
where $\Lambda_{(k_{\rm os})}$ is the $k_{\rm os}$-th smallest training value, $\vartheta_{\rm os}$ the scaling factor that sets the design false-alarm probability on single-look exponential cells, and $\alpha \geq 0$ a threshold offset in dB~\cite{richards_fundamentals_2014}. Since ordering makes the threshold robust to up to $N_{\rm ref} - k_{\rm os}$ strong cells in the window, the \gls{os} variant suits dense traffic. With constant-modulus symbols and static, synchronized nodes, a cell without moving echo moreover contains only \gls{ici} and noise, so that its value follows a Gamma law of shape $Q$. The single-look design is therefore conservative on the integrated map, and the remaining false detections stem from moving objects rather than from noise or static clutter.

\subsubsection{Clustering and Estimation}
Since a moving object usually triggers several cells, the detections are visited in decreasing order of $\Lambda$, those close to a stronger retained one are discarded, and the others are grouped by range, velocity, and angle tests into clusters that each report one estimate. Within the leader cell, the delay and the Doppler shift are refined to $\hat\tau$ and $\hat\upsilon$ by three-point parabolic interpolation of $\Lambda$ along each axis, whereas the angle is obtained from the complex outputs, compensated for the frequency offset of each comb,
\begin{equation}
\check z_{r,m} = Z_{(r,m)}(\hat\tau,\hat\upsilon)\, e^{j2\pi(m-1)\Delta f\,\hat\tau},
\label{eq:virtual_snapshot}
\end{equation}
and averaged over the pairs that share a virtual position. Without this compensation, the comb offset would leave a phase ramp across the sensing elements, which the virtual array maps onto a range-dependent angle bias. Since a single snapshot does not provide a full-rank covariance estimate, the resulting snapshot over the $M_{\rm v}$ virtual positions is spatially smoothed and forward-backward averaged before \gls{music} is applied~\cite{schmidt1986music}. This one-dimensional search assumes that the departure and arrival directions coincide, as in monostatic operation, whereas bistatic operation calls for a joint estimation of both directions over the $(r,m)$ grid.

Each detection is thus reported with a path length, a velocity component, and an angle. The path length $c\hat\tau$ places the scatterer on an ellipsoid with the resolution of \cref{eq:bistatic_range_res}, and reduces to the range $c\hat\tau/2$ in monostatic operation, while, by \cref{eq:doppler_kappa}, the Doppler shift gives the velocity component along the bisector,
\begin{equation}
\hat v^{\parallel} = \frac{c\,\hat\upsilon}{2 f_c\cos(\beta^{\rm b}/2)},
\label{eq:sen_velocity_est}
\end{equation}
where $\beta^{\rm b}$ is the bistatic angle of the detection, so that $\hat v^{\parallel}$ is the radial velocity in monostatic operation. The full velocity vector, in contrast, requires the heading of the target, a second bistatic pair, or a tracker over successive frames. Finally, since the Sen-RX processes only $\mathcal{K}_s$, its performance depends on the split through $N_{\rm c}$ but not on $\vect{w}_c$. Processing $\mathcal{K}_c$ as well would trade the virtual aperture for the beam gain toward the Com-RX and tie sensing to the communication beam. The chain also treats each cluster as a point scatterer, although a vehicle returns several coherent echoes, a mismatch that shapes the sensing-communication trade-off.

\subsection{\gls{cav}-Specific Extensions and Challenges}
\label{subsec:cav_extensions}

The model above assumes a channel that is static over a symbol, unobstructed links, point targets, and far-field propagation, assumptions that vehicular deployments challenge to different degrees.

\subsubsection{High Mobility and Numerology}
Mobility affects the waveform on two time scales. Within a symbol, the Doppler shift creates the residual \gls{ici} $\vect{\eta}_c$ and $\vect{\eta}_s$, whose power grows with $(\upsilon_{\max}/\Delta f)^2$, where $\upsilon_{\max}$ now denotes the largest Doppler shift in the scene, echoes included. Because the \gls{ici} thus calls for a large $\Delta f$, whereas the unambiguous range of \cref{eq:unambiguous_range} calls for a small one, a maximum sensing range $R_{\max}$ requires
\begin{equation}
\upsilon_{\max} \ll \Delta f \leq \frac{c}{2M_{\rm e}R_{\max}},
\label{eq:numerology_conflict}
\end{equation}
an interval that closes as the speed or the range requirement grows. If echoes up to $R_{\max}$ must also be free of \gls{isi}, \cref{eq:cp_requirement} moreover imposes $\Delta f \leq \alpha_{\rm cp}c/(2R_{\max})$, with $\alpha_{\rm cp} = T_{\rm cp}/T$, which is the tighter bound whenever $\alpha_{\rm cp} < 1/M_{\rm e}$. Once the interval closes, \gls{ici}-aware processing must replace the orthogonality assumption, in which case the \gls{ici} even carries velocity information that extends the unambiguous velocity beyond \cref{eq:sen_resolution}~\cite{keskin2021ici}.

Across the frame, in turn, the duration $PT_s$ faces a similar conflict. On the one hand, it sets the velocity resolution $c/\bigl(2f_c\cos(\beta^{\rm b}/2)\,PT_s\bigr)$, by \cref{eq:doppler_kappa,eq:sen_resolution}, and should therefore be long. On the other hand, it sets the update latency of safety functions, which must remain within a few tens of milliseconds, while the Doppler rate must satisfy $|\dot\upsilon_i|(PT_s)^2 \ll 1$ and the echo must stay within one delay cell, which requires
\begin{equation}
PT_s \leq \frac{c}{2\cos(\beta^{\rm b}/2)\,|v^{\parallel}|\,B_{\rm s}}.
\label{eq:cpi_migration}
\end{equation}
For the \gls{nr} numerology, however, both conditions remain loose. With $\Delta f = 120$~kHz and $P = 256$, for instance, a vehicle at a relative speed of $240$~km/h moves by only $0.15$~m during the $2.3$~ms frame, against a $1.6$~m range cell for a $95$~MHz sensing block, and an acceleration of $10$~m/s$^2$ at 28~GHz yields $|\dot\upsilon_i|(PT_s)^2 \approx 0.01$. Both constraints thus become binding only when several frames are integrated coherently.

\subsubsection{Dynamic Blockage}
The \gls{los} state of each link evolves as the vehicles move and is commonly modeled as a two-state Markov chain, in which a link in \gls{los} becomes obstructed during a frame with probability $1-\exp(-\varrho_{\rm b}\,v_{\rm rel}\,PT_s)$, where $v_{\rm rel}$ is the relative speed between the link and the blockers and $\varrho_{\rm b}$ an environment-dependent blockage rate per unit distance. Whereas communication needs a single link, a bistatic target path needs both of its links, which different objects obstruct independently, so that its availability is close to the product of the two link availabilities. In monostatic operation, by contrast, the two legs follow the same line of sight and are blocked together. Beyond the loss of \gls{los}, the remaining \gls{nlos} paths also degrade the estimates, since specular reflections create ghost targets at mirrored positions and bias the angles toward the reflecting surfaces, while diffuse components raise the floor of the delay-Doppler map.

\subsubsection{Extended Targets}
Since a vehicle is several meters long, it spans several range cells once the sensing block is wide, and its scattering points return distinct, mutually coherent echoes~\cite{du2023integrated}. A receiver that treats each cluster as a point scatterer therefore reports a coherent combination of these echoes, which can lie far from the vehicle centroid and even outside the vehicle, an effect known as glint that affects range as well as angle, while a single vehicle can also split into several clusters. Because both effects depend on the resolution, and hence on the split $\varpi$, target extension directly enters the sensing-communication trade-off. Moreover, estimating the full target response $\mat{H}_{\rm target}$ would require the transmit signal to excite all $M_t$ transmit dimensions, whereas the sensing subcarriers sound only the $M_{\rm e}$ columns that belong to the sensing elements, so that the full response is observable only when $M_{\rm e} = M_t$.

\subsubsection{Cooperative Sensing}
Each \gls{isac}-TX/Sen-RX pair observes a vehicle on its own ellipsoid, through the path length $c\tau_i$, and along its own bisector, through the velocity component $v^{\parallel}_i$ of \cref{eq:doppler_kappa}. A single pair thus measures only one velocity component and localizes the vehicle through its angle estimate, which is far coarser than its delay estimate at vehicular ranges. Fusing several pairs removes both limitations, since intersecting their ellipsoids yields a position with the accuracy of the delay, the angles resolving the residual ambiguity, while combining the projections of \cref{eq:sen_velocity_est} along non-parallel bisectors recovers the velocity vector, two pairs sufficing in the road plane. Cooperative sensing therefore completes the estimated quantities and provides diversity against blockage, at the price of the synchronization and symbol exchange of \cref{tab:mode_properties} and of the association of detections across pairs.

\subsubsection{Near-Field Propagation}
The planar-wavefront manifolds of \cref{eq:channel_paths} hold only beyond the Rayleigh distance $2D^2/\lambda$, where $D$ is the array aperture. Within this distance, the wavefront curvature couples range and angle, and the Fresnel approximation gives, for an element at position $d$ in half-wavelengths and a scatterer at range $r$ and angle $\varphi$,
\begin{equation}
\bigl[\vect{a}(r,\varphi)\bigr]_d \approx \exp\Bigl(j\pi d\sin\varphi - j\,\frac{\pi\lambda d^2\cos^2\varphi}{4r}\Bigr),
\label{eq:near_field_steering}
\end{equation}
whose quadratic term enables joint range-angle estimation from a single snapshot~\cite{dai2025tutorial}. This regime, however, must be verified rather than assumed, since at 28~GHz a Rayleigh distance of $50$~m already requires an aperture of about $0.5$~m, \ie nearly one hundred half-wavelength elements per axis. The compact arrays of vehicles and street-level infrastructure therefore remain in the far field at all relevant ranges, and the near field matters mainly for large \gls{bs} panels and for the sparse transmit arrays that build the virtual array. In monostatic operation, indeed, each leg of the path adds its own curvature term, so that the near-field boundary is set by the larger physical aperture rather than by the virtual one. Since sensing elements spaced by $M_r$ half-wavelengths span nearly the whole virtual aperture, their Rayleigh distance is about $M_{\rm e}^2$ times that of the receive array, and within it the virtual-element model of \cref{eq:virtual_steering} no longer holds.

\begin{table*}[t]
\centering
\caption{Communication performance metrics, their realization in the proposed model, and \gls{cav} requirements. Evidence class: \EvN~normative specification, \EvT~target value stated as non-binding.}
\label{tab:comm_metrics}
\fontsize{6pt}{7pt}\selectfont
\setlength{\tabcolsep}{1.6pt}
\renewcommand{\arraystretch}{1.12}
\setlength{\extrarowheight}{0pt}
\begin{tabular}{@{} >{\raggedright\arraybackslash}p{1.6cm} >{\raggedright\arraybackslash}p{4.4cm} >{\raggedright\arraybackslash}p{3.6cm} p{8.1cm} @{}}
\toprule
\rowcolor{headerblue}
\textcolor{white}{\textbf{Metric}} & \textcolor{white}{\textbf{General definition}} & \textcolor{white}{\textbf{In this model}} & \textcolor{white}{\textbf{Physical meaning and \gls{cav} requirements}} \\
\midrule
\textbf{\gls{sinr}} &
$\mathrm{SINR}_j = \dfrac{|\vect{h}_j^H \vect{w}_j|^2 p_j}{\sum_{j' \neq j} |\vect{h}_j^H \vect{w}_{j'}|^2 p_{j'} + \sigma_n^2}$ &
$\zeta[k,p]$ of \cref{eq:rx_mmse}, with \gls{ici} as the only interference &
Signal quality at the detector input, which sets both the rate and the reliability. No \gls{v2x} specification prescribes an \gls{sinr} value, since the required level depends on the modulation and coding scheme. \\
\rowcolor{lightgray}
\textbf{Data rate} &
$R = \Delta f\sum_k \log_2(1+\mathrm{SINR}_k)$ &
\cref{eq:rate_se}, over the data \glspl{re} &
Throughput that the link sustains reliably. Cooperative collision avoidance $10$~Mbps, information sharing for higher automation $50$--$53$~Mbps, platooning $65$~Mbps, sensor sharing $10$--$1000$~Mbps, video sharing up to $700$~Mbps, and remote driving $25$~Mbps uplink~(\EvN)~\cite{3gpp_ts22186_2026}, with $50$/$25$~Mbps downlink/uplink for users in vehicles up to $250$~km/h~(\EvT)~\cite{3gpp_ts22261_2026}. \\
\textbf{Spectral efficiency} &
$\mathrm{SE} = R/B_{\rm ch}$ &
\cref{eq:rate_se}, with the data fractions of \cref{eq:overhead} &
Rate normalized by the channel bandwidth, for which no \gls{v2x} specification sets a value. The link efficiency per \gls{re} is capped at $5.55$~bit/s/Hz with 64-\gls{qam} and $7.41$~bit/s/Hz with 256-\gls{qam} by the \gls{lte} channel-quality tables~(\EvN)~\cite{3gpp_ts36213_2026}. \\
\rowcolor{lightgray}
\textbf{Outage and reliability} &
$P_{\mathrm{out}} = \Pr\{\mathrm{SINR} < \zeta_{\mathrm{th}}\}$,\ \
$C_{\varepsilon} = \sup\{R : \Pr\{C<R\}\leq\varepsilon\}$ &
Evaluated on $\zeta[k,p]$ against the decoding threshold $\zeta_{\rm th}$ &
Probability of missing the decoding threshold, and largest rate guaranteed with probability $1-\varepsilon$. Packet reliability within a latency bound: $99.999\%$ within $3$~ms for sensor sharing and emergency trajectory alignment and within $5$~ms for remote driving, $99.99\%$ within $10$~ms for cooperative collision avoidance and platooning, and $99\%$ within $100$~ms for sensor sharing at lower automation~(\EvN)~\cite{3gpp_ts22186_2026}. \\
\textbf{Coverage probability} &
$P_{\mathrm{cov}} = \Pr\{\max_b \mathrm{SINR}_b \geq \zeta_{\mathrm{th}}\}$ &
Spatial average of $\Pr\{\zeta \geq \zeta_{\rm th}\}$ over Com-RX positions &
Fraction of locations that reach $\zeta_{\rm th}$ on the best serving \gls{bs} $b$~\cite{andrews_tractable_2011}, a deployment target rather than a link requirement, with service required along roads for speeds up to $250$~km/h~(\EvT)~\cite{3gpp_ts22261_2026}. \\
\rowcolor{lightgray}
\textbf{Energy efficiency} &
$\mathrm{EE} = R/P_{\mathrm{total}}$ &
$P_{\mathrm{total}} = P_{\rm TX}/\eta_{\rm PA} + M_t P_{\rm RF} + P_{\rm BB} + P_{\rm proc}$ &
Bits per joule, whose denominator includes the amplifier efficiency $\eta_{\rm PA}$, the $M_t$ \gls{rf} chains, the baseband, and the sensing processing~\cite{ng_energy_2012}. The saving of a shared $P_{\rm RF}$ and $P_{\rm BB}$ is demonstrated only against an explicit dual-system baseline, and no \gls{v2x} specification sets a numerical target. \\
\bottomrule
\end{tabular}
\end{table*}

\subsection{Performance Characterization}
\label{subsec:metrics}

Sensing and communication are judged by metrics of different theoretical origins. Communication metrics stem from information theory and measure how many bits per second can be carried reliably, whereas sensing metrics stem from estimation and detection theory and measure how precisely a parameter is recovered and how reliably a target is declared. An \gls{isac} system therefore needs both families, together with a way to compare them. \Cref{tab:comm_metrics,tab:sensing_metrics} give, for each metric, its general definition, its realization in the proposed system, and the requirements reported for \gls{cav} applications, each marked by its evidence class, since a value taken from a technical report describes what a study group examined rather than what a compliant system must deliver.

\subsubsection{Rate and Overhead}
Only part of the resource grid, however, carries payload. On $\mathcal{K}_c$, the \gls{cp} and the $N^{\rm pil}_{\rm c}$ pilot \glspl{re} per frame leave the data fraction
\begin{equation}
\Omega_{\rm c} = \frac{T}{T_s}\Bigl(1 - \frac{N^{\rm pil}_{\rm c}}{|\mathcal{K}_c|\,P}\Bigr),
\label{eq:overhead}
\end{equation}
and $\Omega_{\rm s}$ follows likewise on $\mathcal{K}_s$, where it is smaller because the pilots must sample every comb. With $\mathcal{G}_{\rm d}$ the set of data \glspl{re} of a frame, the achievable rate then reads
\begin{equation}
\begin{split}
R &= \frac{1}{PT_s}\sum_{(k,p)\in\mathcal{G}_{\rm d}}\log_2\bigl(1 + \zeta[k,p]\bigr)\\
&= B\bigl[(1-\tilde\varpi)\,\Omega_{\rm c}\,\bar r_{\rm c} + \tilde\varpi\,\Omega_{\rm s}\,\bar r_{\rm s}\bigr],
\end{split}
\label{eq:rate_se}
\end{equation}
where $\zeta[k,p]$ is the \gls{sinr} of \cref{eq:rx_mmse}, and $\bar r_{\rm c}$ and $\bar r_{\rm s}$ are the means of $\log_2(1+\zeta[k,p])$ over the data \glspl{re} of $\mathcal{K}_c$ and $\mathcal{K}_s$. The spectral efficiency follows as $\mathrm{SE} = R/B_{\rm ch}$, where the channel bandwidth $B_{\rm ch} \geq B$ includes the guard bands. Since the same throughput thus yields different values depending on the overheads counted, a reported $\mathrm{SE}$ is reproducible only when these overheads are stated.

\subsubsection{Sensing \gls{snr}}
For a point target with complex gain $\gamma$, whose power follows \cref{eq:target_pathloss}, symbol removal and coherent integration over the $Q = M_rM_{\rm e}$ channels, the $N_{\rm c}$ subcarriers per comb, and the $P$ symbols yield the \gls{snr}
\begin{equation}
\Gamma_{\rm s} = \frac{|\gamma|^2\,\bar p\,M_rM_{\rm e}N_{\rm c}P}{\sigma^2}
\approx \frac{\tilde\varpi\,P_{\rm TX}\,|\gamma|^2\,M_r P}{\sigma^2},
\label{eq:scnr}
\end{equation}
where the approximation uses $\bar p M_{\rm e}N_{\rm c} \approx \tilde\varpi P_{\rm TX}$. Since \cref{eq:zero_doppler} removes the static echoes and the residual \gls{si} of static nodes at a loss below $0.21$~dB for moving targets, the denominator contains only \gls{ici} and noise, so that $\Gamma_{\rm s}$ plays the role of the \gls{scnr} of classical radar and grows with the energy $\tilde\varpi P_{\rm TX}$ placed on the sensing block. It is thus the \gls{snr} of a receiver matched to the target, as assumed by the bounds below, whereas the detector, which integrates the $Q$ channels non-coherently, combines $Q$ looks of \gls{snr} $\Gamma_{\rm s}/Q$.

\subsubsection{Accuracy Bounds}
Under the same assumptions of a single point target with unknown gain, unit-modulus symbols, and white Gaussian \gls{ici} and noise, the \glspl{crb} of the delay, the Doppler shift, and the angle share the form
\begin{equation}
\begin{split}
&\mathrm{CRB}_\xi = \frac{\mathcal{B}_\xi}{\Gamma_{\rm s}},\quad \xi\in\{\tau,\upsilon,\varphi\},
\qquad
\mathcal{B}_\tau = \frac{3}{2\pi^2 B_{\rm s}^2},\\
&\mathcal{B}_\upsilon = \frac{3}{2\pi^2 (PT_s)^2},
\qquad
\mathcal{B}_\varphi = \frac{1}{2\pi^2\cos^2\!\varphi\,(\mathcal{D}_r+\mathcal{D}_{\rm e})},
\end{split}
\label{eq:crb_generic}
\end{equation}
where $\mathcal{D}_r$ and $\mathcal{D}_{\rm e}$ are the variances of the positions $d_r$ and $d_m$ of \cref{eq:virtual_steering}, so that $\mathcal{B}_\varphi \approx 6/(\pi^2M_{\rm v}^2\cos^2\varphi)$ for a filled virtual array. Each constant $\mathcal{B}_\xi$ thus collects the resource of one dimension, namely the sensing bandwidth, the frame duration, or the virtual aperture. Since both $\Gamma_{\rm s}$ and $B_{\rm s}$ grow linearly with $N_{\rm c}$, the delay bound moreover scales as $N_{\rm c}^{-3}$ and the other two as $N_{\rm c}^{-1}$, so that all three decrease with the split. By \cref{eq:bistatic_range_res,eq:doppler_kappa}, the bounds on the range and on the bisector velocity then follow as $\bigl(c/(2\cos(\beta^{\rm b}/2))\bigr)^2\,\mathrm{CRB}_\tau$ and $\bigl(c/(2f_c\cos(\beta^{\rm b}/2))\bigr)^2\,\mathrm{CRB}_\upsilon$.

These bounds, however, remain idealized references in vehicular scenes. Several moving objects share the map, so that the measured errors exceed the bounds even for point targets, while the glint of extended targets adds a deterministic bias that dominates the error at high \gls{snr} and that no \gls{crb} captures.

\subsubsection{Unified Metrics}
\label{subsubsec:unified_metrics}
Since communication is measured in bits per second and sensing in meters or meters per second, comparing the two requires either converting one metric into the units of the other or characterizing both jointly. The first approach converts distortion into bits through the estimation information rate~\cite{chiriyath_inner_2016}. For a Gaussian sensing state $\vect{\theta}$ with per-component variance $\sigma_\theta^2$, estimated with \gls{mse} $D$, the data processing inequality applied to the Markov chain $\vect{\theta} \to \vect{y}_s \to \hat{\vect{\theta}}$ gives, per component,
\begin{equation}
I(\vect{\theta};\vect{y}_s) \geq I(\vect{\theta};\hat{\vect{\theta}}) \geq \tfrac{1}{2}\log_2\bigl(\sigma_\theta^2/D\bigr),
\label{eq:est_info_rate}
\end{equation}
which, multiplied by the update rate, turns an accuracy into an equivalent rate in bits per second. Substituting $D = \mathrm{CRB}_\xi$ of \cref{eq:crb_generic} then yields the largest equivalent rate attainable by an unbiased estimator, which can be compared directly with \cref{eq:rate_se}. Conversely, a complex Gaussian channel of capacity $C$ estimates its input with a normalized \gls{mmse} of $(1+\mathrm{SNR})^{-1} = 2^{-C}$, which expresses a rate as an equivalent distortion.

The second approach converts nothing and describes the achievable pairs directly. In particular, the capacity-distortion function bounds the rate attainable under a distortion constraint,
\begin{equation}
C(D) = \max_{p(\vect{x})}\, I(\vect{x};\vect{y}_c\mid\vect{\theta})
\quad\text{s.t.}\quad \mathbb{E}\bigl[d(\vect{\theta},\hat{\vect{\theta}})\bigr] \leq D,
\label{eq:capacity_distortion}
\end{equation}
where $d(\cdot,\cdot)$ is the distortion measure, and its Gaussian counterpart, the \gls{crb}-rate region, has been characterized in~\cite{xiong_fundamental_2023}. This formalism is therefore the natural one for the boundary obtained by sweeping the split $\varpi$.

Finally, the applied literature often treats the \gls{sinr} as a common currency, since raising it improves detection, accuracy, rate, and reliability at once~\cite{liu2022integrated}. This argument, however, holds only when one beam serves both functions. In the proposed system, by contrast, each subcarrier moved to $\mathcal{K}_s$ loses the transmit array gain of \cref{eq:effective_channel} while raising $\Gamma_{\rm s}$ of \cref{eq:scnr}, so that the split moves the two ratios in opposite directions. Moreover, the accuracy on extended targets saturates at a bias floor as $\Gamma_{\rm s}$ grows. The \gls{sinr} is thus a shared vocabulary rather than a scalar in which the trade-off can be posed, which is why the rate and the sensing error must be treated separately.

\begin{table*}[t]
\centering
\caption{Sensing performance metrics, their realization in the proposed model, and \gls{cav} requirements. Evidence class: \EvN~normative specification, \EvT~study-item target, \EvR~representative value reported from the literature.}
\label{tab:sensing_metrics}
\fontsize{6pt}{7pt}\selectfont
\setlength{\tabcolsep}{1.6pt}
\renewcommand{\arraystretch}{1.12}
\setlength{\extrarowheight}{0pt}
\begin{tabular}{@{} >{\raggedright\arraybackslash}p{1.6cm} >{\raggedright\arraybackslash}p{4.4cm} >{\raggedright\arraybackslash}p{3.6cm} p{8.1cm} @{}}
\toprule
\rowcolor{headerblue}
\textcolor{white}{\textbf{Metric}} & \textcolor{white}{\textbf{General definition}} & \textcolor{white}{\textbf{In this model}} & \textcolor{white}{\textbf{Physical meaning and \gls{cav} requirements}} \\
\midrule
\textbf{\gls{scnr}} &
$\mathrm{SCNR} = \dfrac{|\gamma|^2 G_{\rm TX} G_{\rm RX} P_{\rm TX}}{\sigma_{\mathrm{clutter}}^2 + \sigma_n^2}$ &
$\Gamma_{\rm s}$ of \cref{eq:scnr} &
Echo strength against residual clutter and noise, which sets $P_D$ for a given $P_{\rm FA}$. No \gls{3gpp} specification prescribes an \gls{scnr} value, since sensing requirements are stated on the output metrics below. \\
\rowcolor{lightgray}
\textbf{Ranging sidelobe} &
$|A(\tau,\upsilon)|^2 = \bigl|\int x(t)x^*(t-\tau)e^{j2\pi \upsilon t}\mathrm{d}t\bigr|^2$ &
Expected sidelobe level after \cref{eq:symbol_removal} &
Masking of weak echoes by strong ones. For a data-bearing waveform, the ambiguity function is random, so the meaningful quantity is its expectation over the data~\cite{liu2025cpofdm}. \\
\textbf{\gls{crb}} &
$\mathrm{Var}(\hat\xi_i) \geq [\mat{J}^{-1}]_{ii}$ &
\cref{eq:crb_generic} &
Lowest variance of an unbiased estimator, which serves as the benchmark for the accuracy requirements below rather than as a requirement itself. \\
\rowcolor{lightgray}
\textbf{Resolution} &
Minimum separation of two resolvable targets &
\cref{eq:sen_resolution}, converted by \cref{eq:bistatic_range_res,eq:doppler_kappa} &
Separation below which two targets merge into one detection whatever the \gls{snr}, so that a bistatic figure holds only for a stated geometry. Range $1$~m and velocity $1\times1$~m/s, down to $0.5$~m in range for the most demanding category, which includes vehicles~(\EvN)~\cite{3gpp_ts22137_2026}, range $0.4$~m and velocity $0.6$~m/s for \gls{adas}~(\EvT)~\cite{3gpp_tr22837_2024}, and azimuth $1$--$3^\circ$ for long-range and $3$--$9^\circ$ for short-range automotive radars~(\EvR)~\cite{3gpp_tr22837_2024}. \\
\textbf{\gls{peb} and \gls{rmse}} &
$\mathrm{PEB} = \sqrt{\operatorname{tr}(\mat{J}_e^{-1})}$,\ \
$\mathrm{RMSE} = \sqrt{\tfrac{1}{N_{\rm est}}\sum_j(\hat{\xi}_j - \xi_j)^2}$ &
$\mat{J}_e$ from \cref{eq:crb_generic} and the ellipsoid geometry of \cref{eq:bistatic_range_res} &
The \gls{peb} maps the parameter bounds onto a position bound through the Fisher information $\mat{J}_e$ of the position, whereas the \gls{rmse} over $N_{\rm est}$ estimates measures what the estimator achieves, so that their gap reveals an algorithmic loss or the bias of extended targets. Positioning $1$~m and velocity $1$~m/s at $95\%$ confidence, down to $0.5$~m for the most demanding category, which includes vehicles~(\EvN)~\cite{3gpp_ts22137_2026}, and $1.3$~m and $0.12$~m/s for long-range \gls{adas}~(\EvT)~\cite{3gpp_tr22837_2024}. \\
\rowcolor{lightgray}
\textbf{$P_D$ and $P_{\mathrm{FA}}$} &
$P_D = \Pr\{\text{detect}\mid\text{target}\}$,\ \
$P_{\mathrm{FA}} = \Pr\{\text{detect}\mid\text{no target}\}$ &
Output of the \gls{os}-\gls{cfar} test of \cref{eq:oscfar} &
Lowering the threshold raises both. \gls{3gpp} states them per sensing result rather than per map cell, with a missed-detection rate of $1$--$2\%$ and a false-alarm rate of $2$--$3\%$~(\EvN)~\cite{3gpp_ts22137_2026}, and $10\%$ and $1\%$ for \gls{adas}~(\EvT)~\cite{3gpp_tr22837_2024}, so that the per-cell $P_{\rm FA}$ of the detector must be scaled by the number of tested cells. \\
\bottomrule
\end{tabular}
\end{table*}

\subsection{The Communication-Sensing Trade-off}
\label{subsec:tradeoff}

In architectures that superpose a dedicated sensing signal on the data, the allocation parameter divides the transmit power, so that each function gains what the other loses. In the proposed system, by contrast, both subsets carry data, the power constraint holds exactly, and neither function interferes with the other. The split $\varpi$ instead decides, for each subcarrier, whether the array beamforms it toward the Com-RX or radiates it from a single sensing element, and it therefore divides the spatial degrees of freedom and, since $\mathcal{K}_s$ is a contiguous block, the sensing bandwidth.

\subsubsection{Communication Side}
Evaluating the spectral efficiency of each subset in \cref{eq:rate_se} at its average gain yields
\begin{equation}
\begin{split}
\mathcal{R}(\tilde\varpi) &\approx B\bigl[(1-\tilde\varpi)\,\Omega_{\rm c}C_{\rm c} + \tilde\varpi\,\Omega_{\rm s}C_{\rm s}\bigr],\\
C_{\rm c} &= \log_2\bigl(1 + \bar p\,\bar G_{\rm c}/\sigma_{\rm c}^2\bigr),
\end{split}
\label{eq:rate_varpi}
\end{equation}
where $\bar G_{\rm c} = \mathbb{E}[\|\mat{H}_c\vect{w}_c\|_2^2]$ is the beamformed gain, and $C_{\rm s}$ follows likewise with the average gain of a sensing element, $\bar G_{\rm s} = M_{\rm e}^{-1}\mathbb{E}[\|\mat{H}_c\mat{D}_{\rm e}\|_F^2]$. Since an \gls{svd} precoder attains the largest eigenvalue of $\mat{H}_c^H\mat{H}_c$, which exceeds the squared norm of every column, $\bar G_{\rm c} \geq \bar G_{\rm s}$, while the denser pilots of $\mathcal{K}_s$ give $\Omega_{\rm s} \leq \Omega_{\rm c}$. The rate is thus affine and decreasing in $\tilde\varpi$, with a slope that approaches $B\Omega_{\rm c}\log_2(\bar G_{\rm c}/\bar G_{\rm s})$ at high \gls{snr} when $\Omega_{\rm c} \approx \Omega_{\rm s}$. For statistically identical columns, this slope is largest for a rank-one \gls{los} channel, where $\bar G_{\rm c}/\bar G_{\rm s} = M_t$, whereas it becomes small when $M_c \gg M_t$, since the channel then hardens and the precoder gains little over a single element. Unlike with a dedicated sensing signal, the rate moreover remains positive at $\tilde\varpi = 1$, because the sensing subcarriers still carry data.

\subsubsection{Sensing Side for Point Targets}
On the sensing side, all three bounds of \cref{eq:crb_generic} decrease with $N_{\rm c}$, independently of $\vect{w}_c$. As long as $\Omega_{\rm c}C_{\rm c} > \Omega_{\rm s}C_{\rm s}$ and $N_{\rm c}$ increases strictly over the grid of splits, each split therefore yields a higher rate than any wider split and lower bounds than any narrower one, so that every split is Pareto-optimal. The point-target bounds thus only state that more sensing subcarriers buy accuracy at the cost of rate, and a preferred split can only come from effects that this model leaves out or from an explicit requirement. For instance, the range resolutions of $1$ and $0.5$~m specified for sensing~\cite{3gpp_ts22137_2026} alone impose $B_{\rm s} \geq 150$ and $300$~MHz in monostatic operation, \ie a large share of the $400$~MHz that a 5G \gls{nr} carrier spans at most at 28~GHz.

\subsubsection{Sensing Side for Extended Targets}
Since the Sen-RX treats each cluster as a point scatterer, whereas a vehicle returns a set $\mathcal{E}$ of coherent echoes, its estimator is misspecified, and it thus converges to a pseudo-true value rather than to the true parameter, with a mean squared error that adds a squared bias to the variance~\cite{fortunati2017misspecified}. With $g_{i,q}$ the complex amplitude of path $i\in\mathcal{E}$ in channel $q$ at the detected Doppler shift, referred to the center frequency of its comb, the delay estimate of a vehicle small compared with the range cell converges to the coherent centroid $\tau^\circ$, whereas the reference point of the vehicle is usually its power centroid $\bar\tau_{\mathcal{E}}$,
\begin{equation}
\begin{split}
\tau^\circ &\approx \frac{\sum_{i\in\mathcal{E}}\varrho_i\,\tau_i}{\sum_{i\in\mathcal{E}}\varrho_i},
\qquad
\bar\tau_{\mathcal{E}} = \frac{\sum_{i\in\mathcal{E}}|\gamma_i|^2\tau_i}{\sum_{i\in\mathcal{E}}|\gamma_i|^2},\\
\varrho_i &= \Re\Bigl\{\sum_{q=1}^{Q} g_{i,q}\Bigl(\sum_{i'\in\mathcal{E}} g_{i',q}\Bigr)^{\!*}\Bigr\}.
\end{split}
\label{eq:coherent_centroid}
\end{equation}
Since the weight $\varrho_i$, the in-phase part of the correlation between the echo of path $i$ and the total echo, can be negative, $\tau^\circ$ can even lie outside the vehicle, which is the range counterpart of angular glint. When the vehicle spans several range cells, the estimate moves instead to the strongest scatterer. Between these regimes, where practical splits lie, the bias $\tau^\circ - \bar\tau_{\mathcal{E}}$ varies irregularly with the split and persists at high \gls{snr}, so that a narrower split can achieve both a smaller limit error and a higher rate. The Pareto optimality of point targets thus does not extend to vehicles, and the angle estimate, moreover, inherits the same coherent weighting.

Detection, however, adds a second, discrete effect. Although ordering makes the threshold of \cref{eq:oscfar} robust to $N_{\rm ref}-k_{\rm os}$ strong training cells, the echo of a vehicle that fills more of the reference windows of its own cells sets their threshold itself, so that a large offset $\alpha$ can miss the vehicle whatever the transmit power. Conversely, a narrow split spreads a single scatterer over a wide main lobe that the clustering may divide into several clusters, whereas a wide split resolves the scatterers of one vehicle into separate maxima. Both mechanisms thus produce missed vehicles and redundant clusters that depend jointly on the split, the threshold offset $\alpha$, and the clustering extents.

\subsubsection{Separation and Randomness}
In general, the trade-off of a unified \gls{isac} waveform decomposes into a \gls{st}, which splits the transmit resources between the subspaces preferred by each function, and a \gls{drt}, which reflects that communication requires random signals whereas estimation favors deterministic ones~\cite{xiong_fundamental_2023}. The partition of \cref{eq:tx_config} is thus a \gls{st} in its purest form. Since both subsets carry random data, the split does not move the system along the \gls{drt}, which instead reduces to the choice of the constellation. Constant-modulus symbols then incur no sensing penalty but limit the rate, whereas higher-order \gls{qam} raises it at the cost of noise enhancement or delay sidelobes. The partition, moreover, is a restricted family, since unconstrained covariance design attains a larger region, albeit through semidefinite relaxation and with an optimum available only in semi-closed form, even for a single link~\cite{liu2022crb,hua2024crbrate}. This restriction is nevertheless justified by the exact power constraint, the single-stream receivers, and an adaptation that reduces to choosing a number of subcarriers per frame.

\subsection{Summary and Design Guidelines}
\label{subsec:framework_summary}

The framework yields several guidelines for vehicular \gls{isac}. Partitioning the subcarriers meets the power constraint exactly with a single resource grid and lets the sensing subset sound the channel for the precoder, while symbol removal and slow-time mean removal cancel the static clutter and the residual \gls{si} exactly for static, synchronized nodes. The numerology, in turn, is bounded by the \gls{ici} and the unambiguous range, and the point-target bounds, which improve with the split whatever the communication beam, cannot select an operating point, whereas vehicles introduce a bias that varies irregularly with it. The split should therefore be selected on the receiver outputs, through metrics that jointly penalize localization and cardinality errors~\cite{rahmathullah2017gospa} and constrained or bargaining-based formulations rather than weighted sums~\cite{bjornson2014multiobjective}.

\section{\gls{isac} for \glspl{cav}: Use Cases, Requirements, and Design Implications}
\label{ISACforCAVs}
\begin{table*}[t]
\centering
\caption{Vehicular \gls{isac} studies compared (status as of November~2026).}
\label{tab:std_comparison}
\fontsize{6pt}{7pt}\selectfont
\setlength{\tabcolsep}{1.6pt}
\renewcommand{\arraystretch}{1.12}
\setlength{\extrarowheight}{0pt}
\begin{tabular}{@{} >{\raggedright\arraybackslash}p{2.0cm} >{\raggedright\arraybackslash}p{3.85cm} >{\raggedright\arraybackslash}p{3.85cm} >{\raggedright\arraybackslash}p{3.85cm} >{\raggedright\arraybackslash}p{3.85cm} @{}}
\toprule
\rowcolor{headerblue}
\textcolor{white}{\textbf{Attribute}} & \textcolor{white}{\textbf{\gls{3gpp} SA1: TR~22.837, TS~22.137}} & \textcolor{white}{\textbf{\gls{3gpp} RAN1: TR~38.901, TR~38.765}} & \textcolor{white}{\textbf{\gls{5gaa} technical report}} & \textcolor{white}{\textbf{ETSI GR~ISC~001}} \\
\rowcolor{ieeelightteal}
Normative force & \StN{} TS, informative TR & \StI{} study reports & \StX{} industry report & \StI{} group report \\
\midrule
Version and date & TR v19.4.0 (Jun.~2024), then Stage~1 TS v20.0.0 (Sep.~2026) & Channel model v19.5.0 (Rel-19), \gls{nr} study v20.0.0 (Rel-20) & v1.0, approved Feb.~2025 & v1.1.1, Mar.~2025 \\
\rowcolor{lightgray}
Scope & 32 use cases across all verticals, eight \gls{kpi} categories & Sensing channel model, then gNB-based monostatic sensing of UAVs only & Six automotive use cases and an automotive \gls{isac} concept & 18 6G use cases, bands, sensing modes, and integration levels \\
Vehicular use cases & Highway intrusion, crossroads, parking, \gls{adas}, maneuvering and navigation, out-of-coverage operation, blind spot & Vehicles and objects creating road hazards as target types & Parking lot, \gls{avp}, \gls{ue} sensing for \gls{adas}, \gls{ima}, road hazards, \glspl{vru} & Traffic management, intersections, emergency-vehicle routing, links of \gls{nlos} vehicles \\
\rowcolor{lightgray}
Sensing modes & \Absent{Not prescribed per use case} & Six modes defined & Six modes, selected per use case & Six modes and multistatic variants \\
Integration levels & \Absent{Not addressed} & \Absent{Not addressed} & Four: higher-layer, spectrum, hardware, full & Three: loose, intermediate, tight \\
\rowcolor{lightgray}
\gls{kpi} template & Position and velocity accuracy, range and velocity resolution, latency, refresh rate, $P_{\rm MD}$, $P_{\rm FA}$ & \Absent{Evaluation metrics only} & Adds maximum range and speed, azimuth field of view, resolution, and accuracy, but no latency & Adds sensing service range and cycle time \\
\rowcolor{worstred!55}
\textbf{Main limitation for \glspl{cav}} & \gls{adas} category of the TR not retained in the TS & No vehicular target in the Rel-20 radio scope & Resolutions taken from 77~GHz radar, bandwidth left open & Vehicular \glspl{kpi} limited to intersections and \gls{nlos} links \\
\bottomrule
\end{tabular}
\end{table*}

The framework above describes how a communication-centric \gls{mimo}-\gls{ofdm} system senses, but not which sensing performance vehicular use cases demand. This question is currently addressed by three bodies, namely the \gls{3gpp}, which converts use cases into service requirements and channel models, the \gls{5gaa}, which expresses the view of the automotive industry, and the ETSI Industry Specification Group (ISG) on \gls{isac}, which prepares the use cases of 6G. Since their studies differ in purpose and in normative status, however, their values cannot be merged into a single list of requirements, and each value must be traced to its source and evidence class before being translated into the bandwidth, frame duration, and array aperture that the system must provide.

\subsection{Standardization and Pre-Standardization Studies}
\label{subsec:std_landscape}

Within the \gls{3gpp}, the service requirements group SA1 collected 32 use cases in the Release~19 feasibility study TR~22.837, about ten of which involve vehicles or roads, and grouped their \glspl{kpi} into eight sensing service categories~\cite{3gpp_tr22837_2024}. Most of these categories were then retained in TS~22.137, the only normative specification of \gls{isac} service requirements so far, which states what the 5G system shall support without prescribing how~\cite{3gpp_ts22137_2026}. In parallel, RAN1 extended the TR~38.901 channel model to sensing with target and background channels, \gls{rcs} models, and the six sensing modes of \cref{fig:isac_modes}~\cite{3gpp_tr38901_v19}. The subsequent Release~20 radio study, however, is limited to gNB-based monostatic sensing of unmanned aerial vehicles~\cite{3gpp_tr38765_2026}.

The other two bodies work upstream of standardization. The \gls{5gaa} extends six of its automotive use cases with sensing implementations, derives sensing requirements for each of them, and describes the size, speed, and material of typical targets, which RAN1 agreed to consider in its channel model~\cite{5gaa2025isac}. The ETSI ISG, in turn, describes 18 6G use cases, four of which concern road traffic, together with suitable bands, sensing modes, and integration levels~\cite{etsi_gr_isc001_2025}, and extends this work to channel modeling~\cite{etsi_gr_isc002_2025}. Neither body is normative, and both expect \gls{isac} to complement rather than replace the onboard sensors of vehicles~\cite{5gaa2025isac,etsi_gr_isc001_2025}. \Cref{tab:std_comparison} compares the four studies.

Read together, these studies agree on the vocabulary but not yet on the content. They share the six sensing modes of the \gls{3gpp} channel model and the \gls{kpi} definitions of TR~22.837, so that the impairments of \cref{tab:mode_properties} apply to every vehicular use case, and the \gls{5gaa} even reproduces the parking \glspl{kpi} of \gls{3gpp}~\cite{3gpp_tr22837_2024,5gaa2025isac}. Their integration taxonomies, however, differ, since the \gls{5gaa} distinguishes what both functions share, from higher-layer information to spectrum, hardware, or all of them, whereas ETSI grades integration from loose to tight, the tight level being a joint waveform~\cite{5gaa2025isac,etsi_gr_isc001_2025}. The proposed framework thus corresponds to full integration in the first taxonomy and to tight integration in the second, and its split $\varpi$ answers the concern of the \gls{5gaa} that a single transmission compromises both functions unless time, frequency, and spatial resources are coordinated. Since the \gls{kpi} templates also differ, with latency but no angular \gls{kpi} in \gls{3gpp} and the opposite in the \gls{5gaa}, a designer who combines both sources faces constraints that neither states alone. Vehicles, moreover, still lack normative radio support, because TS~22.137 does not retain the \gls{adas} category of TR~22.837~\cite{3gpp_ts22137_2026} and the Release~20 radio study does not target vehicles~\cite{3gpp_tr38765_2026}. Vehicular \gls{isac} is consequently backed by study-level targets and a channel model, but not yet by normative requirements or radio procedures.

\subsection{Vehicular Use Cases and Sensing Requirements}
\label{subsec:use_cases}

\begin{table*}[t]
\centering
\caption{Vehicular sensing requirements by source. Cl.: evidence class (\EvN~normative, \EvT~target); normative rows are tinted green, \US{bracketed} values are under study, \NA{} not given, LRR/SRR: long/short-range radar, modes as in \cref{fig:isac_modes}. Parking resolutions are perpendicular/parallel to the space, and the ETSI intersection resolution is horizontal, at 100~m for vehicles and 20~m for \glspl{vru}. For the \gls{5gaa}, the accuracy is a range accuracy, and the \gls{adas} values, printed in meters, are converted to the centimeter units of the radar figures they reproduce.}
\label{tab:cav_requirements}
\fontsize{6pt}{7pt}\selectfont
\setlength{\tabcolsep}{1.6pt}
\renewcommand{\arraystretch}{1.12}
\setlength{\extrarowheight}{0pt}
\begin{tabular}{@{} >{\raggedright\arraybackslash}p{1.60cm} >{\raggedright\arraybackslash}p{2.15cm} >{\centering\arraybackslash}p{0.40cm} >{\raggedright\arraybackslash}p{1.80cm} >{\raggedright\arraybackslash}p{1.25cm} >{\raggedright\arraybackslash}p{1.35cm} >{\raggedright\arraybackslash}p{1.25cm} >{\raggedright\arraybackslash}p{1.10cm} >{\raggedright\arraybackslash}p{1.20cm} >{\raggedright\arraybackslash}p{1.05cm} >{\raggedright\arraybackslash}p{1.15cm} >{\raggedright\arraybackslash}p{1.20cm} >{\raggedright\arraybackslash}p{1.15cm} @{}}
\toprule
\rowcolor{headerblue}
\textcolor{white}{\textbf{Use case}} & \textcolor{white}{\textbf{Source (clause)}} & \textcolor{white}{\textbf{Cl.}} & \textcolor{white}{\textbf{Modes}} & \textcolor{white}{\textbf{Max.\ range [m]}} & \textcolor{white}{\textbf{Range res.\ [m]}} & \textcolor{white}{\textbf{Pos.\ acc.\ [m]}} & \textcolor{white}{\textbf{Vel.\ res.\ [m/s]}} & \textcolor{white}{\textbf{Vel.\ acc.\ [m/s]}} & \textcolor{white}{\textbf{Az.\ res.\ [$^\circ$]}} & \textcolor{white}{\textbf{Update}} & \textcolor{white}{\textbf{Latency [ms]}} & \textcolor{white}{\textbf{$P_{\rm MD}$/\allowbreak$P_{\rm FA}$ [\%]}} \\
\midrule
\textbf{Parking} & TR~22.837 (5.20)~\cite{3gpp_tr22837_2024} & \EvT & \Absent{Not prescribed} & \NA & 2.5/5 & 0.5 & \NA & 0.1 & \NA & 1~s & 1000 & 1/5 \\
\rowcolor{bestgreen!55}
 & TS~22.137 (cat.~4)~\cite{3gpp_ts22137_2026} & \EvN & \Absent{Not prescribed} & \NA & 0.5 & 0.5 & \NA & 1.5 ped., 15 veh. & \NA & 0.1~s & 100--5000 & 1/3 \\
\rowcolor{lightgray}
 & \gls{5gaa} (5.1)~\cite{5gaa2025isac} & \EvT & All & 1000 & 2.5/5 & 0.5 & \NA & 0.1 & \NA & \NA & \NA & 1/5 \\
\midrule
\textbf{\gls{avp}} & \gls{5gaa} (5.2)~\cite{5gaa2025isac} & \EvT & \NA & 50 \gls{ue}, 250 infra. & 1 & 1.5 & 0.1 & \US{0.3} & \US{1} & 10~fps & \NA & \US{1}/\US{1} \\
\midrule
\textbf{\gls{adas}} & TR~22.837 (5.28)~\cite{3gpp_tr22837_2024} & \EvT & (d) & \NA & \US{0.4} & \US{1.3} LRR, \US{2.6} SRR & \US{0.6} & \US{0.12} & \NA & 0.2~s LRR, 0.05~s SRR & \US{50} LRR, \US{20} SRR & \US{10}/\US{1} \\
\rowcolor{lightgray}
 & \gls{5gaa} (5.3)~\cite{5gaa2025isac} & \EvT & (d) & 30--300 & 0.05--0.75 & 0.02--0.4 & 0.1--0.6 & 0.03--0.12 & 1--3 LRR, 3--9 SRR & 5--50~fps & \NA & \US{1}/\US{1} \\
\midrule
\textbf{Intersection} & TR~22.837 (5.11)~\cite{3gpp_tr22837_2024} & \EvT & \eg (a), (c) & \NA & \NA & 1 & \NA & \NA & \NA & 0.1~s & 100 & 5/5 \\
\rowcolor{bestgreen!55}
 & TS~22.137 (cat.~3)~\cite{3gpp_ts22137_2026} & \EvN & \Absent{Not prescribed} & \NA & 1 & 1 & 1 & 1 & \NA & 0.05--1~s & 100--5000 & 2/2 \\
\rowcolor{lightgray}
 & \gls{5gaa} (5.4, \gls{ima})~\cite{5gaa2025isac} & \EvT & All & 100 \gls{ue}, 250 infra. & 1 & 1.5 & 0.1 & \US{1} & \US{1} & 10~fps & \NA & \US{1}/\US{1} \\
 & ETSI (5.14)~\cite{etsi_gr_isc001_2025} & \EvT & (a)--(d), (e), (f) in coverage & 60--250 & 1 veh., 0.3 \gls{vru} & \NA & \NA & \NA & \NA & \NA & 100 (cycle) & 0.01/0.1 \\
\midrule
\textbf{Highway intrusion} & TR~22.837 (5.2)~\cite{3gpp_tr22837_2024} & \EvT & \eg (a), (c) & \NA & \NA & 1 & \NA & \NA & \NA & 0.1~s & 5000 & 5/5 \\
\rowcolor{lightgray}
\textbf{Road hazards} & \gls{5gaa} (5.5)~\cite{5gaa2025isac} & \EvT & (d)--(f), (a)--(c) optional & 100 \gls{ue}, 250 infra. & 0.5 & 1.5 & 1 & \US{1} & \US{1} & 10~fps & \NA & \US{1}/\US{1} \\
\midrule
\textbf{\glspl{vru}} & \gls{5gaa} (5.6)~\cite{5gaa2025isac} & \EvT & All & 100 \gls{ue}, 250 infra. & 1 & 1.5 & 0.1 & \US{1} & \US{1} & 10~fps & \NA & \US{1}/\US{1} \\
\midrule
\textbf{\gls{nlos} link (industrial)} & ETSI (5.18)~\cite{etsi_gr_isc001_2025} & \EvT & All & \NA & 10 & 1--2 & 10 & \NA & \NA & \NA & 10--1000 & 5/5 \\
\bottomrule
\end{tabular}
\end{table*}

\Cref{tab:cav_requirements} gathers the vehicular requirements of the three bodies, each value being tied to its source clause and to the evidence classes of \cref{tab:sensing_metrics}. In parking facilities, parking-lot management and \gls{avp} detect free spaces, vehicles, and \glspl{vru} at low speed, possibly with the help of passive reflectors placed at known positions~\cite{5gaa2025isac}. On the road, the \gls{adas} use case relies instead on \gls{ue} monostatic sensing to complement the onboard radar, with separate targets for long and short ranges~\cite{3gpp_tr22837_2024}. At intersections and along roads, crossroads monitoring, \gls{ima}, highway intrusion, and hazard detection let the infrastructure see occluded vehicles, \glspl{vru}, animals, and debris, a set that ETSI extends to traffic-light control~\cite{etsi_gr_isc001_2025}. Finally, ETSI uses sensing to maintain the link of a vehicle in \gls{nlos}, a case that tolerates a much coarser resolution.

These values, however, must be interpreted with care before they guide a design. First, consolidation can overstate a requirement, since the parking use case of TR~22.837 asks for a range resolution of 2.5~m across and 5~m along the parking space, whereas the TS~22.137 category that contains it asks for 0.5~m, \ie five times the bandwidth. Second, several targets are inherited from another band, as the \gls{5gaa} justifies its 1~m range resolution and 0.1~m/s velocity resolution by typical automotive radar figures~\cite{5gaa2025isac}, which rely on sweeps of up to 4~GHz and on the short wavelength of the 76--81~GHz band~\cite{engels2021automotive}. Third, transcription errors occur, such as the \gls{adas} range resolutions of the \gls{5gaa}, printed in meters whereas the radar figures they reproduce are given in centimeters~\cite{5gaa2025isac,3gpp_tr22837_2024}, so that every entry of the table is tied to a clause that the reader can check.

The reliability and latency targets, finally, refer to quantities other than those that the receiver controls. The reliability targets span three orders of magnitude, from a missed-detection rate of 10\% for onboard \gls{adas} sensing to 0.01\% for traffic-light control, but they apply to sensing results, \ie to reported objects, whereas the \gls{os}-\gls{cfar} threshold of \cref{eq:oscfar} sets a false-alarm probability per cell. Since a delay-Doppler map spans up to $N_{\rm c}P$ independent resolution cells, the per-cell design must lie several orders of magnitude below the object-level target. Zero-padding to $K_{\rm r}K_{\rm d}$ points does not raise this number, as it only interpolates the map with correlated cells~\cite{richards_fundamentals_2014}. The redundant clusters of an extended vehicle, moreover, count as additional false reports. Likewise, the latencies of the \gls{5gaa}, \eg 20~ms for hazard warnings and 40~ms for \gls{avp}, belong to its communication requirements and thus bound message delivery~\cite{5gaa2025isac}, whereas the sensing latency of \gls{3gpp}, from 20~ms for short-range \gls{adas} to 5~s on highways, must accommodate the frame duration $PT_s$ required by the velocity resolution, which already takes 8.9~ms of the 20~ms budget of short-range \gls{adas} at 28~GHz.

\subsection{From Requirements to System Dimensioning}
\label{subsec:dimensioning}

The \glspl{kpi} of \cref{tab:cav_requirements} can now be translated into the transmit resources of the proposed framework. Combining the resolutions of \cref{eq:sen_resolution} with the bistatic conversions of \cref{eq:bistatic_range_res,eq:doppler_kappa} and with the virtual aperture of \cref{eq:virtual_steering}, a range resolution $\Delta r$, a velocity resolution $\Delta v$ along the bisector, and an angular resolution $\Delta\varphi$ in radians require a sensing bandwidth, a frame duration, and a number of virtual positions that satisfy
\begin{equation}
\begin{aligned}
B_{\rm s} &\geq \frac{c}{2\Delta r\cos(\beta^{\rm b}/2)},
\qquad
PT_s \geq \frac{\lambda}{2\Delta v\cos(\beta^{\rm b}/2)},\\
M_{\rm v} &\geq \frac{2}{\Delta\varphi\cos\varphi}.
\end{aligned}
\label{eq:dimensioning}
\end{equation}
The maximum range $R_{\max}$ and speed $v_{\max}$ of a use case add further bounds, since the former limits the subcarrier spacing through the unambiguous range of \cref{eq:unambiguous_range} and should preferably stay within the \gls{isi}-free range of \cref{eq:isi_free_range}, while the latter limits the frame duration through the migration condition of \cref{eq:cpi_migration} and the symbol period through the unambiguous velocity of \cref{eq:sen_resolution}. When sensing symbols occupy only one out of every $K$ symbols, as in the time-comb reference signals considered by the \gls{5gaa} to save resources~\cite{5gaa2025isac}, this last condition becomes
\begin{equation}
v_{\max} \leq \frac{\lambda}{4KT_s\cos(\beta^{\rm b}/2)}.
\label{eq:vmax_comb}
\end{equation}
\Cref{tab:dimensioning} evaluates these bounds for monostatic sensing at 28~GHz with $\Delta f = 120$~kHz, the normal \gls{cp}, \ie $T_s \approx 8.92~\mu$s, and $M_{\rm e} = 4$, for blocks of $N = 1584$ and $3168$ subcarriers, \ie 190 and 380~MHz, the latter being the active band of the widest, 400~MHz, \gls{nr} carrier in this band.

\begin{table*}[t]
\centering
\caption{Dimensioning of the requirements of \cref{tab:cav_requirements} for monostatic sensing at 28~GHz ($\Delta f = 120$~kHz, $M_{\rm e} = 4$, $R_{\rm ua} = 312.5$~m, \gls{isi}-free range 88~m). $\varpi_{\min}$ is given for the 190/380~MHz blocks, the migration bound is that of \cref{eq:cpi_migration} at $v_{\max}$, and \NA{}: not applicable or block too narrow.}
\label{tab:dimensioning}
\fontsize{6pt}{7pt}\selectfont
\setlength{\tabcolsep}{1.6pt}
\renewcommand{\arraystretch}{1.12}
\setlength{\extrarowheight}{0pt}
\begin{tabular}{@{} >{\raggedright\arraybackslash}p{2.40cm} >{\raggedright\arraybackslash}p{3.30cm} >{\raggedright\arraybackslash}p{1.05cm} >{\raggedright\arraybackslash}p{1.15cm} >{\raggedright\arraybackslash}p{0.95cm} >{\raggedright\arraybackslash}p{1.00cm} >{\raggedright\arraybackslash}p{1.00cm} >{\raggedright\arraybackslash}p{2.75cm} >{\raggedright\arraybackslash}p{3.65cm} @{}}
\toprule
\rowcolor{headerblue}
\textcolor{white}{\textbf{Use case (source)}} & \textcolor{white}{\textbf{Driving \glspl{kpi}}} & \textcolor{white}{\textbf{$B_{\rm s,min}$ [MHz]}} & \textcolor{white}{\textbf{$\varpi_{\min}$}} & \textcolor{white}{\textbf{Min.\ $PT_s$ [ms]}} & \textcolor{white}{\textbf{Migr.\ bound [ms]}} & \textcolor{white}{\textbf{$M_{\rm v,min}$}} & \textcolor{white}{\textbf{Range check}} & \textcolor{white}{\textbf{Verdict}} \\
\midrule
\textbf{Parking} (TR~22.837, \gls{5gaa}) & $\Delta r = 2.5$~m, $R_{\max} = 1000$~m & 60 & 0.32/0.16 & \NA & \NA & \NA & Beyond $R_{\rm ua}$ & \VMid Easy resolution, but the range needs $M_{\rm e} = 1$ or a smaller $\Delta f$ \\
\rowcolor{lightgray}
\textbf{\gls{avp}} (\gls{5gaa}) & $\Delta r = 1$~m, $\Delta v = 0.1$~m/s, $\Delta\varphi = 1^\circ$, $v_{\max} = 5.6$~m/s & 150 & 0.79/0.39 & 53.6 & 180 & 115 & 250~m, beyond \gls{isi}-free & \VOK Feasible with a long frame and a large array \\
\textbf{\gls{adas} long range} (TR~22.837) & $\Delta r = 0.4$~m, $\Delta v = 0.6$~m/s, $v_{\max} = 70$~m/s & 375 & \NA/0.99 & 8.9 & 5.7 & \NA & 300~m, within $R_{\rm ua}$, beyond \gls{isi}-free & \VMid Whole 380~MHz block, with migration compensation \\
\rowcolor{lightgray}
\textbf{\gls{adas} short range} (\gls{5gaa}) & $\Delta r = 0.05$--$0.2$~m, $\Delta\varphi = 3$--$9^\circ$ & 750--3000 & \NA/\NA & \NA & \NA & 13--38 & Short ranges & \VBad Beyond one FR2 carrier, left to 77~GHz radar \\
\textbf{\gls{ima}} (\gls{5gaa}) & $\Delta r = 1$~m, $\Delta v = 0.1$~m/s, $\Delta\varphi = 1^\circ$, $v_{\max} = 28$~m/s & 150 & 0.79/0.39 & 53.6 & 35.7 & 115 & 250~m, beyond \gls{isi}-free & \VMid Velocity resolution and migration in conflict \\
\rowcolor{lightgray}
\textbf{Intersection} (TS~22.137 cat.~3) & $\Delta r = 1$~m, $\Delta v = 1$~m/s, $v_{\max} = 28$~m/s as for \gls{ima} & 150 & 0.79/0.39 & 5.4 & 35.7 & \NA & \Absent{As above} & \VOK Feasible on one 190~MHz block \\
\textbf{Road hazards} (\gls{5gaa}) & $\Delta r = 0.5$~m, $\Delta v = 1$~m/s, $\Delta\varphi = 1^\circ$, $v_{\max} = 5$~m/s & 300 & \NA/0.79 & 5.4 & 100 & 115 & \Absent{As above} & \VOK Feasible on the 380~MHz block only \\
\rowcolor{lightgray}
\textbf{\glspl{vru}} (\gls{5gaa}) & $\Delta r = 1$~m, $\Delta v = 0.1$~m/s, $\Delta\varphi = 1^\circ$, $v_{\max} = 16.7$~m/s & 150 & 0.79/0.39 & 53.6 & 60.0 & 115 & \Absent{As above} & \VMid Marginal, frame close to the migration bound \\
\textbf{Intersection} (ETSI) & Horizontal 0.3~m at 20~m (\glspl{vru}), 1~m at 100~m (vehicles) & 500 (\glspl{vru}), 150 (veh.) & \NA/\NA{} (\glspl{vru}), 0.79/0.39 (veh.) & \NA & \NA & 133 (\glspl{vru}), 200 (veh.) & 100--150~m, beyond \gls{isi}-free & \VMid Resolved in range, beyond one carrier for \glspl{vru}, or in azimuth with a base-station array \\
\bottomrule
\end{tabular}
\end{table*}

A resolution of 1~m requires 150~MHz, \ie $\varpi \geq 0.79$ on the 190~MHz block, and 0.5~m already requires the 380~MHz block. A resolution of 0.4~m, in turn, needs 375~MHz, \ie nearly the entire active band of this block with $\varpi \approx 0.99$, so that almost no subcarrier remains for beamformed communication. Below about 0.39~m, as for short-range \gls{adas} and nearby \glspl{vru}, no single \gls{nr} carrier at 28~GHz is wide enough, which supports the position of the \gls{5gaa} that \gls{isac} will complement rather than replace the onboard radar~\cite{5gaa2025isac}. The velocity resolution, in contrast, sets the frame duration, where the targets inherited from radar collide with range migration. A resolution of 0.1~m/s requires a frame of 53.6~ms at 28~GHz, against 19.5~ms at 77~GHz, whereas a vehicle at 28~m/s leaves a 1~m range cell after only 35.7~ms, so that the \gls{ima} target can be met only through migration compensation or multi-frame tracking, unless it is relaxed to the 1~m/s of TS~22.137. Time combs tighten this budget further, since $K = 8$ lowers the unambiguous speed of \cref{eq:vmax_comb} to 37.5~m/s, below the 50--70~m/s of long-range \gls{adas}, which limits their saving to $K \leq 4$.

The angular resolution, finally, sets the array size. An azimuth resolution of $1^\circ$ requires about 115 virtual positions, \eg 29 receive antennas per axis with $M_{\rm e} = 4$, and the horizontal resolutions of ETSI, if achieved in azimuth, require 133 to 200, which suits base stations and roadside units, whereas a vehicle would need a rooftop panel comparable to the $4 \times 2$ transmit and $32 \times 2$ receive arrays sketched by the \gls{5gaa}~\cite{5gaa2025isac}. All these figures, moreover, assume monostatic sensing. Since the monostatic echo power decays with the fourth power of the range, the \gls{5gaa} favors bistatic modes for coverage, but a bistatic angle of $90^\circ$ raises the bandwidth needed for 1~m from 150 to 212~MHz by \cref{eq:dimensioning}, beyond the 190~MHz block, and adds the synchronization cost of \cref{tab:mode_properties}. In both topologies, the infrastructure ranges of 250~m also exceed the \gls{isi}-free range of 88~m, so that the farther echoes raise the floor of the delay-Doppler map.

\section{Learning-Based Advances in Sensing-Aided Communication}
\label{Sensing-aidedComm}
The \gls{isac} framework developed earlier treats sensing and communication as two functions that compete for the same waveform resources. For \glspl{cav}, however, the opposite direction is equally valuable, since the delay, Doppler, and angle estimates of the Sen-RX can also serve the link itself. Such side information steers the precoder, refines the channel estimate, or anticipates a blockage, thereby reducing the pilot and feedback overhead that limits narrow-beam \gls{mmwave} links at high mobility. The trade-off remains, because sensing still consumes link resources, but its balance shifts in favor of communication. The side information comes from three sources, namely the echoes of the \gls{isac} waveform itself, a radar co-located with the \gls{bs} or \gls{rsu}, and non-\gls{rf} sensors such as cameras, \gls{lidar}, or \gls{gnss} receivers. Existing surveys address beam management in general~\cite{xue2024survey} or focus on non-\gls{rf} sensing~\cite{tan2025multi}. This section therefore gives priority to \gls{isac}-native side information across four tasks, namely beam management, channel estimation, blockage prediction, and resource allocation, which \cref{tab:sac_comparison} compares.

\subsection{Beam Prediction and Tracking}
\label{subsec:sac_beam}

In 5G \gls{nr}, beam management sweeps a codebook of reference beams and relies on \gls{ue} reports, so its overhead grows with the codebook size and with the rate at which the best beam changes~\cite{xue2024survey}. The Rel-19 \gls{ai}/\gls{ml} work item adds spatial and temporal beam prediction, but only from measurements of a reduced set of beams~\cite{3gpp_rp251186_2025}. Sensing replaces these measurements with knowledge of the vehicle state, either to track the vehicle and point the beam towards its predicted angle, or to map the side information directly to a beam or a precoder.

Liu~\etal~\cite{liu2020radar} established echo-based tracking, in which the \gls{rsu} follows each vehicle from the echoes of its own downlink with an \gls{ekf}. Compared with pilot feedback, the measurement variance drops by an order of magnitude, and the sum rate reaches that of perfect alignment from an \gls{snr} of 8~dB. Message passing~\cite{yuan2021bayesian} and learned angle estimators~\cite{mu2021integrated} later improved this accuracy at a lower complexity. Once the range resolution falls below the vehicle size, however, the point-target model fails. Du~\etal~\cite{du2023integrated} therefore adapt the beamwidth to the extended vehicle, Zhao~\etal~\cite{zhao2025sensing} also exploit the multipath echoes of the vehicle body and roadside walls, and Meng~\etal~\cite{meng2023vehicular} embed the road geometry in an interacting multiple model \gls{ekf} for curved roads. Learning-based designs instead map the history of echo-based channel estimates directly to the next precoder~\cite{liu2022learning,zhang2024predictive}. They also predict the receive beamformers of multi-antenna vehicles, with only 6\% of rate loss in the presence of 20 clutter sources~\cite{wang2024endtoend}, and a fine-tuned \gls{llm} trades 8\% of rate for a 48\% gain in sensing accuracy in the near field~\cite{huang2026llm}. Finally, networked designs coordinate several \glspl{rsu} against inter-cell interference, gaining about 7~dB of \gls{sinr}~\cite{xu2024isac}, exploit the bistatic echoes received by neighboring \glspl{bs}, mode~(c) of \cref{fig:isac_modes}~\cite{wang2024intelligent}, or fuse the delay--Doppler estimates of three \glspl{bs} in a \gls{mimo}-\gls{ofdm} network~\cite{yang2025cooperative}. These cooperative schemes are the closest to the networked sensing of our framework.

A co-located radar provides richer measurements, at the cost of extra hardware and a second band. On real data, a \gls{cnn} fed with the range--angle maps of a 77~GHz radar reaches 93.5\% top-5 accuracy for 60~GHz beams, against 63\% for an \gls{fft}-based angle estimate~\cite{demirhan2022radarbeam}, and federated transfer learning keeps this accuracy with only 600 samples per node~\cite{zhou2024radar}. Because the radar detects every vehicle, each target must also be associated with its user, which Cazzella~\etal~\cite{cazzella2024deep} achieve by detecting targets and predicting their beams jointly. Non-\gls{rf} sensors, reviewed in detail in~\cite{tan2025multi}, follow the same logic. Vehicle \gls{lidar} shortlists ten of 240 beam pairs while keeping 97\% of the throughput in \gls{los}~\cite{klautau2019lidar}, and real \gls{gnss} positions save 70\% of the beam training with less than 3~dB of power loss~\cite{morais2023position}. Cameras resolve several vehicles at similar positions by identifying the transmitter in more than 93\% of cases~\cite{charan2022vision,charan2025camera}, and the fusion of camera, \gls{lidar}, radar, and position data reaches 91.59\% top-3 accuracy~\cite{cui2024sensing}, while sub-6~GHz channel estimates can complement images and depth maps~\cite{zhang2024integrated}. To limit the backhaul load, distributed cameras can send 64-byte semantic descriptors instead of images~\cite{imran2024environment}.

\begin{table*}[!t]
\centering
\caption{Comparison of sensing-aided communication works, grouped by approach. Results as reported by each work under different data and baselines, hence not directly comparable. Modes as in \cref{fig:isac_modes}, DL/UL: downlink/uplink, DS6G: DeepSense~6G, RT: ray tracing. Readiness: \Lone{}~model-based simulation, \Ltwo{}~ray-tracing or synthetic data, \Lthree{}~offline real-world data, \Lfour{}~real-time prototype.}
\label{tab:sac_comparison}
\fontsize{6pt}{7pt}\selectfont
\setlength{\tabcolsep}{1.6pt}
\renewcommand{\arraystretch}{1.0}
\setlength{\extrarowheight}{0pt}
\begin{tabular}{@{} >{\raggedright\arraybackslash}p{2.0cm} >{\raggedright\arraybackslash}p{3.42cm} >{\raggedright\arraybackslash}p{2.2cm} >{\raggedright\arraybackslash}p{1.85cm} >{\raggedright\arraybackslash}p{5.44cm} >{\raggedright\arraybackslash}p{2.70cm} @{}}
\toprule
\rowcolor{headerblue}
\textcolor{white}{\textbf{Task (refs.)}} & \textcolor{white}{\textbf{Side-information source (node), link}} & \textcolor{white}{\textbf{Method}} & \textcolor{white}{\textbf{Data, readiness}} & \textcolor{white}{\textbf{Metric and reported result}} & \textcolor{white}{\textbf{Overhead / complexity}} \\
\midrule
\multicolumn{6}{@{}l}{\cellcolor{ieeelightorange}\textbf{\textsc{A. Beam prediction and tracking}}} \\
Tracking, point target~\cite{liu2020radar,yuan2021bayesian,mu2021integrated} & Echoes of own DL (\gls{rsu}, mode a), \gls{v2i} DL, 30~GHz & \gls{ekf}, message passing, neural estimator & Synthetic, \gls{los}, 5--20~m/s, \Lone{} & Angle error and rate vs.\ pilot feedback: measurement variance $10\times$ lower~\cite{liu2020radar}, near particle-filter accuracy~\cite{yuan2021bayesian} & No pilots or UL feedback, closed-form updates \\
\rowcolor{lightgray}
Tracking, extended target, curved road~\cite{du2023integrated,zhao2025sensing,meng2023vehicular} & Scatterer and multipath echoes, road map (\gls{rsu}, mode a), \gls{v2i} DL, 30~GHz & \gls{ekf} with adaptive beamwidth, particle filter & Synthetic, 5--30~m/s, real road layouts~\cite{meng2023vehicular}, \Lone{} & Rate and outage vs.\ communication-only tracking: gain only above 13~m/s~\cite{du2023integrated}, multipath useful 5~dB below the direct echo~\cite{zhao2025sensing} & Wide-beam stage, scatterer or road map \\
Predictive precoding, end to end~\cite{liu2022learning,zhang2024predictive,wang2024endtoend,huang2026llm} & History of echo-based channel estimates (\gls{rsu}, mode a), \gls{v2i} DL, 30~GHz, near field~\cite{huang2026llm} & \gls{cnn}--\gls{lstm}, attention, \gls{llm} & Synthetic, 3--17~m/s, \Lone{} & Sum rate vs.\ \gls{ekf} and genie bound: 10~dB over a naive predictor~\cite{liu2022learning}, 6\% loss with 20 clutter sources~\cite{wang2024endtoend}, $-8\%$ rate for $+48\%$ sensing accuracy~\cite{huang2026llm} & 2000--6000 training samples, $<5\%$ trainable parameters~\cite{huang2026llm} \\
\rowcolor{lightgray}
Networked tracking~\cite{xu2024isac,wang2024intelligent,yang2025cooperative} & Echoes at several \glspl{rsu} or \glspl{bs} (modes a, c), \gls{v2i} DL, \gls{ofdm}, 26--30~GHz & Kalman fusion, learned allocation & Synthetic, 20~m/s~\cite{yang2025cooperative}, \Lone{} & \gls{sinr} and position error vs.\ independent nodes: $+7$~dB \gls{sinr}~\cite{xu2024isac}, error decreasing with the number of \glspl{bs}~\cite{yang2025cooperative} & Backhaul, fusion center \\
Beam prediction~\cite{demirhan2022radarbeam,zhou2024radar} & 77~GHz \gls{fmcw} radar maps (\gls{bs}, distributed nodes), \gls{v2i} UL, 60~GHz, 64 beams & \gls{cnn}, federated transfer learning & Real, DS6G, \Lthree{} & Top-5 accuracy: 93.5\% vs.\ 63\% for \gls{fft} angle search~\cite{demirhan2022radarbeam}, 93.78\% with 600 samples per node~\cite{zhou2024radar} & Radar per site, 93\% training saved, no calibration \\
\rowcolor{lightgray}
User association, beam prediction~\cite{cazzella2024deep} & \gls{mimo} radar range--angle images (\gls{bs}), \gls{v2i}, urban roads & Modified YOLO detector & Synthetic, RT, \Ltwo{} & Correct association probability $+48.7\%$ from $2\times2$ to $32\times32$ arrays & Detection and beam inference in one network \\
Beam selection~\cite{klautau2019lidar,morais2023position} & \gls{lidar} or \gls{gnss} position (vehicle), \gls{v2i}, \gls{mmwave} & \gls{cnn}, lookup table, nearest neighbors & Synthetic~\cite{klautau2019lidar}, real DS6G~\cite{morais2023position}, \Ltwo{}, \Lthree{} & Throughput ratio 0.97 in \gls{los} and 0.69 in \gls{nlos} with $24\times$ fewer pairs, power loss $<3$~dB with 70\% training saved & UL of position or \gls{lidar} features \\
\rowcolor{lightgray}
Beam prediction, several vehicles~\cite{charan2022vision,charan2025camera,imran2024environment} & Camera and position (\gls{bs}), distributed cameras, \gls{v2i} UL, 60~GHz & ResNet-50, YOLOv7, \gls{lstm} & Real, DS6G, \Lthree{} & 65--80\% top-1 and about 95\% top-5, transmitter identified in $>93\%$~\cite{charan2025camera}, top-3 $>75\%$~\cite{imran2024environment} & Image processing, 64-byte semantics \\
Beam prediction, multimodal fusion~\cite{cui2024sensing,zhang2024integrated} & Camera, \gls{lidar}, radar, position, depth, sub-6~GHz channel (\gls{bs}, \gls{rsu}), \gls{v2i}, 60~GHz or dual band & Transformer and feature fusion networks & Real DS6G~\cite{cui2024sensing}, synthetic ViWi~\cite{zhang2024integrated}, \Ltwo{}, \Lthree{} & 91.59\% top-3 and top-1 $+13$--$20\%$ over single sensors, outage $-17.39\%$ vs.\ radar tracking & Several sensor streams, dual-band \gls{rsu} \\
\midrule
\multicolumn{6}{@{}l}{\cellcolor{ieeelightorange}\textbf{\textsc{B. Channel estimation and prediction}}} \\
Sparse channel estimation~\cite{huang2021mimo,yang2026deep,mundlamuri2023sensing,jiang2023sensing} & Radar angles or scatterer positions (\gls{rsu}, \gls{bs}), \gls{v2i} UL or DL, 6--90~GHz & Subspace, deep unfolding, sparse Bayesian learning & Synthetic, RT~\cite{jiang2023sensing}, up to 90~m/s, \Lone{}, \Ltwo{} & \gls{nmse} vs.\ pilot-only recovery: $-27.15$ instead of $-23.75$~dB at 20~dB~\cite{yang2026deep}, same \gls{nmse} with 50\% of pilots~\cite{jiang2023sensing}, 6.25\% of pilots~\cite{mundlamuri2023sensing} & Radar per site, angle calibration, scatterer association \\
\rowcolor{lightgray}
Estimation, prediction, detection~\cite{yuan2021integrated,yang2024sensing,wang2026sensing,he2025sensing} & Delay--Doppler from echoes or reference signals (modes a, e), \gls{otfs} at 3--4~GHz, \gls{ofdm} with \gls{nr} pilots at 28~GHz & Message passing, robust estimation, \gls{llm} & Synthetic, 3GPP-based and RT channels, \Lone{}, \Ltwo{} & UL guard space and pilots removed (12.5\% of grid)~\cite{yuan2021integrated}, association near 100\% above 5~dB~\cite{yang2024sensing}, prediction \gls{nmse} 0.407 vs.\ 0.515 without sensing~\cite{he2025sensing} & Path association, sensing-error tolerance, \gls{llm} inference \\
Covariance estimation, DL prediction~\cite{xu2021deep,yang2020deep} & Location, speed, scene images, UL channel (\gls{bs}), massive \gls{mimo} DL & Deep networks, four fusion levels & Synthetic, RT, \Ltwo{} & Pilot-free covariance, image input preferable with 2~m position error below 20~dB~\cite{xu2021deep}, fusion above single modalities~\cite{yang2020deep} & Location feedback, image processing \\
\midrule
\multicolumn{6}{@{}l}{\cellcolor{ieeelightorange}\textbf{\textsc{C. Blockage prediction and proactive handover}}} \\
Beam failure recovery, handover~\cite{li2024frame,li2026look} & Echo-based kinematics at the serving \gls{gnb} (mode a), \gls{v2i}, 5G \gls{nr} \gls{mmwave} & Kalman tracking, sensing-based triggering & Synthetic, real road maps, 20~m/s, \Lone{} & Interruption 20 instead of 43~ms vs.\ the measurement event, 75\% fewer pilots, reference signals $-43.24\%$ & New frame, position exchange between \glspl{gnb} \\
\rowcolor{lightgray}
Blockage and handover prediction~\cite{wu2022blockage,demirhan2022radar,alquraan2024enhancing} & In-band received power, 77~GHz radar maps (\gls{bs}, small cells), fixed link, moving blockers, 60~GHz & Recurrent, \gls{cnn}--\gls{lstm}, federated networks & Real, own testbed and DS6G, \Lthree{} & Outdoor accuracy 97\%~\cite{wu2022blockage}, F1 above 90\% one second ahead~\cite{demirhan2022radar}, 94\% successful proactive handovers~\cite{alquraan2024enhancing} & No extra sensor~\cite{wu2022blockage}, radar per site, federated training \\
Blockage prediction and detection~\cite{wu2023proactively,memon2026integrated} & \gls{lidar} point clouds with received power (\gls{bs}), fixed link~\cite{wu2023proactively} or \gls{v2i}~\cite{memon2026integrated}, 60~GHz & \gls{cnn}, dynamic Bayesian network & Real DS6G and campus data, \Lthree{} & Above 95\% within 100~ms and 80\% within 1~s~\cite{wu2023proactively}, detection within 50~ms~\cite{memon2026integrated} & \gls{lidar} per site, point-cloud processing \\
\rowcolor{lightgray}
Blockage and handover prediction~\cite{charan2021vision,al2022intelligent} & Cameras at \glspl{bs} or roadside, beam indices, \gls{mmwave} \gls{v2i}, small cells & Object detection with recurrent layers or regression & Synthetic ViWi, system simulation, \Lone{}, \Ltwo{} & Correct handoff 86.5\% vs.\ 73\% with beams only~\cite{charan2021vision}, connectivity $+40\%$~\cite{al2022intelligent} & Image backhaul and detection, 223~ms chain~\cite{al2022intelligent} \\
\midrule
\multicolumn{6}{@{}l}{\cellcolor{ieeelightorange}\textbf{\textsc{D. Sensing-aware resource allocation}}} \\
Power and beam allocation~\cite{guo2024predictive,shang2026energy,li2025joint} & Vehicle and \gls{rsu} sensing, reflectors for \gls{nlos} (mode a), \gls{v2i} DL, 30~GHz & Geometric programming, spiking \gls{drl}, Pareto search & Synthetic, 10--20~m/s, \Lone{} & Sum rate above equal allocation~\cite{guo2024predictive}, 10.86 vs.\ 9.06~b/s/Hz~\cite{shang2026energy}, lower age of information~\cite{li2025joint} & No pilots or feedback, training energy $\div5.15$~\cite{shang2026energy} \\
\rowcolor{lightgray}
Function scheduling, power split~\cite{hieu2020irdrc,hieu2022transferable,lee2021learning,lee2022intelligent,yang2024dynamic} & Environment state, radar detections, traffic queues (vehicle), \gls{v2v} and \gls{v2i}, \gls{mmwave} & Deep and multi-agent \gls{rl}, graph networks, Lyapunov & Synthetic, abstract radar models, \Lone{} & Miss detection up to $-67\%$~\cite{hieu2022transferable}, lower age of information~\cite{lee2021learning}, tunable balance~\cite{yang2024dynamic} & Online learning per vehicle, control channel~\cite{lee2022intelligent} \\
\bottomrule
\end{tabular}
\end{table*}

\subsection{Channel Estimation and Prediction}
\label{subsec:sac_channel}

Vehicular channels are doubly selective, so pilot-based least-squares and minimum mean square error estimators lose accuracy on highways, while data-aided iterative estimators add latency~\cite{ribouh2020multiple}. Since the pilot density must follow the coherence time and bandwidth, the overhead grows with the Doppler spread, the number of antennas, and the bandwidth. Rel-19 also specifies \gls{csi} prediction, but again only from past \gls{csi}~\cite{3gpp_rp251186_2025}. At \gls{mmwave}, however, the channel consists of a few paths whose delays, Doppler shifts, and angles follow the positions and velocities of vehicles and scatterers, which are precisely what sensing measures. Sensing therefore turns estimation from a search over a large dictionary into the refinement of a known sparse support.

With a co-located radar, the angles of each user are estimated first, so that only the path gains remain to be learned from pilots. Huang~\etal~\cite{huang2021mimo} show that the resulting error varies by only about 5~dB between 0 and 144~km/h, and embedding the angles as priors in a deep-unfolded sparse recovery further lowers the \gls{nmse} by about 3.4~dB~\cite{yang2026deep}. Scatterer positions~\cite{mundlamuri2023sensing} or radar-detected angle--delay--Doppler taps~\cite{jiang2023sensing} likewise cut the pilots to between 6.25\% and 50\% of the original overhead. The \gls{isac} waveform can provide the same priors without a radar. In \gls{otfs}, the \gls{rsu} infers the uplink delays and Doppler shifts from the tracked vehicle states, which removes the uplink guard space and pilots~\cite{yuan2021integrated}, provided that each sensed path is first associated with its transmitter~\cite{yang2024sensing}. For \gls{ofdm}, Wang~\etal~\cite{wang2026sensing} extract delays and Doppler shifts from the 5G \gls{nr} demodulation reference signals of a bistatic link, mode~(e), and build robust correlation matrices whose tolerance factors absorb the sensing errors. Similarly, monostatic echoes of shared scatterers reduce the \gls{csi} prediction error of a link from 0.515 to 0.407~\cite{he2025sensing}. Non-\gls{rf} priors, finally, replace pilots for second-order statistics. The covariance matrix can be predicted from the user location or from scene images, the latter being preferable when the position error reaches 2~m~\cite{xu2021deep}, and the fusion of several modalities improves downlink prediction in massive \gls{mimo}~\cite{yang2020deep}.

\subsection{Blockage Prediction and Proactive Handover}
\label{subsec:sac_blockage}

A \gls{mmwave} \gls{v2i} link relies on a \gls{los} path that a passing truck can interrupt within a fraction of a second. Mobility management in 5G \gls{nr}, however, is reactive. A handover is triggered only after the measured received power satisfies a reporting event for a time-to-trigger, and beam failure is declared only after missed reference signals. In vehicular simulations, this measurement-based handover interrupts the link for about 43~ms~\cite{li2026look}, while a re-access through random access alone takes about 80~ms~\cite{al2022intelligent}.

\gls{isac}-native designs make these procedures proactive by embedding sensing into them. Li~\etal~\cite{li2024frame} let the \gls{gnb} track each vehicle from its downlink echoes during initial access, connected mode, and beam failure recovery, which saves 75\% of the pilots and detects beam failure from the predicted kinematics. The same authors trigger inter-cell handover from the sensed distance or from a predicted manoeuvre, which reduces the interruption time from 43 to 20~ms without measurement reports or beam sweeping~\cite{li2026look}. Other works predict the blockage itself. The received power carries a pre-blockage signature that reveals an approaching blocker with about 97\% accuracy, but only a few hundred milliseconds in advance~\cite{wu2022blockage}. Radar~\cite{demirhan2022radar} and \gls{lidar}~\cite{wu2023proactively} extend this horizon to about one second, with an F1 score above 90\% and an accuracy above 80\%, respectively. Federated learning on radar data predicts both the occurrence and the time of the blockage, with 94\% successful proactive handovers~\cite{alquraan2024enhancing}, and a hierarchical Bayesian model of \gls{lidar} trajectories and received power detects blockages within 50~ms without labels~\cite{memon2026integrated}. Cameras, finally, identify the type and motion of the blocker and trigger the handover beforehand~\cite{charan2021vision,al2022intelligent}, although image transfer, object detection, and random access add up to 223~ms~\cite{al2022intelligent}.

\subsection{Sensing-Aware Resource Allocation}
\label{subsec:sac_resource}

Known vehicle states can also decide how communication resources are distributed, without waiting for channel reports. Several works above already couple tracking with the allocation of power~\cite{liu2020radar}, stage durations~\cite{du2023integrated}, subcarriers~\cite{wang2024intelligent}, or reference signals~\cite{li2024frame}. Dedicated designs fuse vehicle and infrastructure measurements to allocate power under a posterior Cram\'er--Rao bound constraint~\cite{guo2024predictive}, select beams and powers from the sensing state alone with spiking \gls{drl} that cuts the training energy by a factor of 5.15~\cite{shang2026energy}, or extend power allocation to \gls{nlos} links through virtual users behind reflectors~\cite{li2025joint}. A second line of work splits the resources of a vehicle between the two functions, which corresponds to the trade-off of \cref{subsec:tradeoff}. Here, \gls{drl} agents choose between radar and communication modes in each slot~\cite{hieu2020irdrc,hieu2022transferable}, multi-agent policies schedule time sharing to minimize the age of information~\cite{lee2021learning,lee2022intelligent}, and Lyapunov optimization splits the onboard power between links and sensing beams~\cite{yang2024dynamic}. In the first line, sensing is an input that replaces feedback, whereas in the second it is a competing service.

\subsection{Lessons Learned}
\label{subsec:sac_lessons}

First, \cref{tab:sac_comparison} reveals a clear maturity gap, since all \gls{isac}-native schemes remain at levels L1 or L2, real data are limited to dedicated radars and non-\gls{rf} sensors, and no work reaches a real-time prototype. Most real-data studies, moreover, share one dataset collected at 60~GHz at a few urban sites, often with a fixed link crossed by moving blockers~\cite{alkhateeb2023deepsense,wu2022blockage}, and since this dataset records beam powers rather than full channel matrices, sensing-aided channel estimation has no real benchmark at all. The reported gains are therefore not comparable across rows, and classification metrics such as top-$k$ accuracy overstate the benefit unless they are linked to received power or handover success~\cite{morais2023position,alquraan2024enhancing}.

Second, sensing pays off only under specific conditions. It helps beam tracking only above about 13~m/s, a communication-only tracker performing better at 10~m/s~\cite{du2023integrated}, and serves handover only when its prediction horizon exceeds the delays of sensing, inference, and execution~\cite{al2022intelligent}. Since its accuracy grows with the array size and the bandwidth~\cite{yuan2021bayesian,cazzella2024deep,wang2026sensing}, the large virtual apertures and bandwidths required by vehicular sensing also make the side information precise, which makes beam management a natural first application of vehicular \gls{isac}. Several problems, however, recur across tasks. Sensed targets must be associated with communication users~\cite{cazzella2024deep,yang2024sensing}, and \gls{nlos} links remain the weak point, as \gls{lidar}-aided beam selection keeps only 69\% of the throughput without \gls{los}~\cite{klautau2019lidar}. Furthermore, generalization to unseen sites depends on pre-processing as much as on the learning model, removing static point clusters alone improving the accuracy at unseen sites by up to 40\%~\cite{wu2023proactively}, while sensing reduces rather than removes the pilots, because it provides the channel support but not the path gains~\cite{jiang2023sensing,mundlamuri2023sensing}. Finally, learned schedulers act on coarse radar or communication modes~\cite{hieu2022transferable,lee2021learning}, whereas the quantities that decide sensing quality, such as the subcarriers devoted to sensing in our framework, still have to be controlled on a standard resource grid.

\section{Learning-Based Advances in Communication-Aided Sensing} 
\label{Comm-aidedSensing}
Conversely, communication can assist sensing, which matters equally for \glspl{cav} since the cellular network offers dense infrastructure and computing resources that onboard sensors lack~\cite{xie2023collaborative}. Its signals illuminate the targets, its \glspl{bs}, \glspl{rsu}, and vehicles form a distributed sensor~\cite{meng2025cooperative}, and its links deliver the sensing results, which couples the sensing distortion with the achievable rate~\cite{dong2025communication}. Since network-level \gls{isac} has already been reviewed in general terms~\cite{xie2023collaborative,meng2025cooperative}, we focus here on vehicular scenarios and learning-based methods, whose main results are compared in \cref{tab:cas_comparison}.

\begin{table*}[!t]
\centering
\caption{Comparison of communication-aided sensing works, grouped by approach. Results as reported by each work under different data and baselines, hence not directly comparable. Modes as in \cref{fig:isac_modes}, DL/UL: downlink/uplink, RT: ray tracing, CSI-RS/DMRS: channel state information/demodulation reference signals, SER: symbol error rate. Readiness: \Lone{}~model-based simulation, \Ltwo{}~ray-tracing or synthetic data, \Lthree{}~offline real-world data, \Lfour{}~real-time prototype.}
\label{tab:cas_comparison}
\fontsize{6pt}{7pt}\selectfont
\setlength{\tabcolsep}{1.6pt}
\renewcommand{\arraystretch}{1.0}
\setlength{\extrarowheight}{0pt}
\begin{tabular}{@{} >{\raggedright\arraybackslash}p{1.9cm} >{\raggedright\arraybackslash}p{3.32cm} >{\raggedright\arraybackslash}p{2.6cm} >{\raggedright\arraybackslash}p{1.75cm} >{\raggedright\arraybackslash}p{5.25cm} >{\raggedright\arraybackslash}p{2.78cm} @{}}
\toprule
\rowcolor{headerblue}
\textcolor{white}{\textbf{Task (refs.)}} & \textcolor{white}{\textbf{Sensing signal (node), link}} & \textcolor{white}{\textbf{Method}} & \textcolor{white}{\textbf{Data, readiness}} & \textcolor{white}{\textbf{Metric and reported result}} & \textcolor{white}{\textbf{Overhead / complexity}} \\
\midrule
\multicolumn{6}{@{}l}{\cellcolor{ieeelightwine}\textbf{\textsc{A. Sensing with communication signals}}} \\
Vehicle detection, delay and Doppler~\cite{nataraja2025integrated} & 5G \gls{nr} CSI-RS and DMRS (\gls{bs} to \gls{ue}, mode e), DL, 5.9~GHz, 15~MHz & Reference-signal combination, successive interference cancellation & Real, passing cars, \Lthree{} & Unambiguous Doppler raised from 250~Hz to about 1~kHz by combining CSI-RS and DMRS & Irregular sampling, precoder-dependent combination \\
\rowcolor{lightgray}
Ranging with data payload~\cite{liu2026sensing} & Random \gls{ofdm} data symbols (monostatic), generic link & Capacity--distortion and auto-correlation analysis & Analytical, \Lone{} & Lowest average ranging sidelobe for \gls{ofdm} with sub-Gaussian constellations, Gaussian vs.\ constant-modulus trade-off & Constellation shaping, coherent integration \\
Multi-target detection under impairments~\cite{mateosramos2025model} & \gls{ofdm} echoes, impaired array (\gls{bs}, mode a), multi-antenna DL & Differentiable matching pursuit, end-to-end learning & Simulation, \Lone{} & Higher detection probability and lower SER than the model-based baseline, lowest complexity with impairment learning & Training with known targets \\
\rowcolor{lightgray}
Waveform classification~\cite{huynh2024improved} & Radar and communication waveforms (receiver), shared band & Time--frequency images, attention \gls{cnn} & Synthetic, 12 waveforms, \Ltwo{} & Accuracy 89.87\% & Depthwise convolutions \\
\midrule
\multicolumn{6}{@{}l}{\cellcolor{ieeelightwine}\textbf{\textsc{B. Localization from communication signals}}} \\
Direct and assisted AI/ML positioning~\cite{3gpp_tr38843_2025} & Impulse response or power delay profile of reference signals (\gls{ue}, \gls{gnb}, or server), DL and UL & One-sided models, mixed datasets, fine-tuning & Synthetic, indoor factory, \Ltwo{} & Below 1~m at the 90th percentile vs.\ above 15~m for conventional methods & Training data collection, measurement reporting \\
\rowcolor{lightgray}
Single-\gls{bs} positioning and mapping~\cite{ge2024experimental} & Beam-swept CSI-RS (\gls{bs} to \gls{ue}, mode e), DL, 27.2~GHz, 400~MHz & Beam-sweep estimation, \gls{bs} calibration, geometric positioning & Real, test vehicle, \Lthree{} & 94.8\% below 10~m with known height, 1.71~m at the 90th percentile only with synthetic ranging & 136 \gls{bs} beams per sweep, clock drift \\
Sidelink positioning~\cite{ge2024v2x} & \gls{ofdm} pilots, round-trip time (\gls{rsu} and vehicle), sidelink, 5.9~GHz, 20~MHz & Tensor decomposition, high-resolution estimation & RT, urban and highway, \Ltwo{} & Sub-meter at 93.5\% of urban positions, 65\% below 3~m on a straight highway & Two-way exchange cancels clock offset \\
\rowcolor{lightgray}
Joint detection, positioning, imaging~\cite{tong2025integrated} & Uplink access signals (50 \glspl{bs}, central server), UL, 30~GHz & Pixel-based bilinear compressed sensing & Simulation, \Lone{} & Higher detection rate and lower SER than direct message passing & Phase-level synchronization, iterative cost \\
Learned fingerprinting and foundation model~\cite{butt2021ml,pan2026large} & Reported synchronization beam power (\gls{ue} to \gls{gnb}), DL, \gls{mmwave}~\cite{butt2021ml}, \gls{csi} at the \gls{bs} with 32 antennas and 128 subcarriers, one or several \glspl{bs}~\cite{pan2026large} & Deep neural network, cell-specific training~\cite{butt2021ml}, self-supervised pretraining, light decoders~\cite{pan2026large} & RT, urban~\cite{butt2021ml}, cross-dataset~\cite{pan2026large}, \Ltwo{} & Mean error 1.4~m with three serving and two neighbor beams~\cite{butt2021ml}, median 0.67~m, 81.8\% below \gls{omp}, 2.21~m with 2000 labels~\cite{pan2026large} & Little feedback, dense labels~\cite{butt2021ml}, 5.9~M pretraining samples, 2.5~ms inference~\cite{pan2026large} \\
\rowcolor{lightgray}
Label-free positioning by channel charting~\cite{taner2025channel,mateosramos2026positioning} & UL \gls{csi} at distributed access points, UL, sub-6~GHz & Bilateration and \gls{los} losses, digital-twin features & RT, indoor measurements, \Ltwo{}, \Lthree{} indoor & Matches a 400-label baseline~\cite{taner2025channel}, 29\% lower relative distance error~\cite{mateosramos2026positioning} & No labels, known access points or twin \\
\gls{gps} denoising, radio--vision localization~\cite{charan2024pixel,zheng2025multimodal} & Beam index and camera (\gls{bs})~\cite{charan2024pixel}, \gls{csi} and camera images (\gls{rsu})~\cite{zheng2025multimodal}, UL, 60~GHz & Object detection, feed-forward~\cite{charan2024pixel} or contrastive multimodal regression~\cite{zheng2025multimodal} & Real, added position errors, \Lthree{}~\cite{charan2024pixel}, RT twin, \Ltwo{}~\cite{zheng2025multimodal} & Sub-meter error, better than a lookup table for large errors~\cite{charan2024pixel}, mean 0.55~m vs.\ 5.74~m with \gls{csi} only~\cite{zheng2025multimodal} & Camera and beam sweep, 11.3~M parameters and 1.82~GFLOPs~\cite{zheng2025multimodal} \\
\midrule
\multicolumn{6}{@{}l}{\cellcolor{ieeelightwine}\textbf{\textsc{C. Networked and cooperative sensing}}} \\
Network localization and rate~\cite{meng2025scaling} & Echoes at clustered \glspl{bs} (central unit), coordinated DL, backhaul & Stochastic geometry, cluster sizing & Analytical, \Lone{} & Bound scales with $\ln^2 N$, rate up to 300\% above time sharing & Backhaul limits cluster size \\
\rowcolor{lightgray}
Multi-\gls{bs} location, velocity, and vehicle tracking~\cite{wei2024symbol,xu2026rate} & Demodulated own-echo symbols (fiber-linked \glspl{bs})~\cite{wei2024symbol}, echoes at several \glspl{bs} (cloud processing) with rate splitting~\cite{xu2026rate}, DL & Symbol-level fusion~\cite{wei2024symbol}, multiple-model filtering, track fusion~\cite{xu2026rate} & Simulation, turning vehicles~\cite{xu2026rate}, \Lone{} & 40\% and 72\% better range and velocity than one \gls{bs} at $-5$~dB~\cite{wei2024symbol}, lower location error and higher rate than independent tracking~\cite{xu2026rate} & $\pm$65~ns timing, symbol exchange~\cite{wei2024symbol}, perfect time synchronization assumed~\cite{xu2026rate} \\
Networked detection under clutter~\cite{xie2023networked} & Echoes at sensing nodes, \gls{mmwave} DL & Node selection, unfolded estimator & Simulation, \Lone{} & 94.35\% vs.\ 2.65\% detection with 30 clutter samples & Partial sampling reduces forwarded data \\
\rowcolor{lightgray}
Networked drone positioning~\cite{liu2026cooperative} & 4.9~GHz active antenna units (2, 3, and 13 sites, mode c), DL & Air-interface calibration, multistatic fusion & Real field trial, UAVs, \Lfour{} & 6.41~m at 95\% for two sites, 14~m with 3\% false alarms for 13 sites & 192-element arrays, site calibration \\
Cooperative perception over \gls{v2v}~\cite{liu2023cooperative} & \gls{lidar} features (vehicles), \gls{v2v}, Rician fading & Fusion-stage comparison, autoencoder & Synthetic dataset, \Ltwo{} & Intermediate fusion above 76\% precision under fading, 64 times compression for 5\% loss & Raw data needs large bandwidth \\
\midrule
\multicolumn{6}{@{}l}{\cellcolor{ieeelightwine}\textbf{\textsc{D. Environment reconstruction and mapping}}} \\
Radio SLAM~\cite{kim2022pmbm,rastorguevafoi2024millimeter} & Beam-swept pilots (\gls{bs} to \gls{ue}, mode e), DL, \gls{mmwave} and 60~GHz & Multi-Bernoulli filters, snapshot SLAM & Simulated vehicular, \Lone{}~\cite{kim2022pmbm}, real indoor, \Lthree{}~\cite{rastorguevafoi2024millimeter} & 1.4~s vs.\ 4.7~min per step~\cite{kim2022pmbm}, benchmark accuracy at 1\% of its complexity~\cite{rastorguevafoi2024millimeter} & Data association, map not scored \\
\rowcolor{lightgray}
Extended landmark mapping~\cite{ge2025pilot} & UL pilots at four \glspl{bs} (vehicles), UL, 27.2~GHz, 400~MHz & Clustering, obstruction-based outlier removal & RT, \Ltwo{} & 0.21~m positioning, 43.1\% of reflection points removed & Fusion center \\
Street and 4D reconstruction~\cite{song2025deep,lu2024deep} & Wideband channel (vehicle-mounted sounder), 28~GHz, 1~GHz~\cite{song2025deep}, UL and DL echoes (\glspl{bs}, \glspl{ue}), \gls{mmwave}~\cite{lu2024deep} & Three-stage network on paths~\cite{song2025deep}, detection, densification, multi-view fusion~\cite{lu2024deep} & Real, \gls{lidar} labels, \Lthree{}~\cite{song2025deep}, synthetic, \Ltwo{}~\cite{lu2024deep} & Chamfer distance 0.29 and F-score 0.87 at 0.5~m~\cite{song2025deep}, Chamfer distance 0.191 vs.\ 0.517 with direct fusion~\cite{lu2024deep} & 0.53~GFLOPs and 0.9~ms~\cite{song2025deep}, multi-node data exchange~\cite{lu2024deep} \\
\rowcolor{lightgray}
Learning scene materials~\cite{hoydis2024learning} & Measured \gls{csi} at distributed arrays, 3.4~GHz, 50~MHz & Differentiable ray tracing, neural materials & Real indoor measurements, \Lthree{} & Median power error 0.80~dB vs.\ 2.87~dB with standard materials & Hours of path tracing, poor extrapolation \\
\bottomrule
\end{tabular}
\end{table*}

\subsection{Sensing with Communication Signals}
\label{subsec:cas_signals}

In 5G \gls{nr}, the reference signals usable for sensing occupy only about 10--15\% of the resources, and their placement follows communication needs~\cite{liu2026sensing}. In mode~(e) of \cref{fig:isac_modes}, Nataraja~\etal~\cite{nataraja2025integrated} showed that channel state reference signals repeated every four slots alias the Doppler every 250~Hz, below the Doppler of fast vehicles. Adding irregular demodulation reference signals pushes the ambiguity to about 1~kHz, but it requires successive interference cancellation instead of a Fourier transform, and differently precoded signals cannot be combined. Their 5.9~GHz measurements also showed that only the synchronization signals are always transmitted, with too narrow a bandwidth for useful ranging.

The data payload offers far more resources, but its randomness degrades the sensing. For practical sub-Gaussian constellations, \gls{ofdm} nevertheless achieves the lowest ranging sidelobe among orthogonal modulations~\cite{liu2026sensing}, which supports it as the waveform of communication-centric \gls{isac}, although higher-order modulation raises this sidelobe.

Both signal types are usually processed under ideal hardware, yet residual array impairments create spurious lobes that mask nearby targets. Mateos-Ramos~\etal~\cite{mateosramos2025model} therefore make orthogonal matching pursuit differentiable and learn the impairments end to end by minimizing the generalized optimal subpattern assignment metric, which also drives the allocation of our framework, and obtain the best detection and symbol error rate at the lowest complexity. At the spectrum level, deep networks classify twelve coexisting radar and communication waveforms with 89.87\% accuracy on synthetic data~\cite{huynh2024improved}.

\subsection{Localization from Communication Signals}
\label{subsec:cas_localization}

3GPP Release~18 targets horizontal errors of 1.5~m for lane-level and 0.5~m for sub-meter positioning at the 90th percentile, and freeway lateral control calls for 0.24~m~\cite{saleh2026vehicular}, which \gls{gnss} rarely meets in urban canyons. Since vehicular and AI-driven positioning have been surveyed in depth~\cite{saleh2026vehicular,pan2026ai}, we examine what learning adds to the network's own measurements. In the 3GPP study, AI/ML positioning reaches below 1~m in a cluttered indoor factory, against more than 15~m for conventional methods, while generalization, data collection, and label errors remain open~\cite{3gpp_tr38843_2025,3gpp_rp251186_2025}.

Model-based vehicular studies show why. With a single commercial 27.2~GHz \gls{bs} sweeping 136 beams in mode~(e), Ge~\etal~\cite{ge2024experimental} kept the angle-based error of a test vehicle below 10~m in 94.8\% of the cases, but the clock drift of the \gls{ue} left a 9.8~m ranging error, and 1.71~m at the 90th percentile required synthetic ranging. On the sidelink, the round-trip-time protocol cancels this offset and reaches sub-meter accuracy at 93.5\% of urban positions in 5.9~GHz ray-tracing, yet only 65\% of a straight highway trajectory stays within 3~m~\cite{ge2024v2x}. Joint symbol detection, vehicle positioning, and imaging from the uplink of 50 \glspl{bs} further assumes phase-level synchronization~\cite{tong2025integrated}.

Learning maps measurements directly to positions. Fingerprinting the beam powers that the \gls{ue} already reports gives a 1.4~m mean error in a ray-traced street~\cite{butt2021ml}, but needs dense labels that age with the environment. Self-supervised pretraining on about 5.9 million unlabeled channels reduces this dependence, with a single-\gls{bs} median error of 0.67~m, 81.8\% below \gls{omp}, 2.21~m with only 2000 labels, and 2.5~ms inference instead of 63--140~ms~\cite{pan2026large}. Channel charting removes the labels altogether. Anchored by known access-point positions and \gls{los} bounding boxes, it matches a 400-label baseline over an 83~m by 122~m urban area~\cite{taner2025channel}, and a digital twin lowers its relative distance error by a further 29\%~\cite{mateosramos2026positioning}.

Vision resolves the remaining radio ambiguities. Identifying the transmitter in camera images through its 60~GHz beam index denoises its \gls{gps} position to sub-meter accuracy on real DeepSense~6G sequences with added errors~\cite{charan2024pixel}, and contrastive \gls{csi}--image fusion lowers the mean error to 0.55~m against 5.74~m with \gls{csi} only, at 1.82 instead of 0.0081~GFLOPs~\cite{zheng2025multimodal}. Learning thus outperforms model-based baselines wherever both are compared, yet all learned results rely on ray-tracing, indoor, or perturbed data.

\subsection{Networked and Cooperative Sensing}
\label{subsec:cas_networked}

With $N$ cooperating nodes, up to $N^2$ transmitter--receiver pairs become available~\cite{thomae2026distributed}, but path loss limits the average localization gain to a $\ln^2 N$ scaling and the backhaul bounds the cluster size, whereas an optimized cluster raises the user rate by up to 300\% over time sharing~\cite{meng2025scaling}. Cooperation ranges from interference coordination without synchronization, through non-coherent symbol-level or coherent phase-level fusion, to centralized fusion, each level raising the gain together with the overhead and the synchronization demand~\cite{han2025network}.

Synchronization therefore decides which fusion is feasible. The $\pm$130~ns alignment of 5G infrastructure suffices to merge detections~\cite{thomae2026distributed}, yet 65~ns already causes about 20~m of bistatic ranging error~\cite{liu2026cooperative}. Wei~\etal~\cite{wei2024symbol} let each \gls{bs} range its own echoes and fuse demodulated symbols, which needs $\pm$65~ns instead of the 0.28~ns of coherent fusion over 100~MHz, and improve range and velocity accuracy by 40\% and 72\% over a single \gls{bs}. With a \gls{ue} or an unsynchronized transmitter, timing and frequency offsets add a time-varying random phase, whose remedies are rarely validated with several moving targets~\cite{wu2024sensing}. Cooperative vehicle tracking over a cloud radio access network likewise loses much of its gain under imperfect synchronization or \gls{csi}~\cite{xu2026rate}.

Field results confirm both the gain and the burden. After over-the-air site calibration, a 4.9~GHz trial located a drone with 6.41~m error at 95\% confidence from two sites 800~m apart in mode~(c), and with 14~m accuracy and 3\% false alarms from 13 urban sites~\cite{liu2026cooperative}. The targets, however, were \glspl{uav}, and learning appears only as a future direction. In networked sensing, learning so far serves components. Xie~\etal~\cite{xie2023networked} select sensing nodes because detection is not monotonic in their number, and their unfolded expectation-maximization network estimates the clutter from 30 samples with 94.35\% detection probability, against 2.65\% for the sample covariance.

When vehicles share their perception, the V2V link becomes the bottleneck, since DSRC offers less than 10~Mb/s and C-V2X latencies reach about 100~ms~\cite{huang2025vehicle}. Intermediate feature fusion keeps above 76\% average precision under fading but collapses to about 10\% when path loss lowers the \gls{snr} to $-10$~dB, while a learned autoencoder compresses the features 64 times for about 5\% of precision~\cite{liu2023cooperative}. The 5GAA intersection use case combines both directions, as \glspl{rsu} and connected vehicles sense unconnected ones and warn the vehicle at risk~\cite{5gaa2025isac}.

\subsection{Environment Reconstruction and Mapping}
\label{subsec:cas_mapping}

Every resolved non-\gls{los} path locates a reflector, so the estimated multipath also describes the environment. Radio simultaneous localization and mapping (SLAM) estimates sparse landmarks, learned reconstruction recovers dense point clouds, and learned environment models calibrate a digital twin, while multi-bounce paths, calibration, and standardization remain open~\cite{ge2025sensing}.

Radio SLAM is mature but expensive. Poisson multi-Bernoulli filters for mmWave vehicles resist missed detections and false alarms, but need 4.7~minutes per time step, or 1.4~s with a less accurate marginalized version~\cite{kim2022pmbm}. Extracting angles from beam power reports by singular value decomposition, without the beam patterns, matches a filtering benchmark at two orders of magnitude lower complexity, although indoors~\cite{rastorguevafoi2024millimeter}. Vehicular maps also remain sparse and noisy. Single-\gls{bs} landmarks reduced the positioning error only from 4.86 to 3.98~m~\cite{ge2024experimental}, and in a ray-traced junction only 379 of 870 reflection points fell within 2~m of a facade~\cite{ge2025pilot}.

Learning densifies these maps. From a car carrying a 28~GHz sounder, a \gls{lidar}, and a camera, Song~\etal~\cite{song2025deep} trained a three-stage network that classifies the scene, locates the dominant objects, and generates the point cloud. The map accumulated along the route reaches a Chamfer distance of 0.29 and an F-score of 0.87 at 0.5~m without ghost targets, in 0.9~ms, although the sounder ignores commercial impairments and the transfer to new streets is untested. Multi-view fusion of uplink and downlink echoes lowers the Chamfer distance from 0.517 to 0.191, on synthetic scenes~\cite{lu2024deep}.

Learned environment models make these measurements reusable. Training the materials of a differentiable ray tracer like network weights reduces the median power error on indoor measurements from 2.87 to 0.80~dB, but generalizes poorly where no measurements exist~\cite{hoydis2024learning}. Such twins can build a channel knowledge map, a location-tagged database of channel properties whose main open problem is the dynamic environment~\cite{zeng2024tutorial}.

\subsection{Lessons Learned}
\label{subsec:cas_lessons}

The works compared in \cref{tab:cas_comparison} show that the bottleneck lies in the physical layer rather than in the algorithms. Every measured campaign was limited by synchronization or calibration, from the 9.8~m ranging error caused by clock drift~\cite{ge2024experimental} to the site calibration required by the field trial of~\cite{liu2026cooperative}. A configurable sensing subset, as in our framework, is therefore preferable to reference signals alone, and learning helps most when it absorbs these non-idealities explicitly, as impairment learning~\cite{mateosramos2025model} and twin calibration~\cite{hoydis2024learning} do. Learning is also moving from labeled fingerprints to self-supervision, channel charting, and digital twins, which reduces or removes the need for labels~\cite{pan2026large,taner2025channel}. The readiness column, however, reveals a validation gap, since the only real-time result concerns \glspl{uav}~\cite{liu2026cooperative}, whereas the vehicular measurements are model-based~\cite{ge2024experimental}, sounder-based~\cite{song2025deep}, or synthetically perturbed~\cite{charan2024pixel}, so shared datasets of measured vehicular \gls{csi} with ground truth are a prerequisite for fair comparison.

Finally, the network cannot fuse more than its links carry. The backhaul bounds the cluster size~\cite{meng2025scaling}, the \gls{v2v} channel decides which fusion stage survives~\cite{liu2023cooperative}, and vehicles are both the sensors and the moving content of their maps~\cite{zeng2024tutorial}. Yet no reviewed work learns jointly where to sense, which nodes to fuse, and what to transmit under the rate--distortion coupling of~\cite{dong2025communication}, so extending sensing--communication resource allocation from a single \gls{bs} to a cooperative cluster with online map updates remains a natural step toward closing this loop.

\section{Datasets, Simulation Platforms, and Real-World Deployments for \gls{cav}-\gls{isac} Systems} 
\label{DatasetsSimulators}
\begin{figure*}[!t]
\centering
\includegraphics[width=\textwidth]{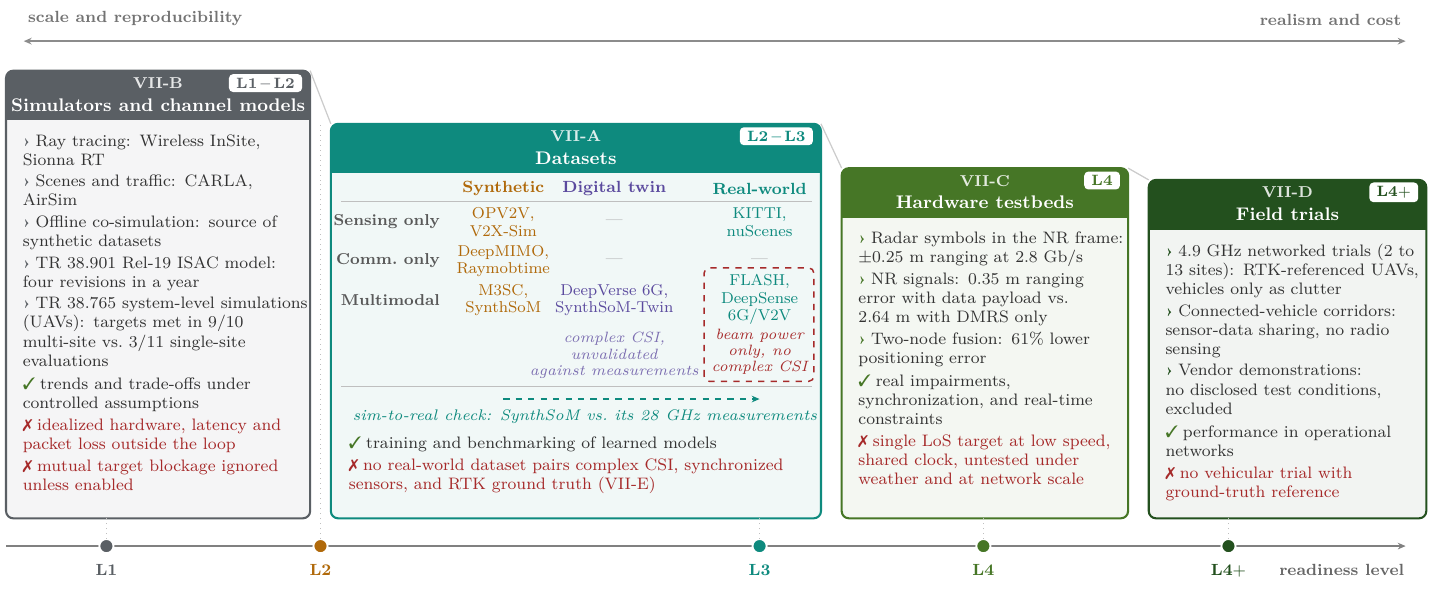}
\caption{Validation hierarchy of vehicular \gls{isac}, ordered by readiness level (L4$+$: operational networks). Card height decreases as evidence becomes scarcer, \ding{51}~marks what each level can establish and \ding{55}~its main gap. The dataset grid crosses data origin with content, using examples from \cref{tab:ds_comparison}.}
\label{fig:validation_hierarchy}
\end{figure*}

The last lesson of the previous section pointed to a validation gap, since few results on communication-aided sensing have been confirmed on measured vehicular channels with ground truth. This section therefore examines the evidence on which the reviewed methods rest, following the validation hierarchy of \cref{fig:validation_hierarchy}, which leads from simulators and datasets to hardware testbeds and field trials. This hierarchy matches the readiness levels of \cref{tab:sac_comparison,tab:cas_comparison}, as analytical models and simulators support levels~L1 and~L2, datasets supply the synthetic and measured data of levels~L2 and~L3, testbeds provide the real-time prototypes of level~L4, and field trials carry such prototypes into operational networks. Because the strength of the evidence differs across these stages, we separate peer-reviewed results from vendor-reported figures and state the exact status of each standards document.

\subsection{Multimodal Datasets}
\label{subsec:ds_datasets}
 
Learning-based \gls{isac} needs data in which the radio channel and the scene that shapes it are recorded together, and existing datasets can be classified along two complementary axes~\cite{cheng2024intelligent}. By origin, \emph{real-world datasets} are measured with instrumented vehicles and infrastructure, which makes them faithful but costly and limited in scenarios. \emph{Synthetic datasets} instead couple ray tracing with 3D rendering engines, which makes them cheap and scalable at the price of a gap to reality, and \emph{digital-twin datasets} aim to close this gap through a virtual replica that is calibrated with, and kept synchronized to, measurements of the physical scene~\cite{khan2022digital}. By content, \emph{sensing-only datasets} provide \gls{rf} or non-\gls{rf} perception data, \emph{communication-only datasets} provide wireless channels in one or several bands, and \emph{multimodal datasets} align both. The dataset grid of \cref{fig:validation_hierarchy} summarizes this taxonomy, and \cref{tab:ds_comparison} applies it to representative vehicular datasets as follows:
 
\begin{itemize}
    \item \emph{Sensing-only datasets} come from autonomous driving and contain no communication data. Their \emph{non-\gls{rf} sensing} part, made of cameras, \gls{lidar}, and \gls{gnss}/\gls{imu} units, is common to all of them, from the daytime-only KITTI~\cite{geiger2013vision} to the simulated OPV2V~\cite{xu2022opv2v} and V2X-Sim~\cite{li2022v2x}. The latter two extend the setting to cooperative perception among vehicles and \glspl{rsu}, but they treat the exchange as ideal, OPV2V for instance as a lossless 70~m broadcast. \emph{\gls{rf} sensing}, by contrast, remains rare. Among these sensing-only datasets, only nuScenes~\cite{caesar2020nuscenes} adds radar, together with rain and night, and it provides sparse radar point clouds rather than raw signals. These collections thus serve the perception and fusion side of \gls{isac}, but not its radio side.
    \item \emph{Communication-only datasets} take the opposite view. DeepMIMO~\cite{alkhateeb2019deepmimo} derives channels from ray tracing and lets the user set the arrays, subcarriers, and number of paths, so that a scenario and a parameter set fully define the data, although its users are static. Klautau~\etal~\cite{klautau20185g} add vehicular dynamics in Raymobtime by coupling the SUMO traffic simulator with ray tracing, and the resulting data later gained camera and \gls{lidar} streams~\cite{salehi2022deep}. The authors nevertheless stress that simulated data complement rather than replace measurements.
    \item \emph{Multimodal datasets} align both kinds of data, as \gls{isac} requires. Among the synthetic ones, LiDAR-COM~\cite{klautau2019lidar} lowers the error of \gls{los} detection from 24\% with a geometric rule to 10\% with deep learning on \gls{lidar} scans, while ViWi~\cite{alrabeiah2020viwi} adds RGB and depth images over a single street. M3SC~\cite{cheng2023m} and its open successor SynthSoM~\cite{cheng2025synthsom} go further, as they combine AirSim, the WaveFarer radar simulator, and Wireless InSite to render raw radar signals, \gls{lidar}, and camera data with sub-6~GHz and \gls{mmwave} channels under rain and snow, M3SC also covering night. Among the measured ones, fusing \gls{lidar}, camera, and \gls{gnss} data in the FLASH study~\cite{salehi2022deep} shortens the beam selection by 95--96\% compared with exhaustive sweeping, DeepSense~6G~\cite{alkhateeb2023deepsense} scales this approach to more than one million samples that include raw radar data, and DeepSense-V2V~\cite{morais2025deepsense} extends it to \gls{v2v} links at highway speed.
\end{itemize}
 
Two gaps emerge from \cref{tab:ds_comparison}. First, the measured multimodal datasets record beam or sector power rather than complex \gls{csi}. They therefore suit the beam prediction and blockage tasks of \cref{Sensing-aidedComm} but not communication-aided sensing, which explains why most entries of \cref{tab:cas_comparison} remain at levels L1 and L2. Second, digital-twin datasets such as DeepVerse~6G and SynthSoM-Twin have only recently emerged, and their agreement with measurements remains largely unquantified. The closest validated step is the check of SynthSoM against a 28~GHz campaign, in which a model trained on synthetic data predicts the path loss with 89.28\% accuracy against 90.35\% when trained on measurements, although this check covers the large-scale fading only.

\subsection{Simulation Platforms and Channel Models}
\label{subsec:ds_simulators}
 
Simulation platforms generate such data on demand and fall into three classes. Radio simulators model propagation, and the Wireless InSite ray tracer underlies most synthetic datasets of \cref{tab:ds_comparison}, whereas differentiable ray tracers such as Sionna RT learn the scene materials from measurements~\cite{hoydis2024learning}. Environment simulators such as CARLA, AirSim, and Unreal Engine render cameras, \gls{lidar}, and radar under controllable traffic and weather. Co-simulation couples the two classes, as in the tool chains of Raymobtime and SynthSoM or in OPV2V, which joins CARLA with the OpenCDA automation stack~\cite{xu2022opv2v}. This coupling, however, usually stops at offline data generation, so that the latency and losses of the links that carry shared data are rarely simulated in the loop.
 
Standardized channel models supply the common reference that scene-specific ray tracing lacks. The Release~19 sensing extension of TR~38.901 outlined in \cref{subsec:std_landscape} defines an automotive scenario in which passenger cars, trucks, and buses on highway and urban-grid layouts are sensed by base stations, other vehicles, or roadside units. Each vehicle is represented by one or five scattering points with a mean monostatic \gls{rcs} of 11.25~dBsm, and the calibration fixes target speeds of 140~km/h on the highway and 60~km/h in the urban grid~\cite{3gpp_tr38901_v19}. The model is stochastic by design, since RAN1 preferred extending the stochastic model over map-based or ray-tracing alternatives~\cite{etsi_gr_isc002_2025}. Spatial consistency, moving scatterers, and blockage by targets remain optional components flagged as computationally more expensive. Without target blockage, a path that interacts with more than one target is not modeled at all, which understates the mutual shadowing of vehicles in dense traffic~\cite{3gpp_tr38901_v19}. The model is also still maturing, as it was revised four times within a year, and ETSI GR~ISC~002 lists nine gaps of the earlier model before proposing segmented \gls{rcs}, micro-Doppler, and calibrated rain-attenuation models to close them~\cite{etsi_gr_isc002_2025}.
 
System-level simulations built on this model already inform standardization. In the Release~20 study, which targets \glspl{uav}, combining the measurements of several sites met all objectives in nine of ten contributing sources, against three of eleven with a single site, whereas reporting raw channel data was rejected because of the load it would place on the transport link of each site~\cite{3gpp_tr38765_2026}. Both findings favor networked sensing with compressed reports, although neither concerns road users. The reach of such results, however, remains bounded by the modeling choices behind them. Du~\etal~\cite{du2025toward} show on ray-traced urban scenes that sensing-assisted 5G \gls{nr} beam tracking raises the throughput over a communication-only baseline, but they assume point targets and straight roads and leave extended targets, multi-target association, and complex road geometry to future work. Most simulators also omit the hardware impairments that limit practical systems, such as phase noise, I/Q imbalance, and self-interference leakage. A simulation result is therefore only as general as its channel, target, and impairment models, and hardware testbeds are needed to expose what these models leave out.

\begin{table*}[!t]
\centering
\caption{Representative vehicular \gls{isac} datasets. \DSfull~provided, \DSpart~partial (beam or sector power instead of complex \gls{csi}, processed radar data, stereo images without depth maps, or modalities added in later releases), \DSno~not provided.}
\label{tab:ds_comparison}
\fontsize{6pt}{7pt}\selectfont
\setlength{\tabcolsep}{1.6pt}
\renewcommand{\arraystretch}{1.12}
\setlength{\extrarowheight}{0pt}
\begin{tabular}{@{} >{\raggedright\arraybackslash}p{2.51cm} >{\centering\arraybackslash}p{1.42cm} >{\centering\arraybackslash}p{1.20cm} >{\centering\arraybackslash}p{1.05cm} >{\centering\arraybackslash}p{1.30cm} >{\centering\arraybackslash}p{1.20cm} >{\centering\arraybackslash}p{0.75cm} >{\centering\arraybackslash}p{0.85cm} >{\centering\arraybackslash}p{0.95cm} >{\centering\arraybackslash}p{1.55cm} >{\centering\arraybackslash}p{0.72cm} >{\centering\arraybackslash}p{0.78cm} >{\centering\arraybackslash}p{0.78cm} >{\raggedright\arraybackslash}p{1.58cm} @{}}
\toprule
\rowcolor{headerblue}
 & \multicolumn{3}{c}{\textcolor{white}{\textbf{\gls{rf} Communication}}} & \multicolumn{6}{c}{\textcolor{white}{\textbf{Sensing Data}}} & \multicolumn{3}{c}{\textcolor{white}{\textbf{Conditions}}} & \\
\arrayrulecolor{white}\cmidrule(lr){2-4} \cmidrule(lr){5-10} \cmidrule(lr){11-13}\arrayrulecolor{black}
\rowcolor{headerblue}
 & \multicolumn{2}{c}{\textcolor{white}{\emph{Frequency}}} & \textcolor{white}{\emph{Channel}} & \multicolumn{2}{c}{\textcolor{white}{\emph{\gls{rf} Sen.}}} & \multicolumn{4}{c}{\textcolor{white}{\emph{Non-\gls{rf} Sen.}}} & \multicolumn{3}{c}{\textcolor{white}{\emph{Weather and light}}} & \\
\arrayrulecolor{white}\cmidrule(lr){2-3} \cmidrule(lr){4-4} \cmidrule(lr){5-6} \cmidrule(lr){7-10} \cmidrule(lr){11-13}\arrayrulecolor{black}
\rowcolor{headerblue}
\textcolor{white}{\textbf{Dataset}} & \textcolor{white}{\textbf{Sub-6~GHz}} & \textcolor{white}{\textbf{mmWave}} & \textcolor{white}{\textbf{\gls{csi}}} & \textcolor{white}{\textbf{Radar I/Q}} & \textcolor{white}{\textbf{Radar PC}} & \textcolor{white}{\textbf{RGB}} & \textcolor{white}{\textbf{Depth}} & \textcolor{white}{\textbf{\gls{lidar}}} & \textcolor{white}{\textbf{GNSS/IMU}} & \textcolor{white}{\textbf{Rain}} & \textcolor{white}{\textbf{Snow}} & \textcolor{white}{\textbf{Night}} & \textcolor{white}{\textbf{Type}} \\
\midrule
\multicolumn{14}{@{}l}{\cellcolor{ieeelightgreen}\textbf{\textsc{Sensing only}}} \\
KITTI~\cite{geiger2013vision} & \DSno & \DSno & \DSno & \DSno & \DSno & \DSfull & \DSpart & \DSfull & \DSfull & \DSno & \DSno & \DSno & \TReal \\
\rowcolor{lightgray}
nuScenes~\cite{caesar2020nuscenes} & \DSno & \DSno & \DSno & \DSno & \DSfull & \DSfull & \DSno & \DSfull & \DSfull & \DSfull & \DSno & \DSfull & \TReal \\
OPV2V~\cite{xu2022opv2v} & \DSno & \DSno & \DSno & \DSno & \DSno & \DSfull & \DSno & \DSfull & \DSfull & \DSno & \DSno & \DSno & \TSyn \\
\rowcolor{lightgray}
V2X-Sim~\cite{li2022v2x} & \DSno & \DSno & \DSno & \DSno & \DSno & \DSfull & \DSfull & \DSfull & \DSfull & \DSno & \DSno & \DSno & \TSyn \\
\multicolumn{14}{@{}l}{\cellcolor{ieeelightgreen}\textbf{\textsc{Communication only}}} \\
DeepMIMO~\cite{alkhateeb2019deepmimo} & \DSno & \DSfull & \DSfull & \DSno & \DSno & \DSno & \DSno & \DSno & \DSno & \DSno & \DSno & \DSno & \TSyn \\
\rowcolor{lightgray}
Raymobtime~\cite{klautau20185g} & \DSno & \DSfull & \DSfull & \DSno & \DSno & \DSpart & \DSno & \DSpart & \DSno & \DSno & \DSno & \DSno & \TSyn \\
\multicolumn{14}{@{}l}{\cellcolor{ieeelightgreen}\textbf{\textsc{Multimodal sensing and communication}}} \\
LiDAR-COM~\cite{klautau2019lidar} & \DSno & \DSfull & \DSfull & \DSno & \DSno & \DSno & \DSno & \DSfull & \DSno & \DSno & \DSno & \DSno & \TSyn \\
\rowcolor{lightgray}
ViWi~\cite{alrabeiah2020viwi} & \DSno & \DSfull & \DSfull & \DSno & \DSno & \DSfull & \DSfull & \DSpart & \DSno & \DSno & \DSno & \DSno & \TSyn \\
M3SC~\cite{cheng2023m} & \DSfull & \DSfull & \DSfull & \DSfull & \DSfull & \DSfull & \DSfull & \DSfull & \DSno & \DSfull & \DSfull & \DSfull & \TSyn \\
\rowcolor{lightgray}
SynthSoM~\cite{cheng2025synthsom} & \DSfull & \DSfull & \DSfull & \DSfull & \DSfull & \DSfull & \DSfull & \DSfull & \DSno & \DSfull & \DSfull & \DSno & \TSyn \\
FLASH~\cite{salehi2022deep} & \DSno & \DSfull & \DSpart & \DSno & \DSno & \DSfull & \DSno & \DSfull & \DSfull & \DSno & \DSno & \DSno & \TReal \\
\rowcolor{lightgray}
DeepSense~6G~\cite{alkhateeb2023deepsense} & \DSno & \DSfull & \DSpart & \DSfull & \DSno & \DSfull & \DSno & \DSfull & \DSfull & \DSfull & \DSno & \DSfull & \TReal \\
DeepSense-V2V~\cite{morais2025deepsense} & \DSno & \DSfull & \DSpart & \DSpart & \DSno & \DSfull & \DSno & \DSfull & \DSfull & \DSfull & \DSno & \DSfull & \TReal \\
\rowcolor{lightgray}
DeepVerse~6G~\cite{demirhan2025deepverse} & \DSfull & \DSfull & \DSfull & \DSfull & \DSno & \DSfull & \DSno & \DSfull & \DSfull & \DSno & \DSno & \DSno & \TTwin \\
SynthSoM-Twin~\cite{chen2025synthsom-twin} & \DSfull & \DSfull & \DSfull & \DSfull & \DSfull & \DSfull & \DSfull & \DSfull & \DSno & \DSno & \DSno & \DSno & \TTwin \\
\bottomrule
\end{tabular}
\end{table*}

\subsection{Hardware Testbeds}
\label{subsec:ds_testbeds}
 
Hardware testbeds subject a design to real impairments and timing constraints. Among the prototypes reviewed by Luo~\etal~\cite{luo2026isac}, four illustrate the validation of vehicular \gls{isac}, and all of them build on the 5G \gls{nr} frame. A first time-division design for \glspl{cav} inserts dedicated radar symbols into this frame at 28~GHz and ranges a target moving at 1~m/s within $\pm0.25$~m between 1.5 and 10~m, while sustaining 2.8~Gb/s~\cite{zhang2021design}. Its successor senses with the \gls{nr} signals themselves, using 100~MHz of an 800~MHz band in monostatic operation. The \gls{rmse} on the range of an automated vehicle then drops from 2.640~m with the front-loaded \gls{dmrs}, which occupies one subcarrier in eight and one symbol in fourteen, to 0.345~m with the denser data payload~\cite{zhang2024joint}. Fusing the observations of two such nodes, placed 2.7~m apart, further lowers the positioning error by 61\%, to 0.13~m, at 2.8~Gb/s~\cite{ji2023networking}. An industrial prototype, in contrast, senses with the \gls{dmrs} alone over 393~MHz at 4~GHz and reaches \glspl{rmse} of 0.1935~m in range and 0.0643~m/s in velocity at 1.2~Gb/s, although for static and slow targets within 5~m and with a 120~kHz subcarrier spacing that \gls{nr} does not support below 6~GHz~\cite{ding2023integrated}. These results confirm that sensing accuracy follows the density of the resources allotted to it, while the measured works of \cref{tab:cas_comparison} add commercial base stations, channel sounders, and passing cars.
 
These testbeds nevertheless validate components rather than systems. Those above observe a single target in \gls{los}, often fitted with a corner reflector and moving at no more than 2~m/s where reported, and their cooperative version relies on a clock shared by both nodes. Most testbeds, moreover, operate in laboratories with limited interference, simplified multipath, low user density, and restricted mobility, and remain largely untested under adverse weather and lighting, so that none has yet been verified at the scale of a vehicular network~\cite{luo2026isac}. The only real-time networked result among the reviewed works concerns \glspl{uav}~\cite{liu2026cooperative}, which limits level~L4 evidence for vehicles to single-link and short-range two-node demonstrations.
 
\subsection{Bridge to Practice: Real-World \gls{isac} Deployments and Field Trials}
\label{subsec:ds_trials}
 
Field trials examine whether such components hold in operational networks, yet the peer-reviewed ones point away from vehicles. Liu~\etal~\cite{liu2026cooperative} note that the \gls{isac} functions of current 5G-Advanced networks are monostatic, single-band, and single-modal, and that cooperative \gls{isac} is not yet mature enough for commercialization. Their 4.9~GHz trials, which grow from two to thirteen urban sites, synchronize the sites through air-interface calibration and track \glspl{uav} equipped with real-time kinematic positioning, whereas pedestrians and vehicles appear only as clutter. The Release~20 study shares this focus on \glspl{uav}~\cite{3gpp_tr38765_2026}, so that no peer-reviewed trial has yet targeted road users.
 
Vehicular field deployments, conversely, exist without radio sensing. Cooperative perception corridors such as the Virginia Connected Corridors have operated 50 instrumented vehicles and 60 \glspl{rsu} since 2016, but they share onboard sensor data over dedicated short-range or cellular links, and the cellular latency of 1.5--3.5~s confines them to non-critical services~\cite{huang2025vehicle}. Such corridors would be natural hosts for vehicular \gls{isac} trials, although none has been reported. Operators and vendors have also announced commercial 5G-Advanced sensing deployments, mostly for low-altitude and maritime surveillance. Their figures, however, appear in press releases without disclosed test conditions, so this survey does not treat them as evidence. Vehicular \gls{isac} therefore still lacks a public field trial with ground truth, the gap on which the following lessons build.

\subsection{Lessons Learned and Evaluation Guidelines}
\label{subsec:ds_lessons}
 
Three lessons emerge from this review. First, the evidence thins as readiness rises. Synthetic data are abundant, measured multimodal data carry beam power rather than complex \gls{csi}, real-time vehicular prototypes remain single links or short-range node pairs, and no vehicular field trial with ground truth has been published. Second, simulated results depend on their assumptions as much as on their algorithms, since target models, optional channel components, hardware impairments, and ideal links each change the outcome. Third, networked operation is where testbeds, field trials, and standard evaluations converge, provided that the sites are synchronized and exchange compressed reports rather than raw channels.
 
These lessons translate into four evaluation guidelines. A study should first state its channel model with the version and enabled components, together with its target and impairment models, so that its results remain reproducible. It should then report the missed-detection and false-alarm probabilities alongside percentile accuracy, as the \gls{3gpp} performance objectives do~\cite{3gpp_tr38765_2026}, because accuracy alone hides the targets that were never detected. Learned methods should, in addition, be tested on scenarios unseen during training and, when trained on synthetic data, be checked against measurements beyond path loss. Finally, each reported figure should carry its evidence tier and readiness level. Beyond these rules, the most valuable contribution the community can make is a public vehicular dataset that pairs complex \gls{csi} with synchronized sensors and RTK ground truth.

\section{Open Challenges and Future Directions} 
\label{ChallengesFutureTrends}
The evidence reviewed in the previous section shows that vehicular \gls{isac} has matured in simulation, whereas its validation on road users remains limited to single-link measurements and short-range prototypes, and network-scale trials have so far targeted only \glspl{uav}. This section addresses the last research question by identifying the obstacles that still separate these results from deployment in \gls{cav} networks. We discuss six open challenges, namely physical-layer realism, performance limits under realistic models, high mobility and dense traffic, generalization across environments and weather, security and functional safety, and spectrum coexistence and standardization, before turning to two emerging enablers. For each challenge, we explain why current approaches fall short, identify a promising direction, and state a measurable criterion that would demonstrate progress.
 
\subsection{Physical-Layer Realism: Synchronization, Self-Interference, and Impairments}
\label{subsec:ch_phy}

Most gains reported for vehicular \gls{isac} still rest on an ideal physical layer. In bistatic and networked sensing, meter-level ranging requires nanosecond timing alignment, whereas the synchronization between \glspl{bs} typically lies between 0.2 and 12.8~$\mu$s~\cite{lu2024integrated}. The residual timing and carrier frequency offsets therefore bias every fused estimate~\cite{wu2024sensing}. Monostatic sensing avoids this problem but faces leakage from its own transmitter, since a full-duplex \gls{ofdm} radar needs more than 100~dB of self-interference suppression. A measured demonstrator reached this level only by combining a circulator, an active \gls{rf} canceller, and digital cancellation, and the residual leakage still masks mainly static and slow targets~\cite{barneto2019full}, which are precisely the stopped vehicles and pedestrians that matter at intersections. Phase noise, power-amplifier nonlinearity, I/Q imbalance, and calibration drift add further distortion, yet many studies still assume perfect synchronization or ideal self-interference cancellation~\cite{decarli2024performance,bemani2024integrated}.

It thus remains unclear how much of the reported gains survives realistic impairments. Remedies already exist for individual impairments, as air-interface calibration synchronizes multi-site trials without fiber links~\cite{liu2026cooperative}, and chirp-based waveforms such as \gls{afdm} allow simple self-interference cancellation through analog dechirping~\cite{bemani2024integrated}. Online calibration that tracks hardware drift during operation, however, remains largely unexplored for sensing. Progress should therefore be demonstrated against measured offsets and isolation levels, such as the 65 and 80~dB antenna isolations assumed in the Release~20 evaluations~\cite{3gpp_tr38765_2026}, with ideal synchronization reported only as an upper bound.
 
\subsection{Performance Limits and Trade-offs under Realistic Models}
\label{subsec:ch_limits}

The theoretical foundations of \gls{isac} remain tied to equally simplified models. The subspace and deterministic--random trade-offs that shape the \gls{crlb}-rate region were derived for a point-to-point link with linear Gaussian models~\cite{xiong_fundamental_2023}, and most vehicular designs further assume point targets in white noise. In scenes with extended vehicles, dense clutter, and several users, such a bound no longer constrains the actual estimators and may therefore overstate the achievable accuracy. Weighted-sum formulations add a second simplification, as they compress rate and accuracy into a single scalar and leave latency, complexity, and safety outside the objective.

Estimation theory under model mismatch offers a principled way forward. When the assumed model is wrong, an estimator converges to a pseudotrue parameter, and the misspecified \gls{crlb} bounds its error around this value~\cite{fortunati2017misspecified}. Applied to the multi-point vehicle model of the standardized channel, this bound would quantify how much point-target designs lose on real vehicles. In parallel, object-level metrics such as \gls{gospa}, which combine the localization error of detected targets with the costs of missed and false ones~\cite{rahmathullah2017gospa}, can replace point-level errors, while latency and complexity enter the optimization as explicit constraints rather than weights. Progress would then be shown by bounds that predict measured errors and by allocations validated on object-level \glspl{kpi}.
 
\subsection{High Mobility and Dense Traffic}
\label{subsec:ch_mobility}

High mobility and dense traffic stress \gls{ofdm} sensing further. Doppler shifts break the orthogonality of the subcarriers, and the resulting \gls{ici} grows with the relative velocity, which approaches 80~m/s between opposing vehicles on a highway. Standard two-dimensional \gls{fft} processing already degrades at 70~m/s and becomes completely blind at 120~m/s~\cite{keskin2021ici}. Dense traffic, in turn, multiplies the targets to be associated with users and the interference among sensing nodes, so that the influence of bandwidth, modulation, and packet size on sidelink sensing differs from the interference-free case~\cite{decarli2024performance}.

Whether sensing can meet the latency and update-rate requirements of vehicular services at full speed and with many targets therefore remains open~\cite{3gpp_tr22837_2024}. At the waveform level, \gls{ici}-aware estimation turns the Doppler-induced offset into an asset that yields unambiguous velocities beyond the standard limit~\cite{keskin2021ici}, while \gls{otfs} reaches the estimation accuracy of \gls{fmcw} radar at the full information rate of the modulation~\cite{gaudio2020effectiveness}. At the network level, a graph neural network reaches 93.66\% of the optimal sum rate when selecting the sensing or communication mode of each vehicle and its association~\cite{li2023graph}. The decisive test is thus to meet these requirements at the 140~km/h highway speed of the standardized channel model~\cite{3gpp_tr38901_v19}, with opposing traffic, many targets, and realistic interference.
 
\subsection{Generalization Across Environments and Weather}
\label{subsec:ch_generalization}

A further limitation concerns learned models, which generalize poorly beyond their training conditions. Both the channel and the sensor observations shift with site, traffic, and weather, as rain attenuation alone depends on the carrier frequency and the rainfall rate~\cite{etsi_gr_isc002_2025}, whereas the measured vehicular datasets reviewed earlier contain neither snow nor complex \gls{csi}. Digital twins can bridge this shift only if they remain linked to the real network and continuously calibrated against its measurements~\cite{manalastas2025simulators}.

The central difficulty is therefore to keep a model valid as the environment changes without collecting new labels for each site. Physics-informed architectures that enforce plausible propagation, and twins updated online from the measurements of deployed vehicles, are the most promising directions. Event cameras, with microsecond latency and a dynamic range of 120~dB~\cite{chen2020neuromorphic}, could further complement radio sensing under adverse lighting, although no dataset yet pairs them with \gls{csi}. Progress would be demonstrated by a bounded performance loss when a model moves to an unseen site or weather condition, and by a twin whose update interval remains below the coherence time of the scene.
 
\subsection{Security, Privacy, and Functional Safety}
\label{subsec:ch_security}

Beyond performance, the dual-function nature of \gls{isac} opens attack surfaces that neither function has alone. Because the probing signal carries data, the sensed target can itself act as an eavesdropper, so that the transmitter must illuminate it while limiting the useful signal power it receives~\cite{wei2022toward}. The sensing function can also be deceived, as a spoofer that frequency-shifts and retransmits the signal of an \gls{fmcw} radar injects a false target at an arbitrary range~\cite{nallabolu2021frequency}. Pilot spoofing, in turn, lowers the \gls{sinr} of the legitimate user from 3 to $-9$~dB while raising that of the eavesdropper above 0~dB~\cite{li2025securing}. At the network level, denial-of-service jamming corrupts the state estimates of \gls{isac} tracking filters~\cite{li2026building}, while \gls{ddos} attacks on \glspl{rsu} and edge servers exhaust the resources that carry safety-critical data~\cite{zhu2024enabling,ababsa2025deep}. Sensing finally raises a privacy threat of its own, since road users are sensed without being connected, informed, or asked for consent, and correlating cooperative reports can re-identify them even when each report is anonymized~\cite{etsi_gr_isc004_2026}.

Existing defenses, however, address these threats in isolation. Sensing can locate a passive eavesdropper and thus enable secrecy beamforming, but every beam spent on sensing shortens the time left for data~\cite{cao2025sensing}. Similarly, a learned precoder resists pilot spoofing without knowing the channels of the legitimate user or the eavesdropper~\cite{li2025securing}. It remains unclear how such defenses can be combined with privacy-preserving reporting and integrated into the functional safety, safety of the intended functionality, and cybersecurity processes of the automotive industry~\cite{iso26262-2018-part6,iso21448_2022,iso21434-2021}. The relevant criterion is thus a performance loss that remains bounded under an explicitly stated attacker model.
 
\subsection{Spectrum, Coexistence, and Standardization}
\label{subsec:ch_standards}

Commercial deployment, finally, depends on standards that still leave vehicles aside. The Release~20 radio study evaluates only network-based sensing of \glspl{uav} with downlink 5G \gls{nr} signals and explicitly excludes any impact on the \gls{ue}~\cite{3gpp_tr38765_2026}. Yet TR~22.837 states that network sensing alone cannot fully serve driver assistance, because the path from the \gls{bs} to the target may be blocked, combining two absolute positions compounds the error of the relative positions that driver assistance requires, and the vehicle sets its sensing priorities locally~\cite{3gpp_tr22837_2024}. Sensing by vehicle \glspl{ue} under network control, with results shared over the Uu or PC5 interface, therefore remains outside the current radio study. Spectrum sharing adds a coexistence problem, since unmitigated interference among automotive radars can exceed the noise level by 20 to 50~dB and shrink the usable detection range~\cite{alland2019interference}, and dense \gls{isac} deployments will add mutual interference among sensing nodes.

Extending standardization from aerial targets to road users without fragmenting the spectrum is thus the next step. Coordinated multiple access among sensing transmitters, which Alland~\etal~\cite{alland2019interference} identify as a direction to investigate against radar interference, and privacy-preserving object-level reporting formats are natural candidates. Both could be agreed upon within the \gls{5gaa} and the ETSI industry specification group on \gls{isac}~\cite{5gaa2025isac,etsi_gr_isc001_2025}. The milestone that would mark progress is a set of normative procedures for vehicle targets and for sensing performed by the vehicles themselves.
 
\subsection{Emerging Enablers: AI-Native Design and Reconfigurable Surfaces}
\label{subsec:ch_enablers}

Beyond these challenges, two enablers could reshape vehicular \gls{isac}. The first is AI-native design, in which sensing, communication, and inference are optimized jointly for tasks such as detection or trajectory prediction rather than for signal-level metrics. Semantic communication already illustrates this shift, as a large language model can convey an image through a short text description over a 28~GHz link at 60 to 120~km/h and thereby reduce the transmitted data by a factor of about 4250~\cite{ribouh2026large}. Large models, however, still face a latency barrier, since cloud inference typically exceeds 100~ms, whereas edge inference stays below 50~ms only with model quantization and dedicated accelerators~\cite{zhang2026integrated}. Adversarial attacks and false data injection further undermine their trustworthiness~\cite{zhu2024enabling}. The second enabler is the \gls{ris}, which can create virtual \gls{los} paths toward targets that lack a direct path~\cite{chepuri2023ris}, and a sufficiently large surface can even outperform relaying~\cite{di2020reconfigurable}. Most designs, nevertheless, assume freely tunable phases and a narrowband cascaded channel that wideband \gls{isac} signals violate~\cite{chepuri2023ris}, many overlook mobility~\cite{huroon2025multi}, and distributed demonstrations remain at the project stage~\cite{strinati2024distributed}. For both enablers, the benchmark should be gains on object-level \glspl{kpi} under wideband, mobile channels and within the latency budget of the service.

\section{Conclusion} 
\label{Conclusion}
This survey has examined \gls{isac} for \glspl{cav} through a single communication-centric \gls{mimo}-\gls{ofdm} framework that covers the six sensing modes of 3GPP. This framework shows that one waveform can serve both functions, provided that \gls{ici}, \gls{si}, and synchronization offsets remain controlled, and the vehicular requirements of 3GPP, 5GAA, and ETSI further reveal that a single 5G \gls{nr} carrier already meets the meter-level resolution of most use cases but not centimeter-level applications. Learning-based methods, in turn, prove promising in both directions of assistance but unevenly validated. Sensing-aided communication benefits from real multimodal datasets, on which radar-aided beam prediction reaches 93.5\% top-5 accuracy against 63\% for angle search, whereas communication-aided sensing relies mostly on simulation, because measured vehicular datasets lack complex \gls{csi}. The validation hierarchy confirms this imbalance, since real-time vehicular prototypes remain single links and the only networked field trials track \glspl{uav} rather than road users.

Closing the gap between these results and deployment therefore requires more than incremental algorithmic gains. Performance should be reported against measured impairments and object-level metrics, learned models should be validated on unseen sites and weather conditions, and security, privacy, and functional safety should be addressed jointly, while standardization must extend from aerial targets to vehicles. Above all, a public vehicular dataset that pairs complex \gls{csi} with synchronized sensors and RTK ground truth would allow the community to verify most of the gains reviewed here. \gls{isac} has thus demonstrated its potential for connected autonomous driving, and the remaining effort lies in making it reliable, verifiable, and deployable at scale.

\section*{Acknowledgment}
This work was supported in part by the SCALE project (Strengthening C-ITS Adoption and Lining-up across Europe), funded by the European Union under the Connecting Europe Facility for Transport Programme (CEF-T), Grant Agreement No.~101172496, and in part by the CPER RITMEA project (Recherche et Innovation en Transports et Mobilité Eco-responsables et Autonomes), co-funded by the Hauts-de-France Regional Council, the European Regional Development Fund (FEDER), and the French State under the State-Region Planning Contract 2021--2027.

\bibliographystyle{IEEEtran}
\bibliography{./references}

@INPROCEEDINGS{klautau20185g,
  author={Klautau, Aldebaro and others},
  booktitle={Proc. Inf. Theory Appl. Workshop (ITA)},
  title={{5G} {MIMO} Data for Machine Learning: Application to Beam-Selection Using Deep Learning},
  year={2018},
  pages={1--9},
  doi={10.1109/ITA.2018.8503086}}

@INPROCEEDINGS{alkhateeb2019deepmimo,
  author={Alkhateeb, Ahmed},
  booktitle={Proc. Inf. Theory Appl. Workshop (ITA)},
  title={{DeepMIMO}: A Generic Deep Learning Dataset for Millimeter Wave and Massive {MIMO} Applications},
  address={San Diego, CA, USA},
  year={2019},
  pages={1--8}}

@ARTICLE{klautau2019lidar,
  author={Klautau, Aldebaro and others},
  title={{LIDAR} Data for Deep Learning-Based {mmWave} Beam-Selection},
  journal={IEEE Wireless Commun. Lett.},
  number={3},
  volume={8},
  pages={909--912},
  year={2019},
  doi={10.1109/LWC.2019.2899571}}

@ARTICLE{geiger2013vision,
  author={Geiger, Andreas and others},
  title={Vision Meets Robotics: The {KITTI} Dataset},
  journal={Int. J. Robot. Res.},
  number={11},
  volume={32},
  pages={1231--1237},
  year={2013},
  doi={10.1177/0278364913491297}}

@INPROCEEDINGS{caesar2020nuscenes,
  author={Caesar, Holger and others},
  booktitle={Proc. IEEE/CVF Conf. Comput. Vis. Pattern Recognit. (CVPR)},
  title={{nuScenes}: A Multimodal Dataset for Autonomous Driving},
  year={2020},
  pages={11618--11628},
  doi={10.1109/CVPR42600.2020.01164}}

@INPROCEEDINGS{xu2022opv2v,
  author={Xu, Runsheng and others},
  booktitle={Proc. IEEE Int. Conf. Robot. Autom. (ICRA)},
  title={{OPV2V}: An Open Benchmark Dataset and Fusion Pipeline for Perception with Vehicle-to-Vehicle Communication},
  year={2022},
  pages={2583--2589},
  doi={10.1109/ICRA46639.2022.9812038}}

@ARTICLE{li2022v2x,
  author={Li, Yiming and others},
  journal={IEEE Robot. Autom. Lett.},
  title={{V2X-Sim}: Multi-Agent Collaborative Perception Dataset and Benchmark for Autonomous Driving},
  year={2022},
  volume={7},
  number={4},
  pages={10914--10921},
  doi={10.1109/LRA.2022.3192802}}

@INPROCEEDINGS{alrabeiah2020viwi,
  author={Alrabeiah, Muhammad and others},
  title={{ViWi}: A Deep Learning Dataset Framework for Vision-Aided Wireless Communications},
  booktitle={Proc. IEEE Veh. Technol. Conf. (VTC-Spring)},
  pages={1--5},
  year={2020},
  doi={10.1109/VTC2020-Spring48590.2020.9128579}}

@ARTICLE{morais2025deepsense,
  author={Morais, Jo{\~a}o and others},
  title={{DeepSense-V2V}: A Vehicle-to-Vehicle Multi-Modal Sensing, Localization, and Communications Dataset},
  journal={IEEE Trans. Veh. Technol.},
  number={11},
  volume={74},
  pages={17461--17476},
  year={2025},
  doi={10.1109/TVT.2025.3578349}}

@article{demirhan2025deepverse,
  title={DeepVerse 6G: A dataset generation framework for multi-modal sensing and communication digital twins},
  author={Demirhan, Umut and others},
  journal={preprint, Feb},
  year={2025}
}

@ARTICLE{cheng2023m,
  author={Cheng, Xiang and others},
  journal={China Commun.},
  title={{M3SC}: A Generic Dataset for Mixed Multi-Modal ({MMM}) Sensing and Communication Integration},
  year={2023},
  volume={20},
  number={11},
  pages={13--30},
  doi={10.23919/JCC.fa.2023-0268.202311}}

@ARTICLE{cheng2025synthsom,
  author={Cheng, Xiang and others},
  journal={Sci. Data},
  title={{SynthSoM}: A Synthetic Intelligent Multi-Modal Sensing-Communication Dataset for Synesthesia of Machines ({SoM})},
  year={2025},
  volume={12},
  pages={819},
  doi={10.1038/s41597-025-05065-x}}

@ARTICLE{salehi2022deep,
  author={Salehi, Batool and others},
  journal={IEEE Trans. Veh. Technol.},
  title={Deep Learning on Multimodal Sensor Data at the Wireless Edge for Vehicular Network},
  year={2022},
  volume={71},
  number={7},
  pages={7639--7655},
  doi={10.1109/TVT.2022.3170733}}

@ARTICLE{cui2024sensing,
  author={Cui, Yuanhao and others},
  journal={IEEE J. Sel. Topics Signal Process.},
  title={Sensing-Assisted High Reliable Communication: A Transformer-Based Beamforming Approach},
  year={2024},
  volume={18},
  number={5},
  pages={782--795},
  doi={10.1109/JSTSP.2024.3405859}}

@ARTICLE{zhang2024predictive,
  author={Zhang, Xiaoqi and others},
  title={Predictive Beamforming for Vehicles With Complex Behaviors in {ISAC} Systems: A Deep Learning Approach},
  journal={IEEE J. Sel. Topics Signal Process.},
  number={5},
  volume={18},
  pages={828--841},
  year={2024},
  doi={10.1109/JSTSP.2024.3405856}}

@ARTICLE{cazzella2024deep,
  author={Cazzella, Lorenzo and others},
  journal={IEEE J. Sel. Topics Signal Process.},
  title={Deep Learning-Based Target-to-User Association in Integrated Sensing and Communication Systems},
  year={2024},
  volume={18},
  number={5},
  pages={886--900},
  doi={10.1109/JSTSP.2024.3438128}}

@ARTICLE{zhang2024integrated,
  author={Zhang, Haotian and others},
  title={Integrated Sensing and Communications Toward Proactive Beamforming in {mmWave} {V2I} via Multi-Modal Feature Fusion ({MMFF})},
  journal={IEEE Trans. Wireless Commun.},
  number={11},
  volume={23},
  pages={15721--15735},
  year={2024},
  doi={10.1109/TWC.2024.3401686}}

@ARTICLE{zhou2024radar,
  author={Zhou, Quan and others},
  title={Radar-Aided Beam Selection in {MIMO} Communication Systems: A Federated Transfer Learning Approach},
  journal={IEEE Trans. Veh. Technol.},
  number={8},
  volume={73},
  pages={12172--12177},
  year={2024},
  doi={10.1109/TVT.2024.3373496}}

@INPROCEEDINGS{morais2023position,
  author={Morais, Jo{\~a}o and others},
  title={Position-Aided Beam Prediction in the Real World: How Useful {GPS} Locations Actually Are?},
  booktitle={Proc. IEEE Int. Conf. Commun. (ICC)},
  pages={1824--1829},
  year={2023},
  doi={10.1109/ICC45041.2023.10278998}}

@ARTICLE{liu2020radar,
  author={Liu, Fan and others},
  title={Radar-Assisted Predictive Beamforming for Vehicular Links: Communication Served by Sensing},
  journal={IEEE Trans. Wireless Commun.},
  number={11},
  volume={19},
  pages={7704--7719},
  year={2020},
  doi={10.1109/TWC.2020.3015735}}

@ARTICLE{yuan2021bayesian,
  author={Yuan, Weijie and others},
  journal={IEEE Trans. Wireless Commun.},
  title={Bayesian Predictive Beamforming for Vehicular Networks: A Low-Overhead Joint Radar-Communication Approach},
  year={2021},
  volume={20},
  number={3},
  pages={1442--1456},
  doi={10.1109/TWC.2020.3033776}}

@ARTICLE{mu2021integrated,
  author={Mu, Junsheng and others},
  journal={IEEE Commun. Lett.},
  title={Integrated Sensing and Communication-Enabled Predictive Beamforming With Deep Learning in Vehicular Networks},
  year={2021},
  volume={25},
  number={10},
  pages={3301--3304},
  doi={10.1109/LCOMM.2021.3098748}}

@INPROCEEDINGS{charan2022vision,
  author={Charan, Gouranga and others},
  booktitle={Proc. IEEE Wireless Commun. Netw. Conf. (WCNC)},
  title={Vision-Position Multi-Modal Beam Prediction Using Real Millimeter Wave Datasets},
  year={2022},
  pages={2727--2731},
  doi={10.1109/WCNC51071.2022.9771835}}

@ARTICLE{charan2025camera,
  author={Charan, Gouranga and others},
  title={Camera Based {mmWave} Beam Prediction: Towards Multi-Candidate Real-World Scenarios},
  journal={IEEE Trans. Veh. Technol.},
  number={4},
  volume={74},
  pages={5897--5913},
  year={2025},
  doi={10.1109/TVT.2024.3506948}}

@ARTICLE{imran2024environment,
  author={Imran, Shoaib and others},
  title={Environment Semantic Communication: Enabling Distributed Sensing Aided Networks},
  journal={IEEE Open J. Commun. Soc.},
  volume={5},
  pages={7767--7786},
  year={2024},
  doi={10.1109/OJCOMS.2024.3509453}}

@ARTICLE{xu2024isac,
  author={Xu, Ziheng and others},
  title={An {ISAC}-Based Beam Tracking Scheme Against Inter-Region Interference for the Multi-{RSU} {V2I} Scenario},
  journal={IEEE Trans. Veh. Technol.},
  number={3},
  volume={74},
  pages={4257--4272},
  year={2025},
  doi={10.1109/TVT.2024.3488089}}

@ARTICLE{yang2020deep,
  author={Yang, Yuwen and others},
  title={Deep Multimodal Learning: Merging Sensory Data for Massive {MIMO} Channel Prediction},
  journal={IEEE J. Sel. Areas Commun.},
  number={7},
  volume={39},
  pages={1885--1898},
  year={2021},
  doi={10.1109/JSAC.2020.3041383}}

@ARTICLE{xu2021deep,
  author={Xu, Weihua and others},
  title={Deep Learning Based Channel Covariance Matrix Estimation With User Location and Scene Images},
  journal={IEEE Trans. Commun.},
  number={12},
  volume={69},
  pages={8145--8158},
  year={2021},
  doi={10.1109/TCOMM.2021.3107947}}

@INPROCEEDINGS{jiang2023sensing,
  author={Jiang, Shuaifeng and Alkhateeb, Ahmed},
  booktitle={Proc. IEEE Int. Conf. Commun. Workshops (ICC Workshops)},
  title={Sensing Aided {OTFS} Massive {MIMO} Systems: Compressive Channel Estimation},
  year={2023},
  pages={794--799},
  doi={10.1109/ICCWorkshops57953.2023.10283647}}

@INPROCEEDINGS{mundlamuri2023sensing,
  author={Mundlamuri, Rakesh and others},
  booktitle={Proc. IEEE Int. Conf. Commun. Workshops (ICC Workshops)},
  title={Sensing Aided Channel Estimation in Wideband Millimeter-Wave {MIMO} Systems},
  year={2023},
  pages={1404--1409},
  doi={10.1109/ICCWorkshops57953.2023.10283636}}

@ARTICLE{yang2024sensing,
  author={Yang, Xi and others},
  journal={IEEE Trans. Veh. Technol.},
  title={Sensing Aided Uplink Transmission in {OTFS ISAC} With Joint Parameter Association, Channel Estimation and Signal Detection},
  year={2024},
  volume={73},
  number={6},
  pages={9109--9114},
  doi={10.1109/TVT.2024.3355981}}

@ARTICLE{xie2023collaborative,
  author={Xie, Lei and others},
  title={Collaborative Sensing in Perceptive Mobile Networks: Opportunities and Challenges},
  journal={IEEE Wireless Commun.},
  number={1},
  volume={30},
  pages={16--23},
  year={2023},
  doi={10.1109/MWC.005.2200214}}

@ARTICLE{meng2025cooperative,
  author={Meng, Kaitao and others},
  title={Cooperative {ISAC} Networks: Opportunities and Challenges},
  journal={IEEE Wireless Commun.},
  number={3},
  volume={32},
  pages={212--219},
  year={2025},
  doi={10.1109/MWC.008.2400151}}

@ARTICLE{dong2025communication,
  author={Dong, Fuwang and others},
  journal={IEEE J. Sel. Areas Commun.},
  title={Communication-Assisted Sensing in {6G} Networks},
  year={2025},
  volume={43},
  number={4},
  pages={1371--1386},
  doi={10.1109/JSAC.2025.3531548}}

@ARTICLE{liu2026sensing,
  author={Liu, Fan and others},
  journal={IEEE J. Sel. Areas Commun.},
  title={Sensing With Communication Signals: From Information Theory to Signal Processing},
  year={2026},
  volume={44},
  doi={10.1109/JSAC.2025.3614025}}

@ARTICLE{nataraja2025integrated,
  author={Nataraja, Nikhil K. and others},
  journal={IEEE Trans. Veh. Technol.},
  title={Integrated Sensing and Communication ({ISAC}) for Vehicles: Bistatic Radar With {5G-NR} Signals},
  year={2025},
  volume={74},
  number={4},
  pages={6121--6137},
  doi={10.1109/TVT.2024.3514573}}

@ARTICLE{mateosramos2025model,
  author={Mateos-Ramos, Jos{\'e} Miguel and others},
  journal={IEEE Trans. Wireless Commun.},
  title={Model-Based End-to-End Learning for Multi-Target Integrated Sensing and Communication Under Hardware Impairments},
  year={2025},
  volume={24},
  number={3},
  pages={2574--2589},
  doi={10.1109/TWC.2024.3522667}}

@ARTICLE{wang2026sensing,
  author={Wang, Shuhan and others},
  title={Sensing-Assisted Channel Estimation for Bistatic {OFDM} {ISAC} Systems: Framework, Algorithm, and Analysis},
  journal={IEEE Trans. Wireless Commun.},
  volume={25},
  pages={7842--7857},
  year={2026},
  doi={10.1109/TWC.2025.3633948}}

@ARTICLE{he2025sensing,
  author={He, Junjie and others},
  journal={IEEE Wireless Commun. Lett.},
  title={Sensing-Assisted Channel Prediction in Complex Wireless Environments: An {LLM}-Based Approach},
  year={2025},
  volume={14},
  number={12},
  pages={3857--3861},
  doi={10.1109/LWC.2025.3600454}}

@ARTICLE{wang2024endtoend,
  author={Wang, Zihuan and others},
  title={Integrated Sensing and Communications for End-to-End Predictive Beamforming Design in Vehicle-to-Infrastructure Networks},
  journal={IEEE J. Sel. Topics Signal Process.},
  number={5},
  volume={18},
  pages={933--949},
  year={2024},
  doi={10.1109/JSTSP.2024.3474254}}

@ARTICLE{huang2026llm,
  author={Huang, Hongjia and others},
  journal={IEEE J. Sel. Areas Commun.},
  title={{LLM} in {V2I}: A Data-Driven Predictive Beamforming Framework for Vehicle Tracking in Near-Field {ISAC} Systems},
  year={2026},
  volume={44},
  pages={2510--2527},
  doi={10.1109/JSAC.2025.3643394}}

@ARTICLE{butt2021ml,
  author={Butt, M. Majid and others},
  title={{ML}-Assisted {UE} Positioning: Performance Analysis and {5G} Architecture Enhancements},
  journal={IEEE Open J. Veh. Technol.},
  volume={2},
  pages={377--388},
  year={2021},
  doi={10.1109/OJVT.2021.3110134}}

@ARTICLE{pan2026large,
  author={Pan, Guangjin and others},
  journal={IEEE Trans. Wireless Commun.},
  title={Large Wireless Localization Model ({LWLM}): A Foundation Model for Positioning in {6G} Networks},
  year={2026},
  volume={25},
  pages={21449--21464},
  doi={10.1109/TWC.2026.3718678}}

@ARTICLE{taner2025channel,
  author={Taner, Sueda and others},
  title={Channel Charting in Real-World Coordinates With Distributed {MIMO}},
  journal={IEEE Trans. Wireless Commun.},
  number={9},
  volume={24},
  pages={7286--7300},
  year={2025},
  doi={10.1109/TWC.2025.3559723}}

@ARTICLE{mateosramos2026positioning,
  author={Mateos-Ramos, Jos{\'e} Miguel and others},
  journal={IEEE Trans. Wireless Commun.},
  title={Positioning via Digital-Twin-Aided Channel Charting With Large-Scale {CSI} Features},
  year={2026},
  volume={25},
  pages={22245--22260},
  doi={10.1109/TWC.2026.3724634}}

@ARTICLE{tong2025integrated,
  author={Tong, Xin and others},
  journal={IEEE Trans. Veh. Technol.},
  title={Integrated Sensing, Communication, and Positioning in Cellular Vehicular Networks},
  year={2026},
  volume={75},
  number={3},
  pages={5274--5279},
  doi={10.1109/TVT.2025.3615915}}

@INPROCEEDINGS{zheng2025multimodal,
  author={Zheng, Can and others},
  booktitle={Proc. IEEE WCNC},
  title={Multimodal Radio and Vision Fusion for Robust Localization in Urban {V2I} Communications},
  year={2026},
  pages={1--6},
  doi={10.1109/WCNC65185.2026.11555607}}

@INPROCEEDINGS{charan2024pixel,
  author={Charan, Gouranga and others},
  title={Pixel-Level {GPS} Localization and Denoising Using Computer Vision and {6G} Communication Beams},
  booktitle={Proc. IEEE GLOBECOM},
  pages={2858--2863},
  year={2024},
  doi={10.1109/GLOBECOM52923.2024.10901399}}

@ARTICLE{gutierrez2025channel,
  author={Gutiérrez, Carlos A. and others},
  title={Channel Modeling for Integrated Sensing and Communications in Vehicular Environments: Conceptualization and Challenges},
  journal={IEEE Veh. Technol. Mag.},
  number={2},
  volume={20},
  pages={104--113},
  year={2025},
  doi={10.1109/MVT.2025.3546869}}

@ARTICLE{wu2022blockage,
  author={Wu, Shunyao and others},
  title={Blockage Prediction Using Wireless Signatures: Deep Learning Enables Real-World Demonstration},
  journal={IEEE Open J. Commun. Soc.},
  volume={3},
  pages={776--796},
  year={2022},
  doi={10.1109/OJCOMS.2022.3162591}}

@INPROCEEDINGS{demirhan2022radar,
  author={Demirhan, Umut and Alkhateeb, Ahmed},
  booktitle={Proc. IEEE Int. Conf. Commun. (ICC)},
  title={Radar Aided Proactive Blockage Prediction in Real-World Millimeter Wave Systems},
  year={2022},
  pages={4547--4552},
  doi={10.1109/ICC45855.2022.9838438}}

@ARTICLE{alquraan2024enhancing,
  author={Al-Quraan, Mohammad and others},
  journal={IEEE Trans. Mobile Comput.},
  title={Enhancing Reliability in Federated {mmWave} Networks: A Practical and Scalable Solution Using Radar-Aided Dynamic Blockage Recognition},
  year={2024},
  volume={23},
  number={10},
  pages={10146--10160},
  doi={10.1109/TMC.2024.3373529}}

@ARTICLE{wu2023proactively,
  author={Wu, Shunyao and others},
  title={Proactively Predicting Dynamic {6G} Link Blockages Using {LiDAR} and In-Band Signatures},
  journal={IEEE Open J. Commun. Soc.},
  volume={4},
  pages={392--412},
  year={2023},
  doi={10.1109/OJCOMS.2023.3239434}}

@ARTICLE{memon2026integrated,
  author={Memon, Saleemullah and others},
  journal={IEEE Open J. Commun. Soc.},
  title={Integrated Sensing and Communication for Blockage Detection in {V2X} Networks},
  year={2026},
  volume={7},
  pages={559--582},
  doi={10.1109/OJCOMS.2026.3652319}}

@ARTICLE{charan2021vision,
  author={Charan, Gouranga and others},
  title={Vision-Aided {6G} Wireless Communications: Blockage Prediction and Proactive Handoff},
  journal={IEEE Trans. Veh. Technol.},
  number={10},
  volume={70},
  pages={10193--10208},
  year={2021},
  doi={10.1109/TVT.2021.3104219}}

@ARTICLE{al2022intelligent,
  author={Al-Quraan, Mohammad M. and others},
  journal={IEEE Trans. Netw. Service Manag.},
  title={Intelligent Beam Blockage Prediction for Seamless Connectivity in Vision-Aided Next-Generation Wireless Networks},
  year={2023},
  volume={20},
  number={2},
  pages={1937--1948},
  doi={10.1109/TNSM.2022.3216556}}

@ARTICLE{huynh2024improved,
  author={Huynh-The, Thien and others},
  journal={IEEE Trans. Veh. Technol.},
  title={Improved Waveform Classification for Integrated Radar-Communication {6G} Systems via Convolutional Neural Networks},
  year={2024},
  volume={73},
  number={9},
  pages={13921--13925},
  doi={10.1109/TVT.2024.3384918}}

@ARTICLE{wang2024intelligent,
  author={Wang, Yijie and others},
  journal={IEEE Trans. Veh. Technol.},
  title={Intelligent Beam Tracking in Radar-Assisted {MIMO-OFDM} Communication Systems},
  year={2024},
  volume={73},
  number={11},
  pages={16774--16789},
  doi={10.1109/TVT.2024.3419000}}

@ARTICLE{yang2025cooperative,
  author={Yang, Xiaoyu and others},
  title={Cooperative Sensing-Assisted Predictive Beam Tracking for {MIMO-OFDM} Networked {ISAC} Systems},
  journal={IEEE Trans. Wireless Commun.},
  number={12},
  volume={24},
  pages={10660--10674},
  year={2025},
  doi={10.1109/TWC.2025.3580890}}

@INPROCEEDINGS{demirhan2022radarbeam,
  author={Demirhan, Umut and Alkhateeb, Ahmed},
  booktitle={Proc. IEEE Wireless Commun. Netw. Conf. (WCNC)},
  title={Radar Aided {6G} Beam Prediction: Deep Learning Algorithms and Real-World Demonstration},
  year={2022},
  pages={2655--2660},
  doi={10.1109/WCNC51071.2022.9771564}}

@ARTICLE{hieu2020irdrc,
  author={Hieu, Nguyen Quang and others},
  title={{iRDRC}: An Intelligent Real-Time Dual-Functional Radar-Communication System for Automotive Vehicles},
  journal={IEEE Wireless Commun. Lett.},
  number={12},
  volume={9},
  pages={2140--2143},
  year={2020},
  doi={10.1109/LWC.2020.3014972}}

@ARTICLE{hieu2022transferable,
  author={Hieu, Nguyen Quang and others},
  journal={IEEE Trans. Commun.},
  title={Transferable Deep Reinforcement Learning Framework for Autonomous Vehicles With Joint Radar-Data Communications},
  year={2022},
  volume={70},
  number={8},
  pages={5164--5180},
  doi={10.1109/TCOMM.2022.3182034}}

@ARTICLE{lee2022intelligent,
  author={Lee, Joash and others},
  journal={IEEE Trans. Veh. Technol.},
  title={Intelligent Resource Allocation in Joint Radar-Communication With Graph Neural Networks},
  year={2022},
  volume={71},
  number={10},
  pages={11120--11135},
  doi={10.1109/TVT.2022.3187377}}

@ARTICLE{lee2021learning,
  author={Lee, Joash and others},
  title={Learning to Schedule Joint Radar-Communication With Deep Multi-Agent Reinforcement Learning},
  journal={IEEE Trans. Veh. Technol.},
  number={1},
  volume={71},
  pages={406--422},
  year={2022},
  doi={10.1109/TVT.2021.3124810}}

@ARTICLE{yang2024dynamic,
  author={Yang, Heng and others},
  journal={IEEE Trans. Wireless Commun.},
  title={Dynamic Power Allocation for Integrated Sensing and Communication-Enabled Vehicular Networks},
  year={2024},
  volume={23},
  number={9},
  pages={12313--12330},
  doi={10.1109/TWC.2024.3391354}}

@techreport{3gpp2024v2x5gs,
  author={{3GPP}},
  title={Architecture Enhancements for {5G} System ({5GS}) to Support Vehicle-to-Everything ({V2X}) Services},
  institution={3GPP},
  type={TS},
  number={23.287, v18.3.0},
  month=mar,
  year={2024}}

@ARTICLE{decarli2024performance,
  author={Decarli, N. and others},
  journal={IEEE Trans. Veh. Technol.},
  title={Performance Characterization of Joint Communication and Sensing With Beyond {5G} {NR-V2X} Sidelink},
  year={2024}, volume={73}, number={7}, pages={10044--10059},
  doi={10.1109/TVT.2024.3365770}}

@ARTICLE{wei2022toward,
  author={Wei, Z. and others},
  journal={IEEE Commun. Mag.},
  title={Toward Multi-Functional {6G} Wireless Networks: {I}ntegrating Sensing, Communication, and Security},
  year={2022}, volume={60}, number={4}, pages={65--71},
  doi={10.1109/MCOM.002.2100972}}

@techreport{etsi_gr_isc004_2026,
  author={{ETSI}},
  title={Integrated Sensing and Communications ({ISAC}); Security, Privacy, Trustworthiness and Sustainability},
  institution={ETSI}, type={GR}, number={ISC 004, v1.1.1},
  month=feb, year={2026}}

@ARTICLE{liu2022integrated,
  author={Liu, Fan and others},
  journal={IEEE J. Sel. Areas Commun.},
  title={Integrated Sensing and Communications: Toward Dual-Functional Wireless Networks for {6G} and Beyond},
  year={2022},
  volume={40},
  number={6},
  pages={1728--1767},
  doi={10.1109/JSAC.2022.3156632}}

@ARTICLE{wang2022integrated,
  author={Wang, Jian and others},
  title={Integrated Sensing and Communication: Enabling Techniques, Applications, Tools and Data Sets, Standardization, and Future Directions},
  journal={IEEE Internet Things J.},
  number={23},
  volume={9},
  pages={23416--23440},
  year={2022},
  doi={10.1109/JIOT.2022.3190845}}

@ARTICLE{liu2022survey,
  author={Liu, An and others},
  journal={IEEE Commun. Surveys Tuts.},
  title={A Survey on Fundamental Limits of Integrated Sensing and Communication},
  year={2022},
  volume={24},
  number={2},
  pages={994--1034},
  doi={10.1109/COMST.2022.3149272}}

@ARTICLE{lu2024integrated,
  author={Lu, Shihang and others},
  journal={IEEE Internet Things J.},
  title={Integrated Sensing and Communications: Recent Advances and Ten Open Challenges},
  year={2024},
  volume={11},
  number={11},
  pages={19094--19120},
  doi={10.1109/JIOT.2024.3361173}}

@ARTICLE{gonzalez2024integrated,
  author={Gonz{\'a}lez-Prelcic, Nuria and others},
  journal={Proc. IEEE},
  title={The Integrated Sensing and Communication Revolution for {6G}: Vision, Techniques, and Applications},
  year={2024},
  volume={112},
  number={7},
  pages={676--723},
  doi={10.1109/JPROC.2024.3397609}}

@ARTICLE{zhang2021enabling,
  author={Zhang, J. Andrew and others},
  journal={IEEE Commun. Surveys Tuts.},
  title={Enabling Joint Communication and Radar Sensing in Mobile Networks---A Survey},
  year={2022},
  volume={24},
  number={1},
  pages={306--345},
  doi={10.1109/COMST.2021.3122519}}

@ARTICLE{wei2023integrated,
  author={Wei, Zhiqing and others},
  journal={IEEE Internet Things J.},
  title={Integrated Sensing and Communication Signals Toward {5G-A} and {6G}: A Survey},
  year={2023},
  volume={10},
  number={13},
  pages={11068--11092},
  doi={10.1109/JIOT.2023.3235618}}

@ARTICLE{niu2024interference,
  author={Niu, Yangyang and others},
  title={Interference Management for Integrated Sensing and Communication Systems: A Survey},
  journal={IEEE Internet Things J.},
  number={7},
  volume={12},
  pages={8110--8134},
  year={2025},
  doi={10.1109/JIOT.2024.3506162}}

@ARTICLE{tan2025multi,
  author={Tan, Kang and Zhu, Ce},
  journal={IEEE Internet Things J.},
  title={Multimodal Sensing for Intelligent {V2X}: A Review of Recent Advances Toward Deployment},
  year={2025},
  volume={12},
  number={22},
  pages={46294--46315},
  doi={10.1109/JIOT.2025.3601236}}

@ARTICLE{cheng2022integrated,
  author={Cheng, Xiang and others},
  title={Integrated Sensing and Communications ({ISAC}) for Vehicular Communication Networks ({VCN})},
  journal={IEEE Internet Things J.},
  number={23},
  volume={9},
  pages={23441--23451},
  year={2022},
  doi={10.1109/JIOT.2022.3191386}}

@ARTICLE{du2025toward,
  author={Du, Zhen and others},
  title={Toward {ISAC}-Empowered Vehicular Networks: Framework, Advances, and Opportunities},
  journal={IEEE Wireless Commun.},
  number={2},
  volume={32},
  pages={222--229},
  month=apr,
  year={2025},
  doi={10.1109/MWC.002.2300496}}

@ARTICLE{hassanien2019,
  author={Hassanien, Aboulnasr and others},
  title={Dual-Function Radar Communication Systems: A Solution to the Spectrum Congestion Problem},
  journal={IEEE Signal Process. Mag.},
  number={5},
  volume={36},
  pages={115--126},
  year={2019},
  doi={10.1109/MSP.2019.2900571}}

@misc{itu_m2057,
  author={{ITU-R}},
  title={Systems Characteristics of Automotive Radars Operating in the Frequency Band 76--81 {GHz} for Intelligent Transport Systems Applications},
  howpublished={Recommendation ITU-R M.2057-1},
  month=jan,
  year={2018}}

@ARTICLE{khan2022digital,
  author={Khan, Latif U. and others},
  journal={IEEE Commun. Surveys Tuts.},
  title={Digital Twin of Wireless Systems: Overview, Taxonomy, Challenges, and Opportunities},
  year={2022},
  volume={24},
  number={4},
  pages={2230--2254},
  doi={10.1109/COMST.2022.3198273}}

@article{chen2025synthsom-twin,
  title={SynthSoM-Twin: A Multi-Modal Sensing-Communication Digital-Twin Dataset for Sim2Real Transfer via Synesthesia of Machines},
  author={Chen, Junlong and others},
  journal={arXiv preprint arXiv:2511.11503},
  year={2025}
}

@ARTICLE{alkhateeb2023deepsense,
  author={Alkhateeb, Ahmed and others},
  journal={IEEE Commun. Mag.},
  title={{DeepSense 6G}: A Large-Scale Real-World Multi-Modal Sensing and Communication Dataset},
  year={2023},
  volume={61},
  number={9},
  pages={122--128},
  doi={10.1109/MCOM.006.2200730}}

@ARTICLE{xue2024survey,
  author={Xue, Qing and others},
  journal={IEEE Commun. Surveys Tuts.},
  title={A Survey of Beam Management for {mmWave} and {THz} Communications Towards {6G}},
  year={2024},
  volume={26},
  number={3},
  pages={1520--1559},
  doi={10.1109/COMST.2024.3361991}}

@techreport{3gpp_rp251186_2025,
  author={{Qualcomm}},
  title={Revised {WID}: Artificial Intelligence ({AI})/Machine Learning ({ML}) for {NR} Air Interface},
  institution={3GPP TSG RAN Meeting \#108},
  type={Tdoc},
  number={RP-251186},
  address={Prague, Czech Republic},
  month=jun,
  year={2025}}

@ARTICLE{song2025deep,
  author={Song, Junzhe and others},
  journal={IEEE Trans. Wireless Commun.},
  title={Deep Learning-Based Dynamic Environment Reconstruction for Vehicular {ISAC} Scenarios},
  year={2026},
  volume={25},
  pages={14198--14211},
  doi={10.1109/TWC.2026.3676063}}

@ARTICLE{lu2024deep,
  author={Lu, Bohao and others},
  journal={IEEE Internet Things J.},
  title={Deep-Learning-Based Multinode {ISAC} {4D} Environmental Reconstruction With Uplink--Downlink Cooperation},
  year={2024},
  volume={11},
  number={24},
  pages={39512--39526},
  doi={10.1109/JIOT.2024.3443648}}

@ARTICLE{hoydis2024learning,
  author={Hoydis, Jakob and others},
  journal={IEEE Trans. Mach. Learn. Commun. Netw.},
  title={Learning Radio Environments by Differentiable Ray Tracing},
  year={2024},
  volume={2},
  pages={1527--1539},
  doi={10.1109/TMLCN.2024.3474639}}

@ARTICLE{zeng2024tutorial,
  author={Zeng, Yong and others},
  journal={IEEE Commun. Surveys Tuts.},
  title={A Tutorial on Environment-Aware Communications via Channel Knowledge Map for {6G}},
  year={2024},
  volume={26},
  number={3},
  pages={1478--1519},
  doi={10.1109/COMST.2024.3364508}}

@ARTICLE{noor20226g,
  author={Noor-A-Rahim, Md. and others},
  journal={Proc. IEEE},
  title={{6G} for Vehicle-to-Everything ({V2X}) Communications: Enabling Technologies, Challenges, and Opportunities},
  year={2022},
  volume={110},
  number={6},
  pages={712--734},
  doi={10.1109/JPROC.2022.3173031}}

@ARTICLE{zhang2026integrated,
  author={Zhang, Di and others},
  title={Integrated Sensing and Communications Over the Years: An Evolution Perspective},
  journal={IEEE Commun. Surveys Tuts.},
  volume={28},
  pages={5014--5047},
  year={2026},
  doi={10.1109/COMST.2026.3655674}}

@ARTICLE{demirhan2023integrated,
  author={Demirhan, Umut and Alkhateeb, Ahmed},
  title={Integrated Sensing and Communication for {6G}: Ten Key Machine Learning Roles},
  journal={IEEE Commun. Mag.},
  number={5},
  volume={61},
  pages={113--119},
  year={2023},
  doi={10.1109/MCOM.006.2200480}}

@ARTICLE{huang2020majorcom,
  author={Huang, Tianyao and others},
  journal={IEEE Trans. Signal Process.},
  title={{MAJoRCom}: A Dual-Function Radar Communication System Using Index Modulation},
  year={2020},
  volume={68},
  pages={3423--3438},
  doi={10.1109/TSP.2020.2994394}}

@ARTICLE{ma2020joint,
  author={Ma, Dingyou and others},
  journal={IEEE Signal Process. Mag.},
  title={Joint Radar-Communication Strategies for Autonomous Vehicles: Combining Two Key Automotive Technologies},
  year={2020},
  volume={37},
  number={4},
  pages={85--97},
  doi={10.1109/MSP.2020.2983832}}

@ARTICLE{barneto2019full,
  author={Baquero Barneto, Carlos and others},
  journal={IEEE Trans. Microw. Theory Techn.},
  title={Full-Duplex {OFDM} Radar With {LTE} and {5G NR} Waveforms: Challenges, Solutions, and Measurements},
  year={2019},
  volume={67},
  number={10},
  pages={4042--4054},
  doi={10.1109/TMTT.2019.2930510}}

@ARTICLE{kumari2017ieee,
  author={Kumari, Preeti and others},
  title={{IEEE 802.11ad}-Based Radar: An Approach to Joint Vehicular Communication-Radar System},
  journal={IEEE Trans. Veh. Technol.},
  number={4},
  volume={67},
  pages={3012--3027},
  year={2018},
  doi={10.1109/TVT.2017.2774762}}

@ARTICLE{yuan2021integrated,
  author={Yuan, Weijie and others},
  journal={IEEE J. Sel. Topics Signal Process.},
  title={Integrated Sensing and Communication-Assisted Orthogonal Time Frequency Space Transmission for Vehicular Networks},
  year={2021},
  volume={15},
  number={6},
  pages={1515--1528},
  doi={10.1109/JSTSP.2021.3117404}}

@ARTICLE{zhang2018multibeam,
  author={Zhang, J. Andrew and others},
  journal={IEEE Trans. Veh. Technol.},
  title={Multibeam for Joint Communication and Radar Sensing Using Steerable Analog Antenna Arrays},
  year={2019},
  volume={68},
  number={1},
  pages={671--685},
  doi={10.1109/TVT.2018.2883796}}

@ARTICLE{kumari2019adaptive,
  author={Kumari, Preeti and others},
  title={Adaptive Virtual Waveform Design for Millimeter-Wave Joint Communication--Radar},
  journal={IEEE Trans. Signal Process.},
  volume={68},
  pages={715--730},
  year={2020},
  doi={10.1109/TSP.2019.2956689}}

@ARTICLE{dai2025tutorial,
  author={Dai, Qianglong and others},
  journal={IEEE Commun. Surveys Tuts.},
  title={A Tutorial on {MIMO-OFDM ISAC}: From Far-Field to Near-Field},
  year={2026},
  volume={28},
  pages={4319--4358},
  doi={10.1109/COMST.2025.3650568}}

@ARTICLE{meng2023vehicular,
  author={Meng, Xiao and others},
  journal={IEEE Trans. Wireless Commun.},
  title={Vehicular Connectivity on Complex Trajectories: Roadway-Geometry Aware {ISAC} Beam-Tracking},
  year={2023},
  volume={22},
  number={11},
  pages={7408--7423},
  doi={10.1109/TWC.2023.3250442}}

@ARTICLE{liu2022learning,
  author={Liu, Chang and others},
  journal={IEEE J. Sel. Areas Commun.},
  title={Learning-Based Predictive Beamforming for Integrated Sensing and Communication in Vehicular Networks},
  year={2022},
  volume={40},
  number={8},
  pages={2317--2334},
  doi={10.1109/JSAC.2022.3180803}}

@ARTICLE{zhong2022empowering,
  author={Zhong, Yi and others},
  title={Empowering the {V2X} Network by Integrated Sensing and Communications: Background, Design, Advances, and Opportunities},
  journal={IEEE Netw.},
  volume={36},
  number={4},
  pages={54--60},
  year={2022},
  doi={10.1109/MNET.001.2100688}}

@ARTICLE{engels2021automotive,
  author={Engels, Florian and others},
  journal={IEEE J. Sel. Topics Signal Process.},
  title={Automotive Radar Signal Processing: Research Directions and Practical Challenges},
  year={2021},
  volume={15},
  number={4},
  pages={865--878},
  doi={10.1109/JSTSP.2021.3063666}}

@ARTICLE{du2023integrated,
  author={Du, Zhen and others},
  journal={IEEE Trans. Wireless Commun.},
  title={Integrated Sensing and Communications for {V2I} Networks: Dynamic Predictive Beamforming for Extended Vehicle Targets},
  year={2023},
  volume={22},
  number={6},
  pages={3612--3627},
  doi={10.1109/TWC.2022.3219890}}

@ARTICLE{zhao2025sensing,
  author={Zhao, Yongkang and others},
  journal={IEEE Trans. Veh. Technol.},
  title={Sensing-Assisted Predictive Beamforming With Multipath Echo Signals},
  year={2025},
  volume={74},
  number={5},
  pages={7539--7553},
  doi={10.1109/TVT.2025.3530641}}

@book{richards_fundamentals_2014,
  author={Richards, Mark A. and others},
  title={Principles of Modern Radar: Basic Principles},
  publisher={SciTech Publishing},
  edition={2nd},
  address={Raleigh, NC, USA},
  year={2014}}

@ARTICLE{bomfin2024performance,
  author={Bomfin, Roberto and Chafii, Marwa},
  journal={IEEE Trans. Commun.},
  title={On the Performance Analysis of Zero-Padding {OFDM} for Monostatic {ISAC} Systems},
  year={2025},
  volume={73},
  number={3},
  pages={2103--2117},
  doi={10.1109/TCOMM.2024.3462673}}

@ARTICLE{gaudio2020effectiveness,
  author={Gaudio, Lorenzo and others},
  title={On the Effectiveness of {OTFS} for Joint Radar Parameter Estimation and Communication},
  journal={IEEE Trans. Wireless Commun.},
  number={9},
  volume={19},
  pages={5951--5965},
  year={2020},
  doi={10.1109/TWC.2020.2998583}}

@ARTICLE{bemani2024integrated,
  author={Bemani, Ali and others},
  title={Integrated Sensing and Communications With Affine Frequency Division Multiplexing},
  journal={IEEE Wireless Commun. Lett.},
  number={5},
  volume={13},
  pages={1255--1259},
  year={2024},
  doi={10.1109/LWC.2024.3367178}}

@techreport{3gpp_ts22186_2026,
  author={{3GPP}},
  title={Service Requirements for Enhanced {V2X} Scenarios (Release 19)},
  institution={3GPP},
  type={TS},
  number={22.186, v19.1.0},
  year={2026}}

@techreport{3gpp_tr37985,
  author={{3GPP}},
  title={Overall Description of Radio Access Network ({RAN}) Aspects for Vehicle-to-Everything ({V2X}) Based on {LTE} and {NR} (Release 18)},
  institution={3GPP},
  type={TR},
  number={37.985, v18.0.0},
  month=may,
  year={2024}}

@techreport{3gpp_ts22137_2026,
  author={{3GPP}},
  title={Service Requirements for Integrated Sensing and Communication; Stage 1 (Release 20)},
  institution={3GPP},
  type={TS},
  number={22.137, v20.0.0},
  year={2026}}

@techreport{3gpp_ts36213_2026,
  author={{3GPP}},
  title={Evolved Universal Terrestrial Radio Access ({E-UTRA}); Physical Layer Procedures (Release 19)},
  institution={3GPP},
  type={TS},
  number={36.213, v19.5.0},
  year={2026}}

@techreport{3gpp_tr22837_2024,
  author={{3GPP}},
  title={Feasibility Study on Integrated Sensing and Communication (Release 19)},
  institution={3GPP},
  type={TR},
  number={22.837, v19.4.0},
  year={2024}}

@techreport{3gpp_tr38765_2026,
  author={{3GPP}},
  title={Study on Integrated Sensing and Communication ({ISAC}) for {NR} (Release 20)},
  institution={3GPP},
  type={TR},
  number={38.765, v20.0.0},
  month=jun,
  year={2026}}

@techreport{3gpp_ts22261_2026,
  author={{3GPP}},
  title={Service Requirements for the {5G} System; Stage 1 (Release 20)},
  institution={3GPP},
  type={TS},
  number={22.261, v20.8.1},
  year={2026}}

@ARTICLE{andrews_tractable_2011,
  author={Andrews, Jeffrey G. and others},
  title={A Tractable Approach to Coverage and Rate in Cellular Networks},
  journal={IEEE Trans. Commun.},
  number={11},
  volume={59},
  pages={3122--3134},
  year={2011},
  doi={10.1109/TCOMM.2011.100411.100541}}

@ARTICLE{ng_energy_2012,
  author={Ng, Derrick Wing Kwan and others},
  title={Energy-Efficient Resource Allocation in Multi-Cell {OFDMA} Systems with Limited Backhaul Capacity},
  journal={IEEE Trans. Wireless Commun.},
  number={10},
  volume={11},
  pages={3618--3631},
  year={2012},
  doi={10.1109/TWC.2012.083112.111951}}

@techreport{etsi_gr_isc001_2025,
  author={{ETSI}},
  title={Integrated Sensing and Communications ({ISAC}); Use Cases and Deployment Scenarios},
  institution={ETSI},
  type={GR},
  number={ISC 001, v1.1.1},
  month=mar,
  year={2025}}

@techreport{etsi_gr_isc002_2025,
  author={{ETSI}},
  title={Integrated Sensing and Communications ({ISAC}); Channel Modelling, Measurements and Evaluation Methodology},
  institution={ETSI},
  type={GR},
  number={ISC 002, v1.1.1},
  month=aug,
  year={2025}}

@ARTICLE{schmidt1986music,
  author={Schmidt, Ralph O.},
  journal={IEEE Trans. Antennas Propag.},
  title={Multiple Emitter Location and Signal Parameter Estimation},
  year={1986},
  volume={34},
  number={3},
  pages={276--280},
  doi={10.1109/TAP.1986.1143830}}

@ARTICLE{xiong_fundamental_2023,
  author={Xiong, Yifeng and others},
  journal={IEEE Trans. Inf. Theory},
  title={On the Fundamental Tradeoff of Integrated Sensing and Communications Under {Gaussian} Channels},
  year={2023},
  volume={69},
  number={9},
  pages={5723--5751},
  doi={10.1109/TIT.2023.3284449}}

@ARTICLE{chiriyath_inner_2016,
  author={Chiriyath, Alex R. and others},
  journal={IEEE Trans. Signal Process.},
  title={Inner Bounds on Performance of Radar and Communications Co-Existence},
  year={2016},
  volume={64},
  number={2},
  pages={464--474},
  doi={10.1109/TSP.2015.2483485}}

@ARTICLE{chepuri2023ris,
  author={Chepuri, Sundeep Prabhakar and others},
  journal={IEEE Signal Process. Mag.},
  title={Integrated Sensing and Communications With Reconfigurable Intelligent Surfaces: From Signal Modeling to Processing},
  year={2023},
  volume={40},
  number={6},
  pages={41--62},
  doi={10.1109/MSP.2023.3279986}}

@ARTICLE{cheng2024intelligent,
  author={Cheng, Xiang and others},
  journal={IEEE Commun. Surveys Tuts.},
  title={Intelligent Multi-Modal Sensing-Communication Integration: Synesthesia of Machines},
  year={2024},
  volume={26},
  number={1},
  pages={258--301},
  doi={10.1109/COMST.2023.3336917}}

@ARTICLE{luong2026advanced,
  author={Luong, Nguyen Cong and others},
  title={Advanced Learning Algorithms for Integrated Sensing and Communication ({ISAC}) Systems in {6G} and Beyond: A Comprehensive Survey},
  journal={IEEE Commun. Surveys Tuts.},
  volume={28},
  pages={2572--2611},
  year={2026},
  doi={10.1109/COMST.2025.3584333}}

@INPROCEEDINGS{ababsa2025deep,
  author={Ababsa, Mohamed and Ribouh, Soheyb and Malki, Abdelhamid and Khoukhi, Lyes},
  booktitle={Proc. IEEE Int. Conf. Commun. (ICC)},
  title={Deep Multimodal Learning for Real-Time {DDoS} Attacks Detection in Internet of Vehicles},
  year={2025},
  pages={3039--3044}}

@INPROCEEDINGS{ribouh2026large,
  author={Ribouh, Soheyb and Saleem, Osama},
  booktitle={Proc. IEEE 103rd Veh. Technol. Conf. (VTC2026-Spring)},
  title={Large Language Model-Based Semantic Communication System for Image Transmission},
  year={2026},
  pages={1--6},
  doi={10.1109/VTC2026-Spring68026.2026.11756760}}

@misc{itur_m2160_2023,
  author       = {{ITU-R}},
  title        = {Framework and Overall Objectives of the Future Development of {IMT} for 2030 and Beyond},
  howpublished = {Recommendation ITU-R M.2160-0},
  month        = nov,
  year         = {2023}}

@INPROCEEDINGS{ribouh2020multiple,
  author={Ribouh, Soheyb and El Hillali, Yassin and Rivenq, Atika},
  title={Multiple Sequential Constraint Removal Algorithm for Channel Estimation in Vehicular Environment},
  booktitle={Proc. Int. Symp. Netw., Comput. Commun. (ISNCC)},
  pages={1--7},
  year={2020},
  doi={10.1109/ISNCC49221.2020.9297235}}

@ARTICLE{huang2021mimo,
  author={Huang, Sai and others},
  title={{MIMO} Radar Aided {mmWave} Time-Varying Channel Estimation in {MU-MIMO} {V2X} Communications},
  journal={IEEE Trans. Wireless Commun.},
  number={11},
  volume={20},
  pages={7581--7594},
  year={2021},
  doi={10.1109/TWC.2021.3085823}}

@ARTICLE{yang2026deep,
  author={Yang, Jiapan and others},
  journal={IEEE J. Sel. Areas Commun.},
  title={Deep Unfolding-Based Sensing-Assisted Channel Estimation With Imperfect Radar Arrays},
  year={2026},
  volume={44},
  pages={401--415},
  doi={10.1109/JSAC.2025.3610425}}

@ARTICLE{li2023graph,
  author={Li, Xuefei and others},
  title={Graph Neural Networks for Joint Communication and Sensing Optimization in Vehicular Networks},
  journal={IEEE J. Sel. Areas Commun.},
  number={12},
  volume={41},
  pages={3893--3907},
  year={2023},
  doi={10.1109/JSAC.2023.3322761}}

@misc{iso26262-2018-part6,
  author={{ISO}},
  title={Road vehicles -- Functional safety},
  howpublished={ISO Standard 26262:2018}, year={2018}}

@ARTICLE{alland2019interference,
  author={Alland, S. and others},
  journal={IEEE Signal Process. Mag.},
  title={Interference in Automotive Radar Systems: Characteristics, Mitigation Techniques, and Current and Future Research},
  year={2019},
  volume={36},
  number={5},
  pages={45--59},
  doi={10.1109/MSP.2019.2908214}}

@ARTICLE{nallabolu2021frequency,
  author={Nallabolu, Prateek and Li, Changzhi},
  journal={IEEE Trans. Microw. Theory Techn.},
  title={A Frequency-Domain Spoofing Attack on {FMCW} Radars and Its Mitigation Technique Based on a Hybrid-Chirp Waveform},
  year={2021},
  volume={69},
  number={11},
  pages={5086--5098},
  doi={10.1109/TMTT.2021.3115804}}

@ARTICLE{cao2025sensing,
  author={Cao, Yang and others},
  title={Sensing for Secure Communication in {ISAC}: Protocol Design and Beamforming Optimization},
  journal={IEEE Trans. Wireless Commun.},
  number={2},
  volume={24},
  pages={1207--1220},
  year={2025},
  doi={10.1109/TWC.2024.3506628}}

@ARTICLE{li2025securing,
  author={Li, Guo and others},
  title={Securing {ISAC} Against Pilot Spoofing Attack: A Deep Plug-and-Play Countermeasure},
  journal={IEEE Wireless Commun. Lett.},
  number={9},
  volume={14},
  pages={2813--2817},
  year={2025},
  doi={10.1109/LWC.2025.3580067}}

@misc{iso21434-2021,
  author = {{ISO/SAE}},
  title = {Road vehicles -- Cybersecurity engineering},
  howpublished = {ISO/SAE Standard 21434:2021},
  year = {2021},
  url = {https://www.iso.org/standard/70918.html}
}

@misc{iso21448_2022,
  author={{ISO}},
  title={Road vehicles -- Safety of the intended functionality},
  howpublished={ISO Standard 21448:2022}, year={2022}}

@ARTICLE{di2020reconfigurable,
  author={Di Renzo, Marco and others},
  title={Reconfigurable Intelligent Surfaces vs. Relaying: Differences, Similarities, and Performance Comparison},
  journal={IEEE Open J. Commun. Soc.},
  volume={1},
  pages={798--807},
  year={2020},
  doi={10.1109/OJCOMS.2020.3002955}}

@INPROCEEDINGS{strinati2024distributed,
  author={Strinati, Emilio Calvanese and others},
  title={Distributed Intelligent Integrated Sensing and Communications: The {6G-DISAC} Approach},
  booktitle={Proc. Joint Eur. Conf. Netw. Commun. \& 6G Summit (EuCNC/6G Summit)},
  pages={392--397},
  year={2024},
  doi={10.1109/EuCNC/6GSummit60053.2024.10597016}}

@ARTICLE{huroon2025multi,
  author={Huroon, Aamer Mohamed and others},
  title={Multiagent Deep Reinforcement Learning for {AAV-RIS}-Assisted Integrated Sensing and Communication},
  journal={IEEE Internet Things J.},
  number={19},
  volume={12},
  pages={40083--40097},
  year={2025},
  doi={10.1109/JIOT.2025.3588482}}

@ARTICLE{manalastas2025simulators,
  author={Manalastas, Marvin and others},
  title={From Simulators to Digital Twins for Enabling Emerging Cellular Networks: A Tutorial and Survey},
  journal={IEEE Commun. Surveys Tuts.},
  number={4},
  volume={27},
  pages={2693--2732},
  year={2025},
  doi={10.1109/COMST.2024.3490178}}

@INPROCEEDINGS{aydogan2022pilot,
  author={Aydogan, Didem and Tatkeu, Charles and El Hillali, Yassin},
  booktitle={Proc. Int. Conf. Commun., Inf., Electron. Energy Syst. (CIEES)},
  title={Pilot Based Stepped-Carrier {OFDM} to Retrieve High Resolution Range-Velocity Profile in Joint Vehicular Communication and Radar Systems},
  year={2022},
  pages={1--6},
  doi={10.1109/CIEES55704.2022.9990851}}

@INPROCEEDINGS{aydogan2024low,
  author={Aydogan, Didem and Tatkeu, Charles and El Hillali, Yassin},
  booktitle={Proc. IEEE Int. Workshop Metrol. Automot. (MetroAutomotive)},
  title={Low {PAPR} {OFDM} Using {SLM} with Modified {Riemann} Matrix in {JARC} Systems},
  year={2024},
  pages={35--40},
  doi={10.1109/MetroAutomotive61329.2024.10615367}}

@ARTICLE{zhu2024enabling,
  author={Zhu, Xiaoqiang and others},
  title={Enabling Intelligent Connectivity: A Survey of Secure {ISAC} in {6G} Networks},
  journal={IEEE Commun. Surveys Tuts.},
  number={2},
  volume={27},
  pages={748--781},
  year={2025},
  doi={10.1109/COMST.2024.3432871}}

@ARTICLE{li2026building,
  author={Li, Yao and others},
  title={Building Resilient {ISAC} in Maritime {IoT}: Dynamic Attack Detection and Energy-Efficient Scheduling Under {DoS} Jamming},
  journal={IEEE Trans. Ind. Informat.},
  number={6},
  volume={22},
  pages={4884--4895},
  year={2026},
  doi={10.1109/TII.2026.3668126}}

@ARTICLE{chen2020neuromorphic,
  author={Chen, Guang and others},
  title={Event-Based Neuromorphic Vision for Autonomous Driving: A Paradigm Shift for Bio-Inspired Visual Sensing and Perception},
  journal={IEEE Signal Process. Mag.},
  number={4},
  volume={37},
  pages={34--49},
  year={2020},
  doi={10.1109/MSP.2020.2985815}}

@ARTICLE{hakobyan2020ofdm,
  author={Hakobyan, Gor and others},
  title={{OFDM-MIMO} Radar With Optimized Nonequidistant Subcarrier Interleaving},
  journal={IEEE Trans. Aerosp. Electron. Syst.},
  number={1},
  volume={56},
  pages={572--584},
  year={2020},
  doi={10.1109/TAES.2019.2920044}}

@ARTICLE{lang2023rdm,
  author={Lang, Oliver and others},
  title={Range-Division Multiplexing for {MIMO OFDM} Joint Radar and Communications},
  journal={IEEE Trans. Veh. Technol.},
  number={1},
  volume={72},
  pages={52--65},
  year={2023},
  doi={10.1109/TVT.2022.3203205}}

@ARTICLE{lang2024ddm,
  author={Lang, Oliver and others},
  title={Effects of {D}oppler-Division Multiplexing on {OFDM} Joint Sensing and Communication Systems},
  journal={IEEE Open J. Signal Process.},
  volume={5},
  pages={229--237},
  year={2024},
  doi={10.1109/OJSP.2023.3343308}}

@techreport{3gpp_tr38901_v19,
  author={{3GPP}},
  title={Study on Channel Model for Frequencies from 0.5 to 100 {GHz} (Release 19)},
  institution={3GPP},
  type={TR},
  number={38.901, v19.5.0},
  month=sep,
  year={2026}}

@ARTICLE{keskin2021ici,
  author={Keskin, Musa Furkan and others},
  title={{MIMO-OFDM} Joint Radar-Communications: Is {ICI} Friend or Foe?},
  journal={IEEE J. Sel. Topics Signal Process.},
  number={6},
  volume={15},
  pages={1393--1408},
  year={2021},
  doi={10.1109/JSTSP.2021.3109431}}

@ARTICLE{liu2025cpofdm,
  author={Liu, Fan and others},
  journal={IEEE Trans. Inf. Theory},
  title={{CP-OFDM} Achieves the Lowest Average Ranging Sidelobe Under {QAM/PSK} Constellations},
  year={2025},
  volume={71},
  number={9},
  pages={6950--6967},
  doi={10.1109/TIT.2025.3591267}}

@ARTICLE{liu2022crb,
  author={Liu, Fan and others},
  journal={IEEE Trans. Signal Process.},
  title={{Cram{\'e}r-Rao} Bound Optimization for Joint Radar-Communication Beamforming},
  year={2022},
  volume={70},
  pages={240--253},
  doi={10.1109/TSP.2021.3135692}}

@ARTICLE{hua2024crbrate,
  author={Hua, Haocheng and others},
  title={{MIMO} Integrated Sensing and Communication: {CRB}-Rate Tradeoff},
  journal={IEEE Trans. Wireless Commun.},
  number={4},
  volume={23},
  pages={2839--2854},
  year={2024},
  doi={10.1109/TWC.2023.3303326}}

@ARTICLE{fortunati2017misspecified,
  author={Fortunati, Stefano and others},
  title={Performance Bounds for Parameter Estimation Under Misspecified Models: Fundamental Findings and Applications},
  journal={IEEE Signal Process. Mag.},
  number={6},
  volume={34},
  pages={142--157},
  year={2017},
  doi={10.1109/MSP.2017.2738017}}

@INPROCEEDINGS{rahmathullah2017gospa,
  author={Rahmathullah, Abu Sajana and others},
  title={Generalized Optimal Sub-Pattern Assignment Metric},
  booktitle={Proc. Int. Conf. Inf. Fusion (FUSION)},
  pages={182--189},
  year={2017},
  doi={10.23919/ICIF.2017.8009645}}

@ARTICLE{bjornson2014multiobjective,
  author={Bj{\"o}rnson, Emil and others},
  title={Multiobjective Signal Processing Optimization: The Way to Balance Conflicting Metrics in {5G} Systems},
  journal={IEEE Signal Process. Mag.},
  number={6},
  volume={31},
  pages={14--23},
  year={2014},
  doi={10.1109/MSP.2014.2330661}}

@ARTICLE{li2024frame,
  author={Li, Yunxin and others},
  journal={IEEE Trans. Mobile Comput.},
  title={Frame Structure and Protocol Design for Sensing-Assisted {NR-V2X} Communications},
  year={2024},
  volume={23},
  number={12},
  pages={11045--11060},
  doi={10.1109/TMC.2024.3389697}}

@ARTICLE{li2026look,
  author={Li, Yunxin and others},
  journal={IEEE Trans. Mobile Comput.},
  title={Look Before Switch: Sensing-Assisted Handover in {5G NR} {V2I} Networks},
  year={2026},
  volume={25},
  number={6},
  pages={8063--8076},
  doi={10.1109/TMC.2025.3647295}}

@ARTICLE{guo2024predictive,
  author={Guo, Yinghong and others},
  journal={IEEE Open J. Commun. Soc.},
  title={Predictive Beam Tracking and Power Allocation With Cooperative Sensing for {V2I} Communication},
  year={2024},
  volume={5},
  pages={6048--6063},
  doi={10.1109/OJCOMS.2024.3416297}}

@ARTICLE{shang2026energy,
  author={Shang, Chen and others},
  title={Energy-Efficient and Intelligent {ISAC} in {V2X} Networks With Spiking Neural Networks-Driven {DRL}},
  journal={IEEE Trans. Wireless Commun.},
  volume={25},
  pages={1182--1195},
  year={2026},
  doi={10.1109/TWC.2025.3589438}}

@ARTICLE{li2025joint,
  author={Li, Zhuofei and others},
  journal={IEEE Trans. Intell. Transp. Syst.},
  title={Joint Non-Line-of-Sight Predictive Beamforming and Power Allocation for {ISAC}-Assisted Vehicular Networks},
  year={2025},
  volume={26},
  number={10},
  pages={16481--16495},
  doi={10.1109/TITS.2025.3574690}}

@ARTICLE{saleh2026vehicular,
  author={Saleh, Sharief and others},
  journal={IEEE Commun. Surveys Tuts.},
  title={Vehicular Wireless Positioning: A Survey},
  year={2026},
  volume={28},
  pages={5792--5832},
  doi={10.1109/COMST.2026.3674599}}

@ARTICLE{pan2026ai,
  author={Pan, Guangjin and others},
  journal={IEEE Commun. Surveys Tuts.},
  title={{AI}-Driven Wireless Positioning: Fundamentals, Standards, State-of-the-Art, and Challenges},
  year={2026},
  volume={28},
  pages={4394--4428},
  doi={10.1109/COMST.2025.3648577}}

@techreport{3gpp_tr38843_2025,
  author={{3GPP}},
  title={Study on Artificial Intelligence ({AI})/Machine Learning ({ML}) for {NR} Air Interface},
  institution={3GPP},
  type={TR},
  number={38.843, v19.0.0},
  month=sep,
  year={2025}}

@ARTICLE{ge2024experimental,
  author={Ge, Yu and others},
  journal={IEEE Trans. Veh. Technol.},
  title={Experimental Validation of Single {BS} {5G} {mmWave} Positioning and Mapping for Intelligent Transport},
  year={2024},
  volume={73},
  number={11},
  pages={16744--16757},
  doi={10.1109/TVT.2024.3418140}}

@ARTICLE{ge2024v2x,
  author={Ge, Yu and others},
  journal={IEEE J. Sel. Areas Commun.},
  title={{V2X} Sidelink Positioning in {FR1}: Scenarios, Algorithms, and Performance Evaluation},
  year={2024},
  volume={42},
  number={10},
  pages={2608--2624},
  doi={10.1109/JSAC.2024.3414579}}

@ARTICLE{meng2025scaling,
  author={Meng, Kaitao and others},
  title={Cooperative {ISAC} Networks: Performance Analysis, Scaling Laws, and Optimization},
  journal={IEEE Trans. Wireless Commun.},
  number={2},
  volume={24},
  pages={877--892},
  year={2025},
  doi={10.1109/TWC.2024.3491356}}

@ARTICLE{han2025network,
  author={Han, Kawon and others},
  title={Network-Level {ISAC} Design: State-of-the-Art, Challenges, and Opportunities},
  journal={IEEE J. Sel. Topics Electromagn. Antennas Propag.},
  volume={1},
  pages={65--83},
  year={2025},
  doi={10.1109/JSTEAP.2025.3603139}}

@ARTICLE{thomae2026distributed,
  author={Thom{\"a}, Reiner and others},
  journal={npj Wireless Technol.},
  title={Distributed Multisensor {ISAC}},
  year={2026},
  volume={2},
  pages={Art. no. 22},
  doi={10.1038/s44459-026-00041-2}}

@ARTICLE{liu2026cooperative,
  author={Liu, Guangyi and others},
  journal={Engineering},
  title={Cooperative Sensing for {6G} {ISAC}: Concept, Key Technologies, Performance Evaluation, and Field Trial},
  year={2026},
  volume={56},
  pages={130--148},
  doi={10.1016/j.eng.2025.08.033}}

@ARTICLE{luo2026isac,
  author={Luo, Xuewen and others},
  journal={IEEE Commun. Surveys Tuts.},
  title={{ISAC}---A Survey on Its Layered Architecture, Technologies, Standardizations, Prototypes, and Testbeds},
  year={2026},
  volume={28},
  pages={485--526},
  doi={10.1109/COMST.2025.3565534}}

@ARTICLE{wei2024symbol,
  author={Wei, Zhiqing and others},
  journal={IEEE Trans. Veh. Technol.},
  title={Symbol-Level Integrated Sensing and Communication Enabled Multiple Base Stations Cooperative Sensing},
  year={2024},
  volume={73},
  number={1},
  pages={724--738},
  doi={10.1109/TVT.2023.3304856}}

@ARTICLE{wu2024sensing,
  author={Wu, Kai and others},
  journal={IEEE Signal Process. Mag.},
  title={Sensing in Bistatic {ISAC} Systems With Clock Asynchronism: A Signal Processing Perspective},
  year={2024},
  volume={41},
  number={5},
  pages={31--43},
  doi={10.1109/MSP.2024.3418725}}

@ARTICLE{xu2026rate,
  author={Xu, Ziheng and others},
  title={A Rate-Splitting Multiple Access Enabled Cooperative {ISAC} Tracking System for Complex {V2I} Scenarios},
  journal={IEEE Trans. Veh. Technol.},
  number={3},
  volume={75},
  pages={4032--4048},
  year={2026},
  doi={10.1109/TVT.2025.3607006}}

@ARTICLE{xie2023networked,
  author={Xie, Lei and others},
  title={Networked Sensing With {AI}-Empowered Interference Management: Exploiting Macro-Diversity and Array Gain in Perceptive Mobile Networks},
  journal={IEEE J. Sel. Areas Commun.},
  number={12},
  volume={41},
  pages={3863--3877},
  year={2023},
  doi={10.1109/JSAC.2023.3322828}}

@ARTICLE{huang2025vehicle,
  author={Huang, Tao and others},
  journal={Proc. IEEE},
  title={Vehicle-to-Everything Cooperative Perception for Autonomous Driving},
  year={2025},
  volume={113},
  number={5},
  pages={443--477},
  doi={10.1109/JPROC.2025.3600903}}

@ARTICLE{liu2023cooperative,
  author={Liu, Chenguang and others},
  journal={IEEE Wireless Commun. Lett.},
  title={Cooperative Perception With Learning-Based {V2V} Communications},
  year={2023},
  volume={12},
  number={11},
  pages={1831--1835},
  doi={10.1109/LWC.2023.3295612}}

@techreport{5gaa2025isac,
  author={{5GAA}},
  title={Study on Integrated Sensing and Communication ({ISAC}) for {C-V2X} Application},
  institution={5G Automotive Association},
  type={Tech. Rep.},
  number={v1.0},
  month=may,
  year={2025}}

@ARTICLE{ge2025sensing,
  author={Ge, Yu and others},
  journal={IEEE Commun. Mag.},
  title={Sensing With Mobile Devices Through Radio {SLAM}: Models, Methods, Opportunities, and Challenges},
  year={2025},
  volume={63},
  number={12},
  pages={80--87},
  doi={10.1109/MCOM.001.2500060}}

@ARTICLE{kim2022pmbm,
  author={Kim, Hyowon and others},
  journal={IEEE Trans. Veh. Technol.},
  title={{PMBM}-Based {SLAM} Filters in {5G} {mmWave} Vehicular Networks},
  year={2022},
  volume={71},
  number={8},
  pages={8646--8661},
  doi={10.1109/TVT.2022.3174403}}

@ARTICLE{rastorguevafoi2024millimeter,
  author={Rastorgueva-Foi, Elizaveta and others},
  journal={IEEE J. Sel. Areas Commun.},
  title={Millimeter-Wave Radio {SLAM}: End-to-End Processing Methods and Experimental Validation},
  year={2024},
  volume={42},
  number={9},
  pages={2550--2567},
  doi={10.1109/JSAC.2024.3413995}}

@INPROCEEDINGS{ge2025pilot,
  author={Ge, Yu and others},
  booktitle={Proc. IEEE GLOBECOM},
  title={Pilot-Based End-to-End Radio Positioning and Mapping for {ISAC}: Beyond Point-Based Landmarks},
  year={2025},
  pages={746--751},
  doi={10.1109/GLOBECOM59602.2025.11432739}}

@article{zhang2021design,
  author  = {Zhang, Q. and others},
  title   = {Design and Performance Evaluation of Joint Sensing and Communication Integrated System for {5G} mm{W}ave Enabled {CAVs}},
  journal = {IEEE J. Sel. Topics Signal Process.},
  volume  = {15}, number = {6}, pages = {1500--1514}, month = nov, year = {2021},
  doi     = {10.1109/JSTSP.2021.3109666}}

@article{ji2023networking,
  author  = {Ji, K. and others},
  title   = {Networking Based {ISAC} Hardware Testbed and Performance Evaluation},
  journal = {IEEE Commun. Mag.},
  volume  = {61}, number = {5}, pages = {76--82}, month = may, year = {2023},
  doi     = {10.1109/MCOM.005.2200440}}

@inproceedings{ding2023integrated,
  author    = {Ding, S. and others},
  title     = {Integrated Sensing and Communication: Prototype and Key Processing Algorithms},
  booktitle = {Proc. IEEE Int. Conf. Commun. Workshops (ICC Workshops)},
  address   = {Rome, Italy}, pages = {225--230}, month = may, year = {2023},
  doi       = {10.1109/ICCWorkshops57953.2023.10283732}}

@article{zhang2024joint,
  author  = {Zhang, Q. and others},
  title   = {Joint Communication and Sensing System Performance Evaluation and Testbed: A Communication-Centric Approach},
  journal = {IEEE Netw.},
  volume  = {38}, number = {5}, pages = {286--294}, month = sep, year = {2024},
  doi     = {10.1109/MNET.2024.3372144}}

\end{document}